\documentclass[11pt,a4paper]{article}

\usepackage[utf8]{inputenc}
\usepackage[T1]{fontenc}
\usepackage{amsmath,amssymb,amsfonts,amsthm}
\usepackage{geometry}
\usepackage{booktabs}
\usepackage{graphicx}
\usepackage{hyperref}
\usepackage{xcolor}
\usepackage{tikz}
\usepackage{pgfplots}
\pgfplotsset{compat=1.17}
\usepgfplotslibrary{groupplots}

\hypersetup{
    colorlinks=true,
    linkcolor=blue!70!black,
    citecolor=blue!70!black,
    urlcolor=blue!70!black
}

\usepackage{enumitem}
\setlist[enumerate]{itemsep=4pt, parsep=\parskip, topsep=4pt}
\setlist[itemize]{itemsep=4pt, parsep=\parskip, topsep=4pt}

\newtheorem{theorem}{Theorem}[section]
\newtheorem{corollary}{Corollary}[theorem]
\newtheorem{remark}{Remark}[section]

\newcommand{\Cl}{\mathrm{Cl}}
\newcommand{\R}{\mathbb{R}}

\newcommand{\Spin}{\mathrm{Spin}}
\newcommand{\ReNum}{\mathrm{Re}}

\title{\textbf{The Geometry of Turbulence} \\[0.35em] \large Five-Dimensional Null-Cone Dynamics in Scale-Explicit Clifford Algebra}

\author{Bogdan Teaca\thanks{Contact: \texttt{bteaca@gmail.com}}}
\date{}

\begin{document}

\maketitle
\begin{abstract}
Fluid turbulence couples scales and transfers energy across a continuous eddy hierarchy, yet classical three-dimensional vector calculus treats scales implicitly---entangling intrinsic cascade dynamics with large-scale sweeping advection, intermittency, and viscous dissipation. Here, we elevate scale $s$ to a second timelike coordinate alongside 3D space $(x,y,z)$ and time $(t)$ inside the real Clifford algebra $\Cl_{3,2}(\R)$ (signature $+ + + - -$). Constraining fluid states to a 5D null cone unifies scale dilations, sweeping boosts, triad phase rotations, and vortex curvature into linear $\mathrm{Spin}(3,2)$ rotors governed by a single quadratic Casimir invariant. Within this unified geometry, we explain foundational turbulence phenomena without additional fitting parameters: scale-invariant inertial cascade flux, Kraichnan's sweeping decorrelation, geometric depletion of nonlinearity with analytical Smagorinsky constant ($3^{-2/3}$), spontaneous stochasticity and Richardson's $t^3$ pair dispersion, viscous arrest of self-similar Leray blowup ($s_* = \eta_K$), fast viscosity-independent vortex reconnection, subcritical pipe transition ($\delta_c \propto \mathrm{Re}^{-1}$) and puff length, and Prandtl--von K\'arm\'an's logarithmic boundary layer. Beyond these, we also find novel results: parameter-free spatial ($s_* = 3^{1/2}\eta_K$) and temporal ($\tau_* = 3^{1/3}\tau_\eta$) dissipation horizons; an exact unit-circle intermittency law, locking local multifractal roughness and triad phase coherence ($h^2 + \beta^2 = 1$); a moment-invariant temporal cutoff ($\approx 1.445\,\tau_\eta$); and a Casimir enstrophy--cascade coupling law, alongside a drop-in 3D subgrid closure and a parameter-free DNS crossing test.
\end{abstract}

\section{Introduction}
Three-dimensional turbulence is defined by its multi-scale structure: kinetic energy injected at a macroscopic integral eddy scale $\ell_0$ transfers with a mean flux rate $\epsilon$ across a continuous hierarchy of eddies of size $\ell$ down to the Kolmogorov viscous microscale $\eta_K = (\nu^3 / \epsilon)^{1/4}$, where molecular kinematic viscosity $\nu$ converts mechanical energy into heat. In classical continuum mechanics, however, scale is not an explicit coordinate of the governing incompressible Navier--Stokes equations:
\begin{equation}
    \partial_t \mathbf{u} + (\mathbf{u} \cdot \nabla)\mathbf{u} = -\frac{1}{\rho}\nabla p + \nu \nabla^2 \mathbf{u}, \qquad \nabla \cdot \mathbf{u} = 0.
    \label{eq:navier_stokes}
\end{equation}
Instead, scale relationships are embedded implicitly inside the nonlinear convective term $(\mathbf{u} \cdot \nabla)\mathbf{u}$ and must be extracted post hoc via spatial coarse-graining, wavelet decompositions, or Fourier shell projections. Because scale is mixed implicitly into space and time, four structural obstacles arise in standard 3D vector calculus:
\begin{enumerate}
    \item \textbf{Sweeping vs.\ Cascade Entanglement:} Large-scale energy-containing eddies advect small eddies of size $\ell$ across fixed Eulerian points at velocity $\mathbf{U}_0$, masking intrinsic cascade turnover times $\tau(\ell)$ behind random sweeping decorrelation $\tau_{\mathrm{sweep}}(\ell) \sim \ell / U_0$ \cite{Kraichnan1964,Chen1989}.
    \item \textbf{Pseudovector Artifacts:} Representing vorticity $\boldsymbol{\omega} = \nabla \times \mathbf{u}$ as an axial vector via the 3D cross product obscures its true geometric nature as an oriented 2D plane of rotation (bivector) and hides its coupling to 3D helicity volumes \cite{Hestenes1966,Doran2003,Castro2020}. This obscures the geometric depletion of nonlinearity (alignment of velocity and vorticity) and topological helicity constraints.
    \item \textbf{Broken Conformal Symmetry:} While inertial-range turbulence exhibits statistical scale invariance \cite{Polyakov1993,Falkovich1993}, viscous dissipation at $\eta_K$ and finite boundary conditions explicitly break 3D conformal symmetry.
    \item \textbf{Closure and Singularity Opacity:} Coarse-graining small scales leaves unclosed Reynolds stresses, while intense vortex stretching blurs the boundary between smooth dynamics, anomalous intermittency, and candidate finite-time singularities.
\end{enumerate}

To disentangle scale from space and time explicitly, we lift incompressible fluid dynamics from 3D Euclidean space into a five-dimensional conformal framework governed by the real Clifford algebra $\Cl_{3,2}(\R)$ (signature $+ + + - -$). Because a single spatial point in a turbulent flow simultaneously hosts overlapping eddies of all sizes $\ell$, we promote the coarse-graining resolution $s$ to a continuous, second timelike coordinate alongside 3D space $(x, y, z)$ and laboratory time $(t)$. Constraining fluid states to a 5D null cone $\mathcal{N}_5$ (i.e., $x^2 \!+\! y^2 \!+\! z^2 \!-\! (ct)^2 \!-\! s^2 \!=\! 0$, for a characteristic reference speed $c$) \cite{Bars2001} unifies scale dilations, random sweeping boosts, and triad phase evolution into linear conformal rotations governed by an exact 5D Casimir conservation law.

Equipped with this scale-explicit geometry, we systematically confront nine foundational open problems in three-dimensional turbulence where classical vector calculus stalls: determining exact, parameter-free spatial and temporal viscous dissipation cutoffs alongside anomalous energy dissipation; disentangling large-scale random sweeping from intrinsic cascade dynamics; closing subgrid-scale stresses via geometric depletion of nonlinearity; relating multifractal intermittency exponents to an exact unit-circle phase-locking law; explaining non-unique Lagrangian trajectories and explosive pair dispersion via spontaneous stochasticity; testing whether viscosity and geometric alignment arrest finite-time Leray singularities; deriving fast, viscosity-independent vortex reconnection through topological trivector surgery; identifying the nonlinear phase-space threshold and puff scaling governing subcritical laminar-to-turbulent transition; and recovering wall-bounded logarithmic boundary-layer profiles from conformal gauge locking.

The remainder of this paper is organized as follows. Section~2 develops the scale-explicit $\Cl_{3,2}(\R)$ geometry, characteristic eddy scales, conformal rotors, and 5D Casimir conservation laws. Sections~3 through 11 address each of these nine problems sequentially, opening with its classical three-dimensional hydrodynamic formulation before deriving its parameter-free resolution on the 5D null cone $\mathcal{N}_5$. Finally, Section~12 summarizes our main findings and outlines directions for future analytical and numerical work.

\section{Scale-Explicit Geometry and the 5D Null Cone}
Because Clifford (geometric) algebra and two-time conformal geometry are not standard tools in fluid dynamics, we expect most readers to be encountering this formalism for the first time. Throughout this section, we therefore prioritize physical intuition, geometric analogies, and explicit step-by-step explanations over formal algebraic brevity so that the framework remains accessible to the broader turbulence community. Readers seeking a compact, self-contained summary of the underlying axioms, blade identities, and rotor conjugation rules will find a complete mathematical reference in Appendix~\ref{app:cl32}.

\subsection{The $\Cl_{3,2}(\R)$ Basis and Coordinate System}
To separate multi-scale cascade dynamics from spatial advection, we embed three-dimensional fluid mechanics into the 32-dimensional real Clifford algebra $\Cl_{3,2}(\R)$ with metric signature $(+ + + - -)$. Rather than viewing a turbulent flow solely as a time-evolving field in 3D space, we represent it on a five-dimensional coordinate manifold $(x, y, z, t, s)$ spanned by five mutually orthogonal basis vectors $\{e_1, e_2, e_3, e_4, e_5\}$. An arbitrary event-scale point in this 5D space is represented by the Grade-1 multivector $X = \mathbf{x} + (ct)e_4 + s e_5$, whose coordinates decompose across three distinct physical sectors:
\begin{itemize}
    \item \textbf{3D Euclidean Space ($e_1, e_2, e_3$):} Spatial coordinates carry positive signature ($e_1^2 = e_2^2 = e_3^2 = +1$), defining position $\mathbf{x} = x e_1 + y e_2 + z e_3$, radial distance $r = \|\mathbf{x}\| = \sqrt{x^2 + y^2 + z^2}$, and the $\mathrm{SO}(3)$-covariant unit radial vector $\hat{\mathbf{r}} \equiv \mathbf{x}/r$ with $\hat{\mathbf{r}}^2 = +1$ for $\mathbf{x} \neq 0$.
    \item \textbf{Chronological Clock Time ($e_4$):} Laboratory time $t$ is assigned to a timelike axis ($e_4^2 = -1$) via $ct = -(X \cdot e_4)$, where $c$ is a characteristic reference velocity (such as sound speed or outer velocity $U_0$; in the incompressible Galilean limit, $U_0 / c \to 0$).
    \item \textbf{Resolution Scale Coordinate ($e_5$):} Coarse-graining resolution $s = -X \cdot e_5$ is assigned to a second timelike axis ($e_5^2 = -1$). Physically, varying $s$ sweeps a continuous filter window across the flow, isolating structures at resolution $s$ without altering $(x, y, z, t)$. Introducing the logarithmic cascade depth $\lambda = \ln(s / s_0)$ yields the scale-covariant dilation derivative $\partial_\lambda = s \partial_s$, which measures fractional changes per logarithmic octave of scale so that scale-invariant power laws appear as uniform translations in $\lambda$.
\end{itemize}

Algebraic operations on this manifold are governed by the associative \emph{geometric product}, which unites the symmetric inner product and antisymmetric outer (wedge) product for any two vectors $a, b$:
\begin{equation}
    a b = a \cdot b + a \wedge b, \qquad a \cdot b = \frac{1}{2}(ab + ba), \qquad a \wedge b = \frac{1}{2}(ab - ba).
\end{equation}
Evaluated on the orthonormal basis vectors $\{e_1, e_2, e_3, e_4, e_5\}$, the metric inner product is $e_i \cdot e_j = \mathrm{diag}(+1, +1, +1, -1, -1)_{ij}$, while distinct orthogonal basis vectors have zero inner product and anticommute:
\begin{equation}
    e_i^2 = e_i \cdot e_i = \pm 1, \qquad e_i e_j = e_i \wedge e_j = -e_j e_i \quad (i \neq j).
\end{equation}
Repeated wedge products generate a 32-dimensional graded hierarchy of multivector blades (Table~1). Within the 3D spatial subalgebra $\Cl_{3,0} \subset \Cl_{3,2}$, velocity is a Grade-1 vector $u = u_x e_1 + u_y e_2 + u_z e_3$, vorticity is an oriented Grade-2 plane bivector $\Omega = \nabla \wedge u$, and helicity density is a Grade-3 volume trivector $H = u \wedge \Omega$. Using reciprocal frame vectors ($e^i = e_i$ for $i=1,2,3$; $e^4 = -e_4$; $e^5 = -e_5$), the 5D vector derivative unifies spatial gradients, time evolution, and scale transport into a single operator:
\begin{equation}
    D = \nabla - \frac{1}{c} e_4 \partial_t - e_5 \partial_s, \qquad \nabla = e_1 \partial_x + e_2 \partial_y + e_3 \partial_z.
\end{equation}

\begin{table}[htb]
\centering
\renewcommand{\arraystretch}{1.2}
\setlength{\tabcolsep}{2pt}
\begin{tabular*}{\textwidth}{@{\extracolsep{\fill}}clcp{0.63\textwidth}@{}}
\toprule
\textbf{Grade} & \textbf{Basis Blades} & \textbf{Dim.} & \textbf{Geometric / Physical Role in Turbulence} \\
\midrule
0 & $1$ & 1 & Kinetic energy density, pressure, Casimir invariants ($C_2, C_4$) \\
1 & $e_i$ & 5 & Velocity vectors ($u$), conformal position ($X$), wavevector ($P$) \\
2 & $e_i \wedge e_j$ & 10 & Vorticity ($\Omega$), sweeping boosts ($\mathcal{K}_{\mathbf{r}}$), dilation ($\mathcal{E}_{\mathbf{r}}$), phase ($\mathcal{J}$) \\
3 & $e_i \wedge e_j \wedge e_k$ & 10 & Helicity density ($H = u \wedge \Omega$), conformal vortex rings/lines \\
4 & $e_i \wedge e_j \wedge e_k \wedge e_l$ & 5 & Dual vectors, quartic Casimir 4-forms ($L \wedge L$), flux 4-forms \\
5 & $I = e_1 e_2 e_3 e_4 e_5$ & 1 & Oriented 5D spacetime-scale volume element ($I^2 = +1$) \\
\bottomrule
\end{tabular*}
\caption{Grade decomposition of the 32-dimensional algebra $\Cl_{3,2}(\R)$ (additional generators and invariants listed here are defined later in Section~2).}
\end{table}

\subsection{Coordinates $(t, s)$ vs.\ Physical Eddy Scales $(\ell, \tau)$} \label{sec:observer_scales}
A central advantage of $\Cl_{3,2}(\R)$ is separating independent observer coordinates $(t, s)$ from the intrinsic physical scales $(\ell, \tau)$ of turbulent eddies:
\begin{itemize}
    \item \textbf{Physical Eddy Length Scale ($\ell$ and $\ell_s$):} The physical diameter of an eddy is defined by a Euclidean spatial separation $\ell \equiv \sqrt{(\Delta\mathbf{x})^2} = \|\Delta\mathbf{x}\|$. Evaluating the fluid field at resolution coordinate $s$ on a constant-time slice ($\Delta t = 0$) isolates coherent eddies of diameter $\ell_s = s$, bounded above by the integral forcing scale $\ell_0 = s_0$ and below by the Kolmogorov viscous microscale $\eta_K = (\nu^3 / \epsilon)^{1/4}$, with scale separation ratio $\ell_0 / \eta_K \sim \ReNum^{3/4}$ for integral Reynolds number $\ReNum = U_0 \ell_0 / \nu$.
    \item \textbf{Intrinsic Eddy Turnover Time ($\tau$ and $\tau_\ell$):} Unlike uniform clock time $t$, an eddy's internal turnover time $\tau(\ell_s)\equiv \tau(\mathbf{x}, t, s=\ell_s)$ is the proper rotation period in the $(e_4, e_5)$ two-time phase plane ($\mathcal{J} = e_4 e_5$, $\mathcal{J}^2 = -1$):
    \begin{equation}
        \tau(\ell_s) \equiv \frac{1}{\|\Omega(s)\|} = \frac{\ell_s}{\|u(s)\|} = \tau_\eta \left(\frac{\ell_s}{\eta_K}\right)^{1 - h(s)},
        \label{eq:kolmogorov_time}
    \end{equation}
    where $u(s)\equiv u(\mathbf{x}, t, s)$ and $\Omega(s)\equiv\Omega(\mathbf{x}, t, s)$ denote the scale-resolved velocity increment and vorticity bivector at $(\mathbf{x}, t, s)$, $h(s)\equiv h(\mathbf{x}, t, s)$ is the local H\"older scaling exponent ($h = 1/3$ for homogeneous Kolmogorov scaling), $\tau_\eta = (\nu / \epsilon)^{1/2}$ is the viscous timescale, and $\tau_{\mathrm{sweep}}(\ell_s) \sim \ell_s / U_0$ is the Eulerian random sweeping time.
\end{itemize}

Operationally, lifting a classical 3D velocity field $u(\mathbf{x}, t)$ onto the $e_5$ axis via a band-pass (or wavelet) coarse-graining kernel $G_s$ of width $s$, i.e., $u(\mathbf{x}, t, s) = (G_s * u)(\mathbf{x}, t)$, replaces global two-point correlation integrals with local differential measurements. Evaluating the filtered vorticity bivector $\Omega(s) = \nabla \wedge u(s)$ and scale-covariant dilation derivative $\partial_\lambda u = s \partial_s u(s)$ at any chosen resolution $s$ directly yields the local eddy diameter $\ell_s = s$, turnover time $\tau(\ell_s) = \|\Omega(s)\|^{-1} = s / \|u(s)\|$, and local scaling exponent $h(s) = \|\partial_\lambda u\| / \|u\| = s\|\partial_s u\| / \|u\|$.

\subsection{The 5D Null Cone ($\mathcal{N}_5$) and Conic Gauge Slicings}
\begin{figure}[h]
\centering
\begin{tikzpicture}[scale=1.02, >=stealth]
    \draw[->, thick, gray!75] (-3.8,0) -- (4.1,0) node[right, black] {$ct$};
    \draw[->, thick, gray!75] (0,-0.4) -- (0,4.5) node[above, black] {$r = \|\mathbf{x}\|$};
    \draw[->, thick, gray!75] (1.1,0.55) -- (-2.1,-1.05) node[below left, black] {$s$};
%
    \shade[left color=gray!14, right color=gray!24, opacity=0.70]
        (0,0) -- (-3.00,2.904) arc (194.6:345.4:3.1 and 0.78) -- cycle;
    \fill[gray!10, opacity=0.45]
        (0,3.1) ellipse (3.1 and 0.78);
%
    \draw[thin, gray!55, dashed] (3.1,3.1) arc (0:180:3.1 and 0.78);
    \draw[thin, gray!55] (-3.1,3.1) arc (180:360:3.1 and 0.78);
%
    \draw[thick, black!85] (0,0) -- (-3.00,2.904);
    \draw[thick, black!85] (0,0) -- (3.00,2.904);
%
    \draw[very thick, blue!75!black, dashed]
        (2.55,2.55) arc (0:180:2.55 and 0.64);
    \draw[very thick, blue!75!black]
        (-2.55,2.55) arc (180:360:2.55 and 0.64);
    \node[blue!75!black, font=\small, align=left] at (-4.85, 3.50)
        {\textbf{Circular Slice} ($r = r_0$)\\$(ct)^2 + s^2 = r_0^2$};
%
    \draw[very thick, green!55!black, domain=-2.28:2.28, samples=100, smooth]
        plot ({\x - 0.18*(0.5*(\x*\x - 1))}, {0.5*(\x*\x + 1) - 0.10*(0.5*(\x*\x - 1))});
    \node[green!50!black, font=\small, align=left] at (4.65, 1.15)
        {\textbf{Parabolic Slice} ($r - s = 1$)\\$r = \frac{1}{2}[(ct)^2 + 1]$};
%
    \draw[very thick, red!75!black, domain=-2.55:2.55, samples=100, smooth]
        plot ({1.15 - 0.25*\x}, {sqrt(1.15*1.15 + \x*\x) - 0.14*\x});
    \node[red!75!black, font=\small, align=left] at (5.10, 4.0)
        {\textbf{Hyperbolic Slice} ($ct = ct_0$)\\$r^2 - s^2 = (ct_0)^2$};
%
    \fill[black] (0,0) circle (2pt);
    \node[below right, font=\small] at (0.05,-0.05) {\textbf{Apex $X = 0$}};
\end{tikzpicture}
\caption{Projection of the forward 5D null cone $\mathcal{N}_5$ ($r^2 - (ct)^2 - s^2 = 0$) onto the $(ct, s, r)$ subspace, illustrating the three conic gauge slicings: the circular slice ($r = r_0$, blue) isolating bounded two-time phase oscillations, the parabolic light-cone slice ($r - s = 1$, green) recovering flat-space Euclidean fluid mechanics, and the hyperbolic slice ($ct = ct_0$, red) governing exponentially stretching cascades.}
\label{fig:null_cone_slices}
\end{figure}
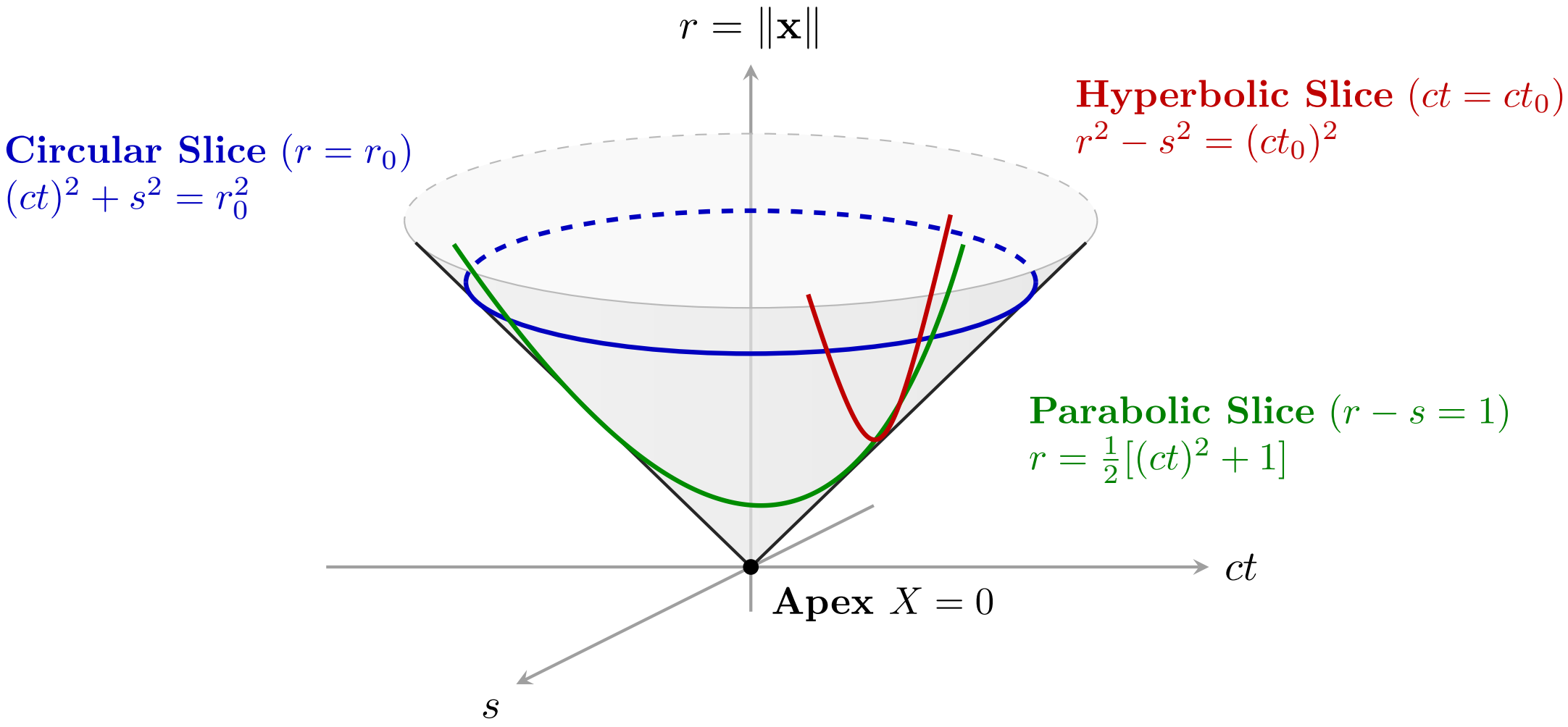

To project five-dimensional coordinates onto physical 3D fluid states without redundant degrees of freedom, we pair the unit radial vector $\hat{\mathbf{r}} = \mathbf{x}/r$ ($\hat{\mathbf{r}}^2 = +1$) with $e_5$ ($e_5^2 = -1$) to form an isotropic conformal null basis representing the conformal origin ($e_o$) and point at infinity ($e_\infty$):
\begin{equation}
    e_o(\hat{\mathbf{r}}) = \frac{1}{2}\big(e_5 - \hat{\mathbf{r}}\big), \qquad e_\infty(\hat{\mathbf{r}}) = e_5 + \hat{\mathbf{r}}, \qquad e_o^2 = e_\infty^2 = 0, \qquad e_o \cdot e_\infty = -1.
    \label{eq:null_basis}
\end{equation}
Following Two-Time (2T) physics \cite{Bars2001}, imposing the null-cone gauge constraint $X^2 = 0$ restricts 5D position-resolution vectors $X = r\hat{\mathbf{r}} + (ct)e_4 + s e_5$ to the \textbf{5D Null Cone} $\mathcal{N}_5$:
\begin{equation}
    \mathcal{N}_5 = \left\{ X = \mathbf{x} + (ct)e_4 + s e_5 \in \R^{3,2} \;\middle|\; \|\mathbf{x}\|^2 - (ct)^2 - s^2 = 0 \right\},
\end{equation}
which locks spatial radius, clock time, and resolution via $r^2 = (ct)^2 + s^2$ (note that on the forward cone $r, s > 0$, this enforces $r \ge s$). Intersecting $\mathcal{N}_5$ with gauge-fixing hyperplanes $X \cdot n = \mathrm{const}$ for spacelike ($n^2 > 0$), null ($n^2 = 0$), and timelike ($n^2 < 0$) reference vectors $n$ carves out three physical regimes as conic sections (Fig.~\ref{fig:null_cone_slices}):
\begin{enumerate}
    \item \textbf{Circular Slice ($X \cdot \hat{\mathbf{r}} = r_0 \implies r = r_0$):} Intersecting $\mathcal{N}_5$ with a spacelike hyperplane isolates bounded two-time phase oscillations $(ct)^2 + s^2 = r_0^2$ at a fixed eddy radius $r_0$.
    \item \textbf{Parabolic Light-Cone Slice ($X \cdot e_\infty(\hat{\mathbf{r}}) = +1 \implies r - s = 1$):} Intersecting $\mathcal{N}_5$ with a null hyperplane projects onto a quadratic paraboloid ($r = \frac{1}{2}[(ct)^2 + 1] > 0$), recovering flat-space Euclidean kinetic energy ($\frac{1}{2}\rho u^2$) and the incompressible Navier--Stokes equations.
    \item \textbf{Hyperbolic Slice ($X \cdot e_4 = -ct_0 \implies ct = ct_0$):} Intersecting $\mathcal{N}_5$ with a timelike hyperplane yields hyperbolas $r^2 - s^2 = (ct_0)^2$, governing exponentially stretching cascades and negatively curved boundaries.
\end{enumerate}

Crucially, all three slicings represent physical conformal duals of the same master 5D dynamics rather than mathematical artifacts: only the null parabolic slice induces a flat Euclidean $\R^3$ metric recovering standard laboratory-frame Navier--Stokes flow (e.g., wind-tunnel or periodic box turbulence), whereas the spacelike and timelike slices project onto curved spherical ($S^2$) shell-phase dynamics (e.g., planetary atmospheres and oceans) and constant-time hyperbolic ($\mathbb{H}^3$) stretching geometries (e.g., instantaneous spatial snapshots and chaotic filament stretching), respectively. Moreover, because these slicings are linked by $\Spin(3,2)$ conformal transformations (Section~2.4), the circular and hyperbolic gauges also apply locally to individual coherent eddies and straining filaments embedded within a globally flat, periodic Euclidean domain. This local coexistence of flat advection, compact phase rotation, and hyperbolic stretching showcases the wildly heterogeneous behavior of turbulence and underscores the necessity of making scale dependence an explicit geometric coordinate rather than obscuring these dynamics inside implicit 3D derivatives.

\subsection{Conformal Rotors}
In standard 3D fluid mechanics, changing resolution scale, shifting into a moving reference frame, and tracking wave phases are treated as separate mathematical operations. In $\Cl_{3,2}(\R)$, all three become simple geometric rotations (called \emph{rotors}) in the $(\hat{\mathbf{r}}, e_4, e_5)$ subspace. Just as a standard 3D rotation occurs inside a 2D spatial plane (such as $e_1e_2=e_1 \wedge e_2$), each turbulence transformation is generated by an elementary bivector (oriented plane) pairing two coordinates:
\begin{itemize}
    \item \textbf{Scale Dilation Bivector ($\mathcal{E}_{\mathbf{r}} = \hat{\mathbf{r}} e_5$, $\mathcal{E}_{\mathbf{r}}^2 = +1$):} Pairs radial space with resolution scale $s$. Rotating in this hyperbolic bivector plane acts as a conformal scale selector---uniformly magnifying or reducing spatial and resolution coordinates together to zoom across eddy sizes while preserving all angles and shapes without deforming the fluid.
    \item \textbf{Sweeping Boost Bivector ($\mathcal{K}_{\mathbf{r}} = \hat{\mathbf{r}} e_4$, $\mathcal{K}_{\mathbf{r}}^2 = +1$):} Pairs radial space with clock time $t$. Rotating in this bivector plane tilts space into time, shifting the observer into a moving reference frame (a Galilean/Lorentz velocity boost).
    \item \textbf{Two-Time Phase Bivector ($\mathcal{J} = e_4 e_5$, $\mathcal{J}^2 = -1$):} Pairs clock time $t$ with resolution scale $s$. Because both axes are timelike, this bivector squares to $-1$ just like the imaginary unit $i$, generating circular wave-phase oscillations between time and scale without requiring external complex numbers.
\end{itemize}
Under the commutator $[A, B] \equiv AB - BA$, these three generators form a closed $\mathrm{SO}(1,2) \cong \mathrm{SL}(2,\R)$ algebra:
\begin{equation}
    [\mathcal{E}_{\mathbf{r}}, \mathcal{J}] = 2\mathcal{K}_{\mathbf{r}}, \qquad [\mathcal{J}, \mathcal{K}_{\mathbf{r}}] = 2\mathcal{E}_{\mathbf{r}}, \qquad [\mathcal{K}_{\mathbf{r}}, \mathcal{E}_{\mathbf{r}}] = -2\mathcal{J}.
    \label{eq:so12_algebra}
\end{equation}
Physically, this closure means that scale changes, advection, and phase evolution are not independent effects---applying any two automatically induces the third, unifying them inside a single symmetry group.

To describe turbulent flows beyond purely radial ($\hat{\mathbf{r}}$) transformations and capture motion along an arbitrary velocity direction, we specify four physical parameters alongside their corresponding geometric generators:
\begin{itemize}
    \item \textbf{Logarithmic Scale Depth ($\lambda = \ln(s/s_0)$):} Measures the number of scale octaves separating the target resolution $s$ from the integral forcing scale $s_0$. We use a logarithm because multiplicative scale zooms ($s \to e^\lambda s$) become simple additive shifts in $\lambda$.
    \item \textbf{Directional Sweeping Boost ($\mathcal{K}_{\mathbf{u}} = \hat{\mathbf{u}} e_4$ and rapidity $\chi = \operatorname{artanh}(U_0 / c)$):} Because large-scale eddies sweep small eddies along an arbitrary velocity vector $\mathbf{U}_0 = U_0 \hat{\mathbf{u}}$, we orient the boost plane along the sweeping direction $\hat{\mathbf{u}}$ (which still closes inside the full $\mathrm{SO}(3,2)$ algebra via $[\mathcal{K}_{\mathbf{u}}, \mathcal{E}_{\mathbf{r}}] = -2(\hat{\mathbf{u}} \cdot \hat{\mathbf{r}})\mathcal{J}$ and simplifies to $-2\mathcal{J}$ whenever $\hat{\mathbf{u}} = \hat{\mathbf{r}}$) and measure the dimensionless advection strength by the boost rapidity $\chi$ (which reduces to $\chi \approx U_0 / c$ in the incompressible limit $U_0 \ll c$).
    \item \textbf{Triad Phase Angle ($\phi$):} Measures the angular phase shift in the two-time plane $\mathcal{J} = e_4 e_5$, tracking how interacting wave triads synchronize or dephase across scales.
    \item \textbf{Special Conformal Generator ($b \wedge e_o$):} Pairs a spatial curvature vector $b \in \Cl_{3,0}$ with the conformal origin $e_o$ from Eq.~\eqref{eq:null_basis}. Because realistic turbulent eddies are curved rather than flat, this generator introduces spatially varying magnification. Crucially, since $e_o$ is null ($e_o^2 = 0$), this bivector is nilpotent ($(b \wedge e_o)^2 = 0$).
\end{itemize}

Exponentiating a unit bivector plane $B$ by a scalar parameter $\theta$ produces a $\mathrm{Spin}(3,2)$ rotor $R = e^{\pm \theta B/2}$ (where the half-angle factor ensures that the two-sided product rotates vectors by the full angle $\theta$). Analogous to an orthogonal similarity transform ($RMR^T$) in matrix algebra, a rotor transforms any multivector $M$ via the two-sided sandwich product $M \mapsto R M \tilde{R}$, where $\tilde{R}$ reverses the order of basis vectors so that $R\tilde{R} = 1$, preserving all inner products and algebraic grades. Applying this exponential map to each generator yields the four fundamental turbulence rotors:
\begin{itemize}
    \item \textbf{Isotropic Scale Dilation ($D_\lambda$):} Zooms all three spatial axes equally ($\mathbf{x}' = e^\lambda \mathbf{x}$, $\ell' = e^\lambda \ell$) to compare large and small eddies directly:
    \begin{equation}
        D_\lambda = e^{-\frac{\lambda}{2}\mathcal{E}_{\mathbf{r}}} = \cosh\frac{\lambda}{2} - \mathcal{E}_{\mathbf{r}}\sinh\frac{\lambda}{2}.
        \label{eq:rotor_dilation}
    \end{equation}
    \item \textbf{Random Sweeping Boost ($B_U$):} Shifts into a frame co-moving at velocity $\mathbf{U}_0$, removing large-scale advective sweeping:
    \begin{equation}
        B_U = e^{-\frac{\chi}{2}\mathcal{K}_{\mathbf{u}}} = \cosh\frac{\chi}{2} - \mathcal{K}_{\mathbf{u}}\sinh\frac{\chi}{2}.
        \label{eq:rotor_boost}
    \end{equation}
    \item \textbf{Triad Phase Rotor ($R_\phi$):} Advances internal wave phases by angle $\phi$ in the $\mathcal{J}$ plane to track nonlinear triad coherence:
    \begin{equation}
        R_\phi = e^{\frac{\phi}{2}\mathcal{J}} = \cos\frac{\phi}{2} + \mathcal{J}\sin\frac{\phi}{2}.
    \end{equation}
    \item \textbf{Special Conformal Rotor ($K_b$):} Applies a position-dependent rescaling that bends straight vortex sheets into curved filaments:
    \begin{equation}
        K_b = e^{b \wedge e_o} = 1 + b \wedge e_o,
    \end{equation}
    where the exponential series terminates cleanly at first order because $(b \wedge e_o)^2 = 0$.
\end{itemize}

\subsection{Casimir Conservation Law}
Just as ordinary angular momentum in mechanics is formed by wedging position and momentum ($\mathbf{x} \wedge \mathbf{p}$) to measure rotational motion, we wedge the 5D position-scale vector $X \in \mathcal{N}_5$ with the conjugate 5D spectral wavevector $P = \mathbf{k} + (\omega / c)e_4 + k_s e_5$, where $\mathbf{k}$ is the spatial wavevector, $\omega$ is angular frequency, and $k_s$ is the scale wavenumber conjugate to $s$. For a coherent eddy wavepacket represented by a single null ray $X \wedge P$ ($X^2 = P^2 = X \cdot P = 0$) with characteristic strain frequency $\omega_0$, their dimensionally normalized wedge product (carrying physical units of $[T^{-1}]$) produces the generalized 5D angular-momentum bivector:
\begin{equation}
    L = \omega_0 (X \wedge P) = \Omega_{\mathrm{vort}} + \mathcal{K}_{\mathrm{sweep}} + \mathcal{D}_{\mathrm{scale}} + \mathcal{J}_{\mathrm{phase}}.
    \label{eq:angular_momentum_L}
\end{equation}
Its 10 independent plane components split into four physical turbulence budgets: 3 spatial vorticity bivectors ($\Omega_{\mathrm{vort}}$), 3 sweeping-advection components ($\mathcal{K}_{\mathrm{sweep}}$), 3 scale-cascade fluxes ($\mathcal{D}_{\mathrm{scale}}$), and 1 two-time phase component ($\mathcal{J}_{\mathrm{phase}}$).

Because every mode passing through a fixed event-scale point $X \in \mathcal{N}_5$ satisfies the null-cone transversality condition $X \cdot P_i = 0$ (which is linear in $P_i$), any local multi-mode superposition with dimensionless spectral weights $c_i$,
\[
    L(X) = \omega_0\, X \wedge \sum_i c_i P_i \equiv \omega_0 \bigl(X \wedge P_{\mathrm{tot}}(X)\bigr),
\]
remains a simple null bivector at $X$:
\[
    L(X)^2 = \omega_0^2 \bigl[(X \cdot P_{\mathrm{tot}})^2 - X^2 P_{\mathrm{tot}}^2\bigr] = 0,
\]
enforcing the pointwise null-cone Casimir balance $C_2(X) = 0$ even when $P_{\mathrm{tot}}^2 \neq 0$ (whereas integrating $L$ across extended spacetime-scale volumes $X_a \neq X_b$ introduces non-zero cross-terms $X_a \cdot X_b \neq 0$, leaving $C_2$ as a conserved $\mathrm{Spin}(3,2)$ invariant). In classical mechanics, the squared norm of angular momentum is a conserved Casimir invariant; here, because same-signature bivectors ($\Omega_{\mathrm{vort}}$ and $\mathcal{J}_{\mathrm{phase}}$) square to $-1$ whereas mixed-signature bivectors ($\mathcal{D}_{\mathrm{scale}}$ and $\mathcal{K}_{\mathrm{sweep}}$) square to $+1$, setting $-\langle L(X)^2 \rangle_0 = 0$ forces the four local turbulence budgets to satisfy an exact $\mathrm{SO}(3,2)$ \textbf{Quadratic Casimir conservation law}:
\begin{equation}
    C_2 = \|\Omega_{\mathrm{vort}}\|^2 + \|\mathcal{J}_{\mathrm{phase}}\|^2 - \|\mathcal{D}_{\mathrm{scale}}\|^2 - \|\mathcal{K}_{\mathrm{sweep}}\|^2 = 0.
    \label{eq:casimir_c2}
\end{equation}
Physically, Eq.~\eqref{eq:casimir_c2} serves as an exact conservation budget across scales: at every point on $\mathcal{N}_5$, local spatial enstrophy ($\|\Omega_{\mathrm{vort}}\|^2$; the squared intensity of fluid rotation) and wave-triad phase coherence ($\|\mathcal{J}_{\mathrm{phase}}\|^2$; phase locking between interacting modes) are strictly balanced by scale-cascade flux ($\|\mathcal{D}_{\mathrm{scale}}\|^2$; kinetic energy transfer across eddy sizes) and sweeping advection ($\|\mathcal{K}_{\mathrm{sweep}}\|^2$; random sweeping transport by large-scale eddies).

At a single event-scale point $X$, the simple bivector $L(X) = \omega_0 (X \wedge P_{\mathrm{tot}}(X))$ satisfies $L(X) \wedge L(X) = 0$ identically, making the higher-order quartic $\mathrm{SO}(3,2)$ Casimir $C_4 = \langle (L \wedge L)^2 \rangle_0$ vanish locally. Across extended spacetime-scale volumes ($L = \sum_a \omega_a X_a \wedge P_a$), $C_4$ measures non-trivial multi-scale chiral cross-coupling alongside the Grade-3 topological helicity invariants ($H = u \wedge \Omega$) \cite{Moffatt1969}.

\section{Dissipation-Crossover Laws and Viscous UV Cutoffs} \label{sec:viscous_crossover}
Unlike idealized scale-invariant conformal field theories \cite{Falkovich1993}, real fluid turbulence is bounded at small scales by molecular viscosity $\nu$, which terminates the inertial cascade near the Kolmogorov microscale $\eta_K = (\nu^3 / \epsilon)^{1/4}$ and timescale $\tau_\eta = (\nu / \epsilon)^{1/2}$. However, the transition from inertial energy transfer to viscous thermalization is neither instantaneous nor uniform. Near $k\eta_K \approx 0.1\text{--}0.6$, empirical energy spectra exhibit a characteristic pile-up known as the \textbf{spectral bottleneck} \cite{Donzis2010}, where viscous suppression of nonlinear triad transfer slows down the cascade before exponential damping sets in. In multifractal turbulence, higher-order statistical moments $S_q(\ell_s)$ sample increasingly intense velocity gradients, shifting the effective viscous cutoff deeper into smaller scales (the \textbf{intermediate dissipation range} \cite{Frisch1991}). Determining exact, parameter-free spatial and temporal crossover horizons remains a central problem.

\subsection{Spatial and Temporal Conformal Dissipation-Crossover Theorems}
Within $\Cl_{3,2}(\R)$, the exact geometric tipping point where coherent inertial energy transfer collapses into viscous thermalization is determined without empirical fitting parameters by the 5D null-cone Casimir conservation law ($C_2 = 0$, Eq.~\eqref{eq:casimir_c2}). We establish these spatial and temporal crossover horizons in the theorems below.

\begin{theorem}[Spatial Conformal Dissipation-Crossover Law]\label{thm:spatial_crossover}
In the co-moving Lagrangian frame ($\mathcal{K}_{\mathrm{sweep}} = 0$) on $\mathcal{N}_5$ ($C_2 = 0$), a turbulent eddy with local H\"older scaling exponent $h < 1$, Kolmogorov viscous microscale $\eta_K = (\nu^3 / \epsilon)^{1/4}$, and viscous cutoff steepness $p > 0$ experiences a breakdown of coherent triad phase locking ($\|\mathcal{J}_{\mathrm{phase}}\|^2 \to 0$) at the critical spatial crossover scale
\begin{equation}\label{eq:spatial_crossover}
    s_* = \eta_K \left(\frac{p}{1 - h}\right)^{\frac{1}{p}}.
\end{equation}
\end{theorem}

\begin{proof}
In the sweeping-free Lagrangian frame ($\mathcal{K}_{\mathrm{sweep}} = 0$), the 5D Casimir conservation law (Eq.~\eqref{eq:casimir_c2}) reduces to the exact balance $\|\mathcal{J}_{\mathrm{phase}}(s)\|^2 = \|\Omega_{\mathrm{vort}}(s)\|^2 - \|\mathcal{D}_{\mathrm{scale}}(s)\|^2$. Unlike passive kernel smoothing of a static field, the Casimir constraint $C_2 = 0$ dynamically couples the scale-dilation derivative $\partial_s u(s)$ to nonlinear rotational enstrophy $\|\Omega_{\mathrm{vort}}(s)\|^2$ and two-time triad phase coherence $\|\mathcal{J}_{\mathrm{phase}}(s)\|^2$. For an eddy of scale $s$ with dimensionally consistent velocity amplitude $u(s) = u_\eta (s/\eta_K)^h \exp[-(\eta_K/s)^p]$ (where $u_\eta = (\nu\epsilon)^{1/4}$ is the Kolmogorov velocity scale), spatial enstrophy scales as $\|\Omega_{\mathrm{vort}}(s)\|^2 = u(s)^2/s^2$ (Eq.~(5)), while differentiating $u(s)$ along $e_5$ gives:
\begin{equation}
    \partial_s u(s) = \left[\frac{h}{s} + \frac{p\,\eta_K^p}{s^{p+1}}\right] u(s) = \frac{1}{s}\left[h + p\left(\frac{\eta_K}{s}\right)^p\right] u(s).
\end{equation}
Squaring to obtain the scale-cascade flux density along $e_5$ yields:
\begin{equation}
    \|\mathcal{D}_{\mathrm{scale}}(s)\|^2 = (\partial_s u)^2 = \left[h + p\left(\frac{\eta_K}{s}\right)^p\right]^2 \frac{u(s)^2}{s^2}.
\end{equation}
Substituting both expressions into the Lagrangian Casimir balance gives:
\begin{equation}
    \|\mathcal{J}_{\mathrm{phase}}(s)\|^2 = \left(1 - \left[h + p\left(\frac{\eta_K}{s}\right)^p\right]^2\right) \frac{u(s)^2}{s^2}.
\end{equation}
In the inertial range ($s \gg \eta_K$, $h < 1$), $\|\Omega_{\mathrm{vort}}\|^2 > \|\mathcal{D}_{\mathrm{scale}}\|^2$, sustaining positive triad phase coherence ($\|\mathcal{J}_{\mathrm{phase}}\|^2 > 0$). In the deep dissipation range ($s \ll \eta_K$), exponential viscous damping forces $\|\mathcal{D}_{\mathrm{scale}}\|^2 > \|\Omega_{\mathrm{vort}}\|^2$, which would violate $\|\mathcal{J}_{\mathrm{phase}}\|^2 \ge 0$. The exact phase-collapse horizon $s = s_*$ occurs where $\|\mathcal{D}_{\mathrm{scale}}(s_*)\|^2 = \|\Omega_{\mathrm{vort}}(s_*)\|^2$:
\begin{equation}
    h + p\left(\frac{\eta_K}{s_*}\right)^p = 1 \implies \left(\frac{\eta_K}{s_*}\right)^p = \frac{1 - h}{p}.
\end{equation}
Solving for $s_*$ yields $s_* = \eta_K [p/(1 - h)]^{1/p}$.
\end{proof}

\begin{corollary}[Kolmogorov Spectral Bottleneck and Intermittency Shift] \label{cor:bottleneck}
For Gaussian viscous dissipation ($p = 2$) and homogeneous Kolmogorov scaling ($h = 1/3$), the coherent inertial cascade terminates at
\begin{equation}
    s_* = \eta_K \sqrt{\frac{2}{1 - 1/3}} = \sqrt{3}\,\eta_K \approx 1.732\,\eta_K,
\end{equation}
corresponding to wavenumber $k_* \eta_K \sim 1/\sqrt{3} \approx 0.577$. Because eddies larger than $s_*$ continue cascading energy downward while eddies smaller than $s_*$ are blocked from coherent nonlinear transfer, kinetic energy accumulates right at $s_* = \sqrt{3}\,\eta_K$, explaining the empirical spectral bottleneck peak observed near $k\eta_K \approx 0.5\text{--}0.6$. Inside singular vortex filaments ($h \to 0$), the cutoff shrinks to $s_* = \sqrt{2}\,\eta_K \approx 1.414\,\eta_K$, whereas in the smooth laminar limit ($h \to 1$), $s_* \to \infty$ identically.
\end{corollary}

\begin{remark}[Generalized Cutoff Steepness]
Different spectral dissipation profiles correspond to specific values of the cutoff exponent $p$: $p = 2$ gives Gaussian dissipation ($s_* = \eta_K \sqrt{2/(1 - h)}$), $p = 4/3$ corresponds to Pao's stretched-exponential spectrum ($s_* = \eta_K [4/(3(1 - h))]^{3/4}$) \cite{Pao1965}, and $p = 1$ corresponds to Kraichnan's simple exponential far-dissipation spectrum ($s_* = \eta_K / (1 - h)$) \cite{Kraichnan1959}.
\end{remark}

\begin{theorem}[Temporal Conformal Dissipation-Crossover Law]\label{thm:temporal_crossover}
Under Kolmogorov dynamic scaling $\tau(s) = \tau_\eta (s/\eta_K)^{1-h}$, where $\tau_\eta = (\nu / \epsilon)^{1/2}$ is the Kolmogorov dissipation timescale, the Lagrangian phase-coherence breakdown ($\|\mathcal{J}_{\mathrm{phase}}(\tau_*)\|^2 = 0$) occurs at the critical eddy turnover time
\begin{equation}
    \tau_* = \tau_\eta \left(\frac{p}{1 - h}\right)^{\frac{1-h}{p}}.
\end{equation}
\end{theorem}

\begin{proof}
Inverting $\tau(s) = \tau_\eta (s/\eta_K)^{1-h}$ gives $s(\tau) = \eta_K (\tau/\tau_\eta)^{1/(1-h)}$ and the differential operator identity $s\partial_s = (1 - h)\tau\partial_\tau$. Rewriting the velocity profile $u(s) = u_\eta (s/\eta_K)^h \exp[-(\eta_K/s)^p]$ in terms of $\tau$ yields $u(\tau) = u_\eta (\tau/\tau_\eta)^{h/(1-h)} \exp[-(\tau_\eta / \tau)^{p/(1-h)}]$. Applying $(1 - h)\tau\partial_\tau$ gives:
\begin{equation}
    s\partial_s u = (1 - h)\tau\partial_\tau u(\tau) = \left[h + p\left(\frac{\tau_\eta}{\tau}\right)^{\frac{p}{1-h}}\right] u(\tau).
\end{equation}
Dividing by $s(\tau)^2$ to form the Lagrangian Casimir norms yields $\|\Omega_{\mathrm{vort}}(\tau)\|^2 = u(\tau)^2 / s(\tau)^2$ and $\|\mathcal{D}_{\mathrm{scale}}(\tau)\|^2 = [h + p(\tau_\eta / \tau)^{p/(1-h)}]^2 u(\tau)^2 / s(\tau)^2$. Equating the two terms at $\tau = \tau_*$ cancels $u(\tau_*)^2 / s(\tau_*)^2$ and gives $h + p(\tau_\eta / \tau_*)^{p/(1-h)} = 1$, which solves directly to $\tau_* = \tau_\eta [p/(1 - h)]^{(1-h)/p}$.
\end{proof}

\subsection{Proposed Direct Numerical Simulation (DNS) Validation Protocol}
To enable direct testing of these predictions against 3D Direct Numerical Simulation (DNS) data, a velocity snapshot $\mathbf{u}(\mathbf{x})$ can be coarse-grained with a spatial Gaussian filter $G_s(\mathbf{r}) \propto \exp(-\|\mathbf{r}\|^2 / 2s^2)$ to obtain the scale-resolved velocity $\mathbf{u}_s = G_s * \mathbf{u}$ and vorticity $\boldsymbol{\omega}_s = \nabla \times \mathbf{u}_s$. Using the Clifford bivector norm $\|\Omega_{\mathrm{vort}}(\mathbf{x}, s)\| = |\boldsymbol{\omega}_s|/\sqrt{2}$ and the scale-cascade flux $\|\mathcal{D}_{\mathrm{scale}}(\mathbf{x}, s)\| = |\partial_s \mathbf{u}_s|$, the dimensionless Casimir ratio for moment order $q$ is defined as:
\begin{equation}
    \mathcal{R}_q(s) \equiv \frac{\big\langle \|\mathcal{D}_{\mathrm{scale}}(\mathbf{x}, s)\|^q \big\rangle}{\big\langle \|\Omega_{\mathrm{vort}}(\mathbf{x}, s)\|^q \big\rangle} = \frac{\big\langle |\partial_s \mathbf{u}_s|^q \big\rangle}{\big\langle 2^{-q/2}|\boldsymbol{\omega}_s|^q \big\rangle}.
\end{equation}
The empirical crossover $s_{*,q}^{\mathrm{DNS}}$ is extracted at $\mathcal{R}_q(s_{*,q}^{\mathrm{DNS}}) = 1$. For $q = 2$, substituting the Gaussian heat-kernel identity $\partial_s \mathbf{u}_s = s\nabla^2 \mathbf{u}_s$ and incompressibility ($\nabla^2 \mathbf{u}_s = -\nabla \times \boldsymbol{\omega}_s$) gives $|\partial_s \mathbf{u}_s|^2 = s^2 |\nabla \times \boldsymbol{\omega}_s|^2$, so the crossing condition $\mathcal{R}_2(s_{*,2}) = 1$ reduces to the exact ratio of filtered enstrophy to filtered palinstrophy:
\begin{equation}
    s_{*,2}^2 = \frac{1}{2}\frac{\big\langle |\boldsymbol{\omega}_{s_{*,2}}|^2 \big\rangle}{\big\langle |\nabla \times \boldsymbol{\omega}_{s_{*,2}}|^2 \big\rangle}.
\end{equation}
While Eq.~(24) is an exact kinematic identity of Gaussian filtering, evaluating $s_{*,2}^{\mathrm{DNS}}$ in turbulent DNS tests whether the dynamical Casimir balance ($\mathcal{R}_2 = 1$) locks onto the predicted bottleneck scale $s_* = \sqrt{3}\,\eta_K$ (Corollary~3.1.1).
For a multifractal velocity profile evaluated at resolution $s$ ($\ell_s = s$) with local H\"older exponent $h(\mathbf{x})$, viscous microscale $\eta_K$, and cutoff steepness $p > 0$ ($p = 2$ for Gaussian dissipation), differentiating along $e_5$ gives:
\begin{equation}
    \mathbf{u}(\mathbf{x}, s) = \mathbf{u}_0(\mathbf{x})\left(\frac{s}{s_0}\right)^{h(\mathbf{x})} e^{-\left(\frac{\eta_K}{s}\right)^p}, \qquad \partial_s \mathbf{u} = \frac{1}{s}\left[h(\mathbf{x}) + p\left(\frac{\eta_K}{s}\right)^p\right]\mathbf{u}.
\end{equation}
Subtracting the Kolmogorov baseline ($\frac{1}{3}\mathbf{u}$) from the scale-covariant derivative $s\partial_s \mathbf{u}$ isolates intermittency and viscous damping: $\delta \mathbf{u}_{\mathrm{anom}} = s\partial_s \mathbf{u} - \frac{1}{3}\mathbf{u} = (h(\mathbf{x}) - \frac{1}{3})\mathbf{u} + 2(\eta_K / s)^2 \mathbf{u}$ ($p = 2$). As an analytical verification benchmark, evaluating a swirling vortex filament $\mathbf{u}_0(\mathbf{x}) = U_0(-y e_1 + x e_2)/r$ ($U_0 = 10\text{ m/s}$, $\ell_0 = s_0 = 1.0\text{ m}$, $\eta_K = 0.01\text{ m}$, $(x, y) = (0.6, 0.8)\text{ m}$, $r = 1.0\text{ m}$, $h = 0.20$) at resolution $s = 0.02\text{ m}$ ($\ell_s = 0.02\text{ m}$) yields $\mathbf{u}(0.02) = (-2.137 e_1 + 2.849 e_2)\text{ m/s}$, $\partial_s \mathbf{u} = 35.0\,\mathbf{u}$, $s\partial_s \mathbf{u} = 0.70\,\mathbf{u}$, and $\delta \mathbf{u}_{\mathrm{anom}} = +0.3667\,\mathbf{u}$.

\section{Large-Scale Sweeping}
In the incompressible Navier--Stokes equations (Eq.~\eqref{eq:navier_stokes}), the quadratic convective acceleration $(\mathbf{u} \cdot \nabla)\mathbf{u}$ couples every spatial Fourier wavevector $\mathbf{k}$ to all triads $(\mathbf{k}, \mathbf{p}, \mathbf{q})$ satisfying $\mathbf{k} = \mathbf{p} + \mathbf{q}$. Because eddy size is never separated from spatial position in standard 3D vector calculus, the energy-containing eddies at the macroscopic forcing scale $s_0$ carry large velocities $\mathbf{U}_0$ that passively sweep small inertial-range eddies past fixed Eulerian points without distorting their internal structure \cite{Kraichnan1964, Chen1989}. As a result, two-time Eulerian velocity correlations decay on the fast advective sweeping timescale $\tau_{\mathrm{sweep}}(s) \sim s/U_0$ rather than the intrinsic Kolmogorov cascade turnover time $\tau(s) \sim \epsilon^{-1/3} s^{2/3}$ (Eq.~\eqref{eq:kolmogorov_time}), masking scale-invariant temporal dynamics.

\subsection{Gauge Elimination of Kraichnan Sweeping} \label{sec:sweeping_gauge}
In our $\Cl_{3,2}(\R)$ framework, Kraichnan's sweeping effect is not an empirical anomaly---it is a direct geometric consequence of the non-commuting $\mathrm{SO}(1,2)$ algebra (Eq.~\eqref{eq:so12_algebra}). Because the scale dilation generator ($\mathcal{E}_{\mathbf{r}} = \hat{\mathbf{r}} e_5$) and the two-time phase generator ($\mathcal{J} = e_4 e_5$) do not commute ($[\mathcal{E}_{\mathbf{r}}, \mathcal{J}] = 2\mathcal{K}_{\mathbf{r}}$), zooming across scales with $D_\lambda$ (Eq.~\eqref{eq:rotor_dilation}) automatically induces a spacetime sweeping boost ($\mathcal{K}_{\mathbf{r}} = \hat{\mathbf{r}} e_4$). We show here the algebraic details to highlight the need to track anticommutative quantities properly (i.e., a direct result of anticommutative basis elements):
\begin{equation}
\begin{aligned}
    D_\lambda \mathcal{J} \tilde{D}_\lambda &= \left(\cosh\frac{\lambda}{2} - \mathcal{E}_{\mathbf{r}}\sinh\frac{\lambda}{2}\right) \mathcal{J} \left(\cosh\frac{\lambda}{2} + \mathcal{E}_{\mathbf{r}}\sinh\frac{\lambda}{2}\right) \\
    &= \mathcal{J}\cosh^2\frac{\lambda}{2} - \big(\mathcal{E}_{\mathbf{r}}\mathcal{J} - \mathcal{J}\mathcal{E}_{\mathbf{r}}\big)\sinh\frac{\lambda}{2}\cosh\frac{\lambda}{2} - \mathcal{E}_{\mathbf{r}}\mathcal{J}\mathcal{E}_{\mathbf{r}}\sinh^2\frac{\lambda}{2} \\
    &= \mathcal{J}\cosh^2\frac{\lambda}{2} - \frac{1}{2}[\mathcal{E}_{\mathbf{r}}, \mathcal{J}]\sinh\lambda + \mathcal{J}\mathcal{E}_{\mathbf{r}}^2\sinh^2\frac{\lambda}{2} \\
    &= \mathcal{J}\left(\cosh^2\frac{\lambda}{2} + \sinh^2\frac{\lambda}{2}\right) - \mathcal{K}_{\mathbf{r}}\sinh\lambda \\
    &= \mathcal{J}\cosh\lambda - \mathcal{K}_{\mathbf{r}}\sinh\lambda.
\end{aligned}
\label{eq:dilation_sweep}
\end{equation}

In the fixed laboratory frame, this induced boost Doppler-shifts Fourier mode frequencies by $\omega \to \omega - \mathbf{k} \cdot \mathbf{U}_0$, causing Eulerian two-time correlations to wash out on the sweeping timescale $\tau_{\mathrm{sweep}} \sim (U_0 k)^{-1}$ instead of the intrinsic eddy turnover time $\tau \sim \epsilon^{-1/3} k^{-2/3}$.
To strip away this advective distortion, we treat large-scale sweeping as a local $\mathrm{SO}(1,1)$ gauge transformation in the $(\hat{\mathbf{u}}, e_4)$ boost plane, generated by $\mathcal{K}_{\mathbf{u}} \equiv \hat{\mathbf{u}} e_4$. Given a local sweeping velocity $\mathbf{U}_0 = U_0 \hat{\mathbf{u}}$ with rapidity $\chi = \operatorname{artanh}(U_0 / c)$, we apply the inverse sandwich map of the sweeping rotor $B_U = e^{-\frac{\chi}{2}\mathcal{K}_{\mathbf{u}}}$ (Eq.~\eqref{eq:rotor_boost}, with $\tilde{B}_U = B_U^{-1} = e^{+\frac{\chi}{2}\mathcal{K}_{\mathbf{u}}}$) to transform the laboratory velocity multivector $u(X)$ into a quasi-Lagrangian field co-moving with the large eddies \cite{Belinicher1987}:
\begin{equation}\label{eq:psi_ql}
    \Psi_{\mathrm{QL}}(X) \equiv \tilde{B}_U u(X) B_U.
\end{equation}

Transforming the 5D vector derivative $D = \nabla - \frac{1}{c} e_4 \partial_t - e_5 \partial_s$ into the co-moving frame via $\tilde{B}_U D B_U$ mixes the spatial and temporal derivatives across the $(\hat{\mathbf{u}}, e_4)$ plane. First, rotating the derivative operator leaves $-e_5 \partial_s$ and transverse gradients $\nabla_\perp$ unchanged while mixing the longitudinal gradient $\hat{\mathbf{u}}(\hat{\mathbf{u}}\cdot\nabla)$ and temporal derivative $\frac{1}{c}e_4\partial_t$:
\begin{equation}\label{eq:boosted_D_exact}
\begin{aligned}
    \tilde{B}_U \left(\nabla - \frac{1}{c} e_4 \partial_t\right) B_U &= \nabla_\perp + \hat{\mathbf{u}}\Big[(\hat{\mathbf{u}}\cdot\nabla)\cosh\chi + \frac{1}{c}\partial_t\sinh\chi\Big]  - \frac{1}{c} e_4 \Big[\partial_t\cosh\chi + c(\hat{\mathbf{u}}\cdot\nabla)\sinh\chi\Big].
\end{aligned}
\end{equation}
In the incompressible limit ($U_0 \ll c$, so $\cosh\chi \approx 1$ and $\sinh\chi \approx U_0/c$), the $e_4$ temporal component simplifies directly to the convective material derivative:
\begin{equation}\label{eq:material_deriv}
    \partial_t \longrightarrow \frac{d}{dt} \equiv \partial_t + \mathbf{U}_0 \cdot \nabla.
\end{equation}

Second, because the sweeping velocity $\mathbf{U}_0(t)$ varies in time, differentiating the transformed field $\Psi_{\mathrm{QL}} = \tilde{B}_U u B_U$ picks up the time dependence of the boost rotor $B_U(t)$ itself. Applying the product rule directly to $\partial_t \Psi_{\mathrm{QL}}$ gives:
\begin{equation}\label{eq:leibniz_psi}
    \partial_t \Psi_{\mathrm{QL}} = (\partial_t \tilde{B}_U) u B_U + \tilde{B}_U (\partial_t u) B_U + \tilde{B}_U u (\partial_t B_U).
\end{equation}
To isolate the co-moving fluid derivative $\tilde{B}_U (\partial_t u) B_U$ in terms of $\Psi_{\mathrm{QL}}$, we differentiate the rotor normalization $\tilde{B}_U B_U = 1$ to obtain $\partial_t \tilde{B}_U = -\tilde{B}_U (\partial_t B_U) \tilde{B}_U$, and insert the identity $B_U \tilde{B}_U = 1$ into the last term of Eq.~\eqref{eq:leibniz_psi}:
\begin{equation}\label{eq:connection_derivation}
\begin{aligned}
    \tilde{B}_U (\partial_t u) B_U &= \partial_t \Psi_{\mathrm{QL}} - (\partial_t \tilde{B}_U) u B_U - \tilde{B}_U u (B_U \tilde{B}_U) (\partial_t B_U) \\
    &= \partial_t \Psi_{\mathrm{QL}} + \tilde{B}_U (\partial_t B_U) \underbrace{\tilde{B}_U u B_U}_{\Psi_{\mathrm{QL}}} - \underbrace{\tilde{B}_U u B_U}_{\Psi_{\mathrm{QL}}} \tilde{B}_U (\partial_t B_U) \\
    &= \partial_t \Psi_{\mathrm{QL}} + \frac{1}{2}\big[\mathcal{A}_{\mathrm{sweep}}, \Psi_{\mathrm{QL}}\big],
\end{aligned}
\end{equation}
where $\mathcal{A}_{\mathrm{sweep}} \equiv 2\tilde{B}_U(\partial_t B_U)$ to form the commutator $[X, Y] \equiv XY - YX$. Physically, $\mathcal{A}_{\mathrm{sweep}}$ acts as a gauge connection---a correction term that subtracts out the fictitious acceleration of the time-varying boost frame so that the derivative tracks only the intrinsic evolution of the eddies. In this co-moving quasi-Lagrangian frame, the sweeping-advection sector of the 5D angular-momentum bivector (Eq.~\eqref{eq:angular_momentum_L}) vanishes identically ($\mathcal{K}_{\mathrm{sweep}} = 0$).

Because large-scale sweeping varies on the macroscopic forcing scale $s_0 \gg s$ ($\nabla B_U \approx 0$ locally across inertial-range eddies), combining Eqs.~\eqref{eq:material_deriv} and \eqref{eq:connection_derivation} promotes the laboratory time derivative to the covariant material derivative $\frac{d}{dt}\Psi_{\mathrm{QL}} + \frac{1}{2}[\mathcal{A}_{\mathrm{sweep}}, \Psi_{\mathrm{QL}}]$ in the co-moving frame. Freed from sweeping and frame-acceleration artifacts, the two-point correlator $G(s, \Delta t) \equiv \langle \Psi_{\mathrm{QL}}(X_1) \tilde{\Psi}_{\mathrm{QL}}(X_2) \rangle$ on $\mathcal{N}_5$, evaluated at a common resolution scale $s$ and time lag $\Delta t = t_2 - t_1$, must obey scale covariance $G(e^\lambda s, e^{\lambda(1-h)}\Delta t) = e^{2\lambda h} G(s, \Delta t)$, where $\Delta t$ rescales with the $1-h$ eddy turnover exponent. Setting $e^\lambda = s^{-1}$ rescales the correlator to unit resolution, $G(s, \Delta t) = s^{2h} G(1, \Delta t / s^{1-h})$. Because gauging away $\mathcal{K}_{\mathbf{u}}$ leaves $\mathcal{J}$ ($\mathcal{J}^2 = -1$) as the sole remaining generator of two-time evolution on $\mathcal{N}_5$, the unit-scale correlator takes the pure rotor form $G(1, \xi) = C_0 \exp(\Phi(\xi)\mathcal{J})$, yielding exact self-similar conformal scaling:
\begin{equation}\label{eq:ql_correlator}
    \left\langle \Psi_{\mathrm{QL}}(X_1) \, \tilde{\Psi}_{\mathrm{QL}}(X_2) \right\rangle = C_0 \, s^{2h} \exp\!\left( \Phi\!\left(\frac{\Delta t}{s^{1-h}}\right) \mathcal{J} \right),
\end{equation}
where $C_0$ is a non-universal amplitude constant and $\Phi(\cdot)$ is a universal dimensionless phase function governing intrinsic cascade decorrelation.

While two-point Eulerian correlators require this quasi-Lagrangian gauge transformation to unmask conformal scaling, closed triadic wave interactions ($\mathbf{k} + \mathbf{p} + \mathbf{q} = 0$) are intrinsically immune to sweeping. Under a uniform sweeping velocity $\mathbf{U}_0$, each Fourier mode acquires a linear Doppler phase shift $\theta_{\mathbf{k}}(t) = -(\mathbf{k} \cdot \mathbf{U}_0)t$, which sums to zero identically around any closed wavevector triangle:
\begin{equation}\label{eq:triad_invariance}
    \Delta\Theta_{\mathbf{k}\mathbf{p}\mathbf{q}} = \theta_{\mathbf{k}}(t) + \theta_{\mathbf{p}}(t) + \theta_{\mathbf{q}}(t) = -(\mathbf{k} + \mathbf{p} + \mathbf{q}) \cdot \mathbf{U}_0 t = 0.
\end{equation}
This exact cancellation explains why internal triad phase dynamics and inter-scale energy transfer remain gauge-invariant even when measured in a fixed Eulerian frame.

\section{Nonlinear Depletion and the Subgrid Closure} \label{sec:NonlinearDepletion}
Even after stripping away passive large-scale sweeping, closing the active nonlinear energy transfer across resolved and unresolved scales remains a central problem in turbulence modeling. Applying a spatial low-pass filter of width $s$ to obtain resolved velocities $\bar{\mathbf{u}}$ leaves an unclosed nine-component subgrid Reynolds stress tensor $\tau_{ij}^{\mathrm{SGS}} = \overline{u_i u_j} - \bar{u}_i \bar{u}_j$. Conventional eddy-viscosity closures (such as the Smagorinsky model $\tau_{ij}^{\mathrm{SGS}} \approx -2(C_s s)^2 |\bar{S}|\bar{S}_{ij}$) \cite{Smagorinsky1963}) treat all subgrid activity as purely dissipative friction, missing both the geometric depletion of nonlinearity in coherent vortex structures and the inverse backscatter of energy from small to large eddies, which leads to an artificial energy bottleneck.

\subsection{Geometric Depletion of Nonlinearity} \label{sec:geometric_depletion}
Within the 3D spatial subalgebra $\Cl_{3,0}$, the convective acceleration of an incompressible velocity field ($\nabla \cdot u = 0$) with vorticity bivector $\Omega \equiv \nabla \wedge u$ decomposes via the exact Clifford identity---the geometric-algebra counterpart of the Lamb vector identity---$(u \cdot \nabla)u = \frac{1}{2}\nabla(u^2) - u \cdot \Omega$, into two distinct physical parts: a scalar Bernoulli kinetic-energy gradient $\frac{1}{2}\nabla(u^2)$---which is absorbed harmlessly into the effective pressure gradient $-\frac{1}{\rho}\nabla(p + \frac{1}{2}\rho u^2)$---and the active nonlinear vortex force $-u \cdot \Omega$:
\begin{equation}
    \partial_t u - u \cdot \Omega = -\frac{1}{\rho}\nabla\!\left(p + \frac{1}{2}\rho u^2\right) + \nu\nabla^2 u.
    \label{eq:ns_cl30}
\end{equation}
Because the geometric product $u\Omega = u \cdot \Omega + u \wedge \Omega$ satisfies the Pythagorean magnitude identity $|u|^2 |\Omega|^2 = |u \cdot \Omega|^2 + |u \wedge \Omega|^2$ (where $u \wedge \Omega = H$ is the Grade-3 helicity density), the active vortex force $-u \cdot \Omega$ shrinks whenever velocity aligns parallel to vorticity (spatial Beltramization, $|u \wedge \Omega| \to |u||\Omega|$).

To capture inter-scale phase coherence, we lift velocity and vorticity into $\Cl_{3,2}(\R)$ using two-time phase rotors $u_\phi \equiv u e^{\phi\mathcal{J}}$ and $\Omega_\psi \equiv \Omega e^{\psi\mathcal{J}}$ with local phase lag $\Delta\phi \equiv \phi - \psi$. Taking the product with the reverse, $u_\phi \tilde{\Omega}_\psi$, accounts for this phase lag. Since $\mathcal{J} = e_4 e_5$ commutes with all 3D spatial blades ($u, \Omega \in \Cl_{3,0}$) and reversion gives $\tilde{\Omega}_\psi = e^{-\psi\mathcal{J}}\tilde{\Omega} = -\Omega e^{-\psi\mathcal{J}}$ (as $\tilde{\Omega} = -\Omega$ for a bivector), their geometric product gives:
\begin{equation}
    u_\phi \tilde{\Omega}_\psi = -u e^{\phi\mathcal{J}} \Omega e^{-\psi\mathcal{J}} = -u\Omega e^{\Delta\phi\mathcal{J}} = -(u \cdot \Omega + u \wedge \Omega) e^{\Delta\phi\mathcal{J}}.
     \label{eq:UOgp}
\end{equation}
Focusing on the active vortex-force sector $-(u \cdot \Omega) e^{\Delta\phi\mathcal{J}}$ and using $\mathcal{J}^2 = -1$ to expand $e^{\Delta\phi\mathcal{J}} = \cos(\Delta\phi) + \mathcal{J}\sin(\Delta\phi)$ splits the nonlinear force into a dissipative cascade component and a non-dissipative quadrature component:
\begin{equation}
    -(u \cdot \Omega) e^{\Delta\phi\mathcal{J}} = -(u \cdot \Omega)\cos(\Delta\phi) - (u \cdot \Omega)\sin(\Delta\phi)\,\mathcal{J}.
    \label{eq:phase_contraction}
\end{equation}

In Eq.~\eqref{eq:phase_contraction}, only the Grade-1 spatial part $-(u \cdot \Omega)\cos(\Delta\phi)$ drives the active vortex force of Eq.~\eqref{eq:ns_cl30}, whereas the quadrature term $-(u \cdot \Omega)\sin(\Delta\phi)\,\mathcal{J}$ rotates energy into the non-dissipative $(e_4, e_5)$ phase plane. Dividing the Pythagorean identity $|u|^2|\Omega|^2 = |u \cdot \Omega|^2 + |u \wedge \Omega|^2$ by $|u|^2|\Omega|^2$ gives $|u \cdot \Omega|/(|u||\Omega|) = \sqrt{1 - |u \wedge \Omega|^2 / (|u|^2|\Omega|^2)}$. Thus, comparing the active cascade force $|(u \cdot \Omega)\cos(\Delta\phi)|$ to its maximum possible magnitude $|u||\Omega|$ defines the dimensionless depletion factor:
\begin{equation}
    \mathcal{D}_{\mathrm{dep}} \equiv \frac{|(u \cdot \Omega)\cos(\Delta\phi)|}{|u||\Omega|} = \sqrt{1 - \frac{|u \wedge \Omega|^2}{|u|^2 |\Omega|^2}} \, |\cos(\Delta\phi)|.
    \label{eq:depletion_factor}
\end{equation}
When $\mathcal{D}_{\mathrm{dep}} \ll 1$, nonlinear energy transfer is geometrically suppressed through two distinct mechanisms: spatial alignment of velocity and vorticity into helical Beltrami tubes ($|u \wedge \Omega| \to |u||\Omega|$, a known 3D self-attenuation effect \cite{Buaria2020}), or two-time quadrature phase locking ($\Delta\phi \to \pm\pi/2$), which decouples eddies across scale without requiring spatial alignment.

Meanwhile, the accompanying Grade-3 helicity sector $-H e^{\Delta\phi\mathcal{J}} = -(u \wedge \Omega) e^{\Delta\phi\mathcal{J}}$ in Eq.~\eqref{eq:UOgp} remains nonzero even in strongly helical Beltrami flows where $u \cdot \Omega \to 0$, showing how helicity can cascade across scales via $-(u \wedge \Omega)\cos(\Delta\phi)$ without driving kinetic energy dissipation. At quadrature phase ($\Delta\phi = \pm\pi/2$), the Grade-5 term $-(u \wedge \Omega)\sin(\Delta\phi)\,\mathcal{J}$ converts this spatial helicity into topological twist along the $(e_4, e_5)$ scale-time plane, which governs braided vortex-line reconnection.

\subsection{Subgrid Closure} \label{sec:subgrid_closure}
In this geometric formulation, the Large Eddy Simulation (LES) closure problem can be tackled directly. Coarse-graining Eq.~\eqref{eq:ns_cl30} with a spatial Gaussian filter of width $s$ produces the filtered evolution equation
\begin{equation}
    \partial_t u_s - u_s \cdot \Omega_s = -\frac{1}{\rho}\nabla\!\left(p_s + \frac{1}{2}\rho \overline{u^2}_s\right) + \nu\nabla^2 u_s + \mathbf{F}_{\mathrm{SGS}}(\mathbf{x}, s),
\end{equation}
so that instead of modeling a nine-component Reynolds stress tensor $\tau_{ij}^{\mathrm{SGS}}$, we need to close only a single Grade-1 subgrid vortex force vector:
\begin{equation}
    \mathbf{F}_{\mathrm{SGS}}(\mathbf{x}, s) \equiv \overline{(u \cdot \Omega)}_s - u_s \cdot \Omega_s.
    \label{eq:f_sgs_def}
\end{equation}

Because all unresolved subgrid scales $[0, s)$ lie explicitly along the $e_5$ resolution coordinate, we evaluate the 5D Quadratic Casimir conservation law ($C_2 = 0$, Eq.~\eqref{eq:casimir_c2}) in the co-moving frame ($\mathcal{K}_{\mathrm{sweep}} = 0$):
\begin{equation}
    \|\Omega_{\mathrm{vort}}\|^2 + \|\mathcal{J}_{\mathrm{phase}}\|^2 - \|\mathcal{D}_{\mathrm{scale}}\|^2 = 0.
\end{equation}
Decomposing each local squared norm across the Gaussian filter horizon $s = \mathrm{const}$ into its spatially filtered contribution and its unresolved subgrid intensity deficit,
\begin{equation}
\begin{aligned}
    \|\Omega_{\mathrm{vort}}\|^2 &= \overline{\|\Omega_{\mathrm{vort}}\|^2}_s + \|\Omega_{\mathrm{vort}}^{\mathrm{SGS}}(s)\|^2, \\
    \|\mathcal{D}_{\mathrm{scale}}\|^2 &= \overline{\|\mathcal{D}_{\mathrm{scale}}\|^2}_s + \|\mathcal{D}_{\mathrm{scale}}^{\mathrm{SGS}}(s)\|^2, \\
    \|\mathcal{J}_{\mathrm{phase}}\|^2 &= \overline{\|\mathcal{J}_{\mathrm{phase}}\|^2}_s + \|\mathcal{J}_{\mathrm{phase}}^{\mathrm{SGS}}(s)\|^2,
\end{aligned}
\end{equation}
and subtracting the filtered Casimir identity $\overline{\|\Omega_{\mathrm{vort}}\|^2}_s + \overline{\|\mathcal{J}_{\mathrm{phase}}\|^2}_s - \overline{\|\mathcal{D}_{\mathrm{scale}}\|^2}_s = 0$ (which holds exactly by linearity of spatial filtering applied to the pointwise identity $C_2(X) = 0$) isolates the exact subgrid Casimir conservation law:
\begin{equation}
\|\Omega_{\mathrm{vort}}^{\mathrm{SGS}}(s)\|^2 = \|\mathcal{D}_{\mathrm{scale}}^{\mathrm{SGS}}(s)\|^2 - \|\mathcal{J}_{\mathrm{phase}}^{\mathrm{SGS}}(s)\|^2.
    \label{eq:sgs_casimir_balance}
\end{equation}
Equation~\eqref{eq:sgs_casimir_balance} demonstrates that unresolved subgrid enstrophy $\|\Omega_{\mathrm{vort}}^{\mathrm{SGS}}(s)\|^2$ is governed by two competing budgets with opposite signs:
\begin{enumerate}
    \item \textbf{Forward Scale-Cascade Loss ($\|\mathcal{D}_{\mathrm{scale}}^{\mathrm{SGS}}(s)\|^2$):} Along $e_5$, local scale-cascade flux is driven by the scale derivative $\partial_s u_s$, which obeys the Gaussian heat-kernel identity $\partial_s u_s = s\nabla^2 u_s$. Contracting with resolved vorticity amplitude $|\Omega_s|$ and scaling by filter width $s$ gives the dissipative vector flux $\alpha_{\mathrm{fwd}}\, s |\Omega_s| (\partial_s u_s)$.
    \item \textbf{Subgrid Quadrature Backscatter ($-\|\mathcal{J}_{\mathrm{phase}}^{\mathrm{SGS}}(s)\|^2$):} From Eq.~\eqref{eq:phase_contraction}, subgrid phase locking rotates nonlinear interactions into the $(e_4, e_5)$ quadrature plane proportionally to $\sin(\Delta\phi_s)$. Projecting this quadrature coherence back onto the resolved vortex force $u_s \cdot \Omega_s$ enters with the opposite sign $-\alpha_{\mathrm{back}}\, \sin(\Delta\phi_s)\,(u_s \cdot \Omega_s)$.
\end{enumerate}

Because Eq.~\eqref{eq:sgs_casimir_balance} is a scalar budget while $\mathbf{F}_{\mathrm{SGS}}$ is a Grade-1 spatial vector, we parameterize these two opposing subgrid channels in terms of resolved fields at scale $s$, yielding a Casimir-constrained constitutive closure:
\begin{equation}
    \mathbf{F}_{\mathrm{SGS}}(\mathbf{x}, s) = \underbrace{\alpha_{\mathrm{fwd}}\, s |\Omega_s| (\partial_s u_s)}_{\text{Forward cascade dissipation}} - \underbrace{\alpha_{\mathrm{back}}\, \sin(\Delta\phi_s)\, (u_s \cdot \Omega_s)}_{\text{Phase-locked backscatter}},
    \label{eq:f_sgs_closure}
\end{equation}
where $\alpha_{\mathrm{fwd}}, \alpha_{\mathrm{back}} > 0$ are dimensionless prefactors and $\Delta\phi_s$ is the local subgrid phase lag from Eq.~\eqref{eq:phase_contraction}. Using $\partial_s u_s = s\nabla^2 u_s$ in the first term yields $\alpha_{\mathrm{fwd}} s^2 |\Omega_s| \nabla^2 u_s$, identifying the effective eddy viscosity $\nu_{\mathrm{eddy}}(s) = \alpha_{\mathrm{fwd}} s^2 |\Omega_s|$. Matching $\nu_{\mathrm{eddy}}(s_*) = \nu$ at the Kolmogorov dissipation-crossover horizon $s_* = \sqrt{3}\,\eta_K = \sqrt{3}(\nu^3/\epsilon)^{1/4}$ (Section~\ref{sec:viscous_crossover}, Corollary~\ref{cor:bottleneck}) with $|\Omega_{s_*}| \sim \epsilon^{1/3} s_*^{-2/3}$ fixes the forward prefactor directly without empirical tuning:
\begin{equation}
    \alpha_{\mathrm{fwd}} = \frac{\nu}{\epsilon^{1/3} s_*^{4/3}} = 3^{-2/3} \approx 0.481,
    \label{eq:alpha_fwd}
\end{equation}
consistent with standard Smagorinsky values once accounting for the bivector norm factor $|\Omega_s| = |\boldsymbol{\omega}_s|/\sqrt{2}$. Conversely, when coherent subgrid vortices lock into quadrature phase ($\sin\Delta\phi_s \neq 0$, corresponding to $\|\mathcal{J}_{\mathrm{phase}}^{\mathrm{SGS}}\|^2 > 0$ in Eq.~\eqref{eq:sgs_casimir_balance}), the second term injects rotational energy back into the resolved vortex force $u_s \cdot \Omega_s$ with dimensionless backscatter coefficient $\alpha_{\mathrm{back}} > 0$, bounded locally by the subgrid Casimir requirement $\|\mathcal{J}_{\mathrm{phase}}^{\mathrm{SGS}}\|^2 \le \|\mathcal{D}_{\mathrm{scale}}^{\mathrm{SGS}}\|^2$ so that net forward dissipation and $C_2 = 0$ are preserved.

To project this 5D closure back into a standard 3D Navier--Stokes solver at fixed grid filter $\bar{(\cdot)}$ of width $\ell_s$ (setting $s = \ell_s$), we restrict to the spatial Grade-1 subspace $\mathrm{span}\{e_1, e_2, e_3\}$ using the Clifford-to-vector dictionary $|\Omega_s| = |\bar{\boldsymbol{\omega}}|/\sqrt{2}$, $\partial_s u_s = \ell_s\nabla^2 \bar{\mathbf{u}} = -\ell_s(\nabla \times \bar{\boldsymbol{\omega}})$ (by incompressibility $\nabla \cdot \bar{\mathbf{u}} = 0$), and $u_s \cdot \Omega_s = \bar{\mathbf{u}} \times \bar{\boldsymbol{\omega}}$ (with $\bar{\boldsymbol{\omega}} = \nabla \times \bar{\mathbf{u}}$). This yields a drop-in 3D subgrid force vector expressed purely in terms of resolved velocity and vorticity:
\begin{equation}
    \mathbf{F}_{\mathrm{SGS}}^{3\mathrm{D}}(\mathbf{x}, t) = -\frac{\alpha_{\mathrm{fwd}}}{\sqrt{2}}\, \ell_s^2 |\bar{\boldsymbol{\omega}}| (\nabla \times \bar{\boldsymbol{\omega}}) - \alpha_{\mathrm{back}}\, \sin(\Delta\phi_s)\, (\bar{\mathbf{u}} \times \bar{\boldsymbol{\omega}}),
\end{equation}
requiring no extra spatial dimensions in numerical implementation while retaining Casimir-balanced backscatter through the local phase-lag parameter $\Delta\phi_s$. In a 3D solver, the local phase factor $\sin(\Delta\phi_s)$ can be evaluated directly from resolved fields via the Casimir conservation law ($C_2 = 0$), which fixes $|\sin(\Delta\phi_s)| = \|\mathcal{J}_{\mathrm{phase}}(\ell_s)\| / \|\Omega_{\mathrm{vort}}(\ell_s)\| = \sqrt{\max\!\big(0, \, 1 - 2\ell_s^2 |\nabla \times \bar{\boldsymbol{\omega}}|^2 / |\bar{\boldsymbol{\omega}}|^2\big)}$, automatically switching off backscatter in strongly dissipative regions ($2\ell_s^2 |\nabla \times \bar{\boldsymbol{\omega}}|^2 \ge |\bar{\boldsymbol{\omega}}|^2$) while its sign is determined by the Germano-type \cite{Germano1991} test-filter helicity flux $\operatorname{sgn}(\sin\Delta\phi_s) = \operatorname{sgn}\!\big[\widehat{(\bar{\mathbf{u}} \cdot \bar{\boldsymbol{\omega}})} - \widehat{\bar{\mathbf{u}}} \cdot \widehat{\bar{\boldsymbol{\omega}}}\big]$ evaluated between the grid filter $\bar{(\cdot)}$ of width $\ell_s$ and a coarser test filter $\widehat{(\cdot)}$ of width $2\ell_s$.

\subsection{5D Spacetime-Scale Filter and 3D Projection}\label{sec:5d_filter}
Standard 3D LES coarse-graining applies a purely spatial kernel $G_{\ell_s}(\mathbf{x} - \mathbf{x}')$ at a fixed instant, discarding Lagrangian temporal history along $e_4$ and cross-scale coherence along $e_5$ (requiring an \textit{a posteriori} 3D test-filter proxy for $\operatorname{sgn}(\sin\Delta\phi_s)$). In $\Cl_{3,2}(\R)$, we can instead capture spacetime-scale correlations directly on the null cone $\mathcal{N}_5$ prior to 3D projection by defining a multivector-valued filter kernel between $X = \mathbf{x} + (ct)e_4 + s e_5$ and $X' = \mathbf{x}' + (ct')e_4 + s' e_5$:
\begin{equation}\label{eq:5d_kernel}
    \mathcal{G}_{5\mathrm{D}}(X, X') \equiv G_{\ell_s}(\mathbf{x} - \mathbf{x}')\, K_{\tau_s}(t - t')\, W_{\Delta s}\!\left(\ln\frac{s}{s'}\right) R(\Delta\phi_{X,X'}),
\end{equation}
where $G_{\ell_s}$ is the spatial Gaussian filter, $K_{\tau_s}$ integrates backward along the sweep-gauged Lagrangian trajectory ($\mathcal{K}_{\mathrm{sweep}} = 0$, Section~\ref{sec:sweeping_gauge}) over eddy turnover horizon $\tau_s$, $W_{\Delta s}$ averages across a local logarithmic scale band along $e_5$, and $R(\Delta\phi) = \exp(-\frac{1}{2}\mathcal{J}\Delta\phi)$ is the two-time phase rotor ($\mathcal{J} = e_4 e_5$).

Convolving the lifted velocity field with $\mathcal{G}_{5\mathrm{D}}$ on $\mathcal{N}_5$,
\begin{equation}
    \tilde{u}_{5\mathrm{D}}(X) = \int_{\mathcal{N}_5} \mathcal{G}_{5\mathrm{D}}(X, X')\, u(X')\, d\mu(X'),
\end{equation}
resonantly reinforces phase-locked vortex structures while cancelling incoherent background fluctuations. Because $\tilde{u}_{5\mathrm{D}}$ retains cross-scale ($e_5$) and two-time ($e_4 \wedge e_5$) correlations explicitly, the Grade-2 $(e_4 \wedge e_5)$ sector of $\tilde{u}_{5\mathrm{D}}\tilde{\Omega}_{5\mathrm{D}}$ directly determines both the amplitude and sign of $\sin(\Delta\phi_s)$ before projecting back to physical 3D space. Defining the spatial vector projector $\Pi_{3\mathrm{D}}(M) \equiv \sum_{i=1}^3 (\langle M \rangle_1 \cdot e_i)\, e_i$ (which isolates the Grade-1 part of a multivector $M \in \Cl_{3,2}(\R)$ and discards its $e_4$ and $e_5$ components), the resulting 3D subgrid force at grid scale $s = \ell_s$ is:
\begin{equation}
    \mathbf{F}_{\mathrm{SGS}}^{3\mathrm{D}}(\mathbf{x}, t) = \Pi_{3\mathrm{D}}\!\left[\widetilde{(u \cdot \Omega)}_{5\mathrm{D}} - \tilde{u}_{5\mathrm{D}} \cdot \tilde{\Omega}_{5\mathrm{D}}\right]\Big|_{s = \ell_s}.
\end{equation}

Discretizing the $e_5$ integral onto two adjacent logarithmic shells ($s' \in \{\ell_s, 2\ell_s\}$) and taking the instantaneous limit $\tau_s \to 0$ recovers the previous Germano-type 3D test-filter closure in Section~\ref{sec:subgrid_closure} as a special case.

From a practical perspective, performing full 5D direct numerical simulations is computationally prohibitive. Evaluating the complete 5D filter remains valuable for \textit{a priori} DNS diagnostics of phase-locked coherent structures when discretizing the $e_5$ coordinate onto a small number of logarithmic scale shells. However, the true advantage can emerge in the form of low-dimensional dynamical models on the 5D null cone $\mathcal{N}_5$---offering a computationally tractable route to exploit this geometric representation in reduced-order turbulence modeling.

\section{Anomalous Intermittency and Multifractal Scaling}\label{sec:intermittency}
Kolmogorov's 1941 (K41) phenomenology \cite{Kolmogorov1941a} assumes that the energy cascade is statistically self-similar and space-filling, predicting that $q$-th order longitudinal velocity structure functions scale linearly in exponent:
\begin{equation}
    S_q(s) = \langle |\delta u(s)|^q \rangle \propto s^{\zeta_q}, \qquad \zeta_q^{\mathrm{K41}} = \frac{q}{3}.
\end{equation}
While exact for $q = 3$ via Kolmogorov's four-fifths law ($S_3(s) = -\frac{4}{5}\epsilon s$) \cite{Kolmogorov1941b}, high-Reynolds-number experiments and Direct Numerical Simulations (DNS) reveal that $\zeta_q$ bends systematically below $q/3$ for $q > 3$ \cite{Frisch1991, She1994}. Physically, turbulent energy dissipation $\epsilon(\mathbf{x})$ is violently intermittent, concentrating into sparse, worm-like vortex filaments whose local H\"older regularity $h(\mathbf{x})$ fluctuates across space. Deriving this multifractal exponent spectrum directly from the governing equations rather than phenomenological cascade models remains a central challenge.

\subsection{Local H\"older Exponents from Two-Time Phase Locking}\label{sec:holder_phase}
In standard conformal field theory, assigning a globally constant scaling weight $h = 1/3$ to the velocity field enforces monofractal scaling ($S_q(s) \propto s^{q/3}$). In $\Cl_{3,2}(\R)$, scale invariance is preserved while allowing local scaling exponents to fluctuate spatially through coupling with the $(e_4, e_5)$ two-time phase plane ($\mathcal{J} = e_4 e_5$).

\begin{figure}[ht]
\centering
\begin{tikzpicture}[scale=3.8, >=stealth]
    \draw[->, thick] (-0.08, 0) -- (1.9, 0) node[right] {$\beta(\mathbf{x}) = \|\mathcal{J}_{\mathrm{phase}}\|/\|\Omega_{\mathrm{vort}}\|$};
    \draw[->, thick] (0, -0.08) -- (0, 1.3) node[above] {Local H\"older Exponent $h(\mathbf{x})$};

    \draw[very thick, blue!75!black] (1,0) arc (0:90:1);
    \node[blue!75!black, font=\small] at (0.91, 0.91) {$h(\mathbf{x})^2 + \beta(\mathbf{x})^2 = 1$};

    \draw[dashed, gray] (0.9428, 0) -- (0.9428, 0.3333) -- (0, 0.3333);
    \node[left, font=\footnotesize] at (0, 0.3333) {$1/3$};
    \node[below, font=\footnotesize] at (0.87, 0) {$\frac{2\sqrt{2}}{3}$};

    \fill[teal!70!black] (0, 1) circle (0.03);
    \node[above right, font=\footnotesize, align=left, teal!70!black] at (-0.7, 0.9) {\textbf{Smooth Shear} \\($\beta=0,\, h=1$)};

    \fill[green!55!black] (0.9428, 0.3333) circle (0.03);
    \node[right, font=\footnotesize, align=left, green!55!black] at (0.97, 0.4) {\textbf{Kolmogorov K41}\\($\beta \approx 0.943,\, h = 1/3$)};

    \fill[orange!85!black] (0.9938, 0.1111) circle (0.03);
    \node[right, font=\footnotesize, align=left, orange!85!black] at (1.02, 0.14) {\textbf{SL Filament Limit} \\($h_\infty = 1/9$)};

    \fill[red!75!black] (1, 0) circle (0.03);
    \node[below right, font=\footnotesize, align=left, red!75!black] at (1.02, 0.) {\textbf{Singular Core} \\($\beta \to 1,\, h \to 0$)};

    \node[below left, font=\footnotesize] at (0, 0) {$0$};
    \node[left, font=\footnotesize] at (0, 1) {$1$};
    \node[below, font=\footnotesize] at (1, 0) {$1$};
\end{tikzpicture}
\caption{Unit-circle phase-locking law $h(\mathbf{x})^2 \!+\! \beta(\mathbf{x})^2 \!=\! 1$ on $\mathcal{N}_5$ governing how 5D conformal symmetry is broken across scales. Spatial intermittency arises from spatial coexistence between phase-locked vortex filaments and a weakly coherent Kolmogorov cascade background.}
\label{fig:unit_circle}
\end{figure}
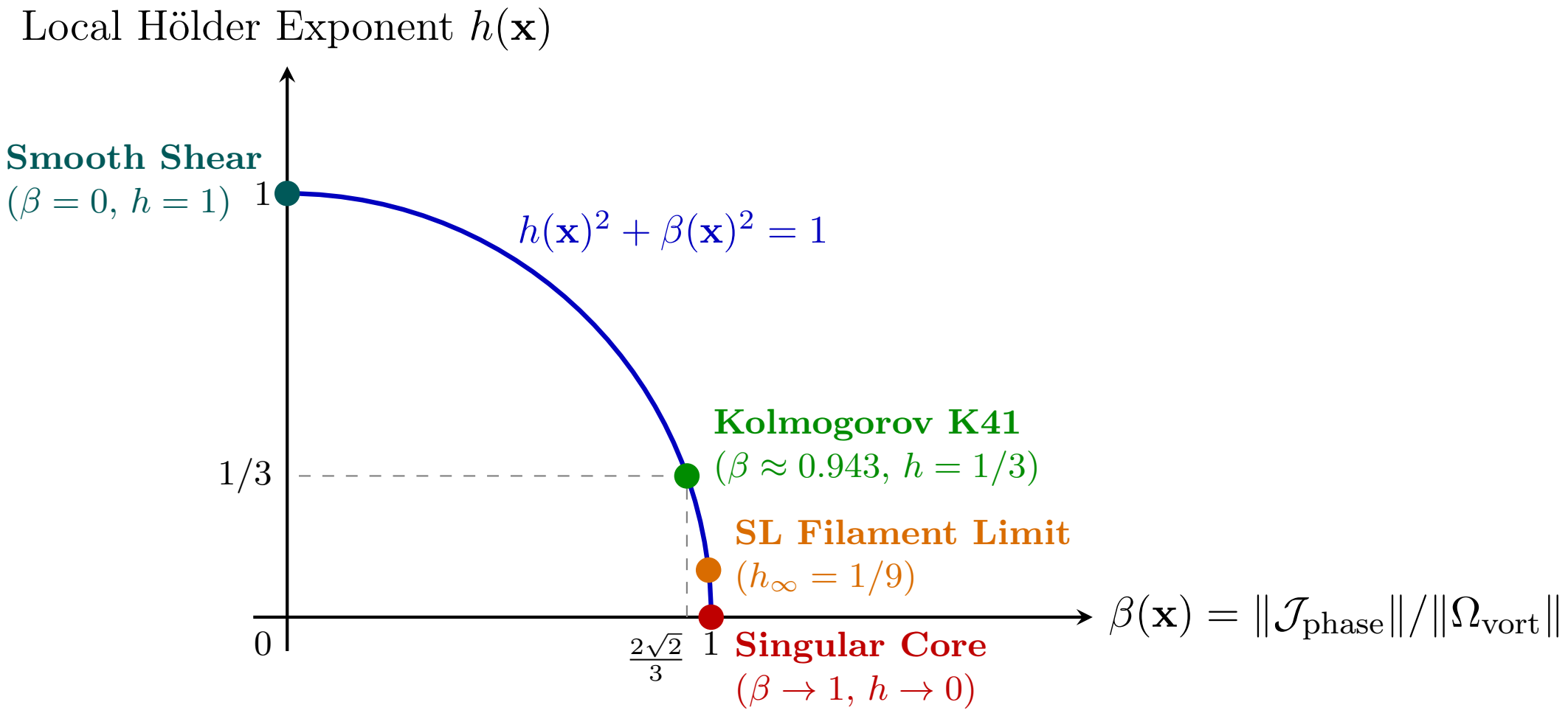

In the sweeping-free Lagrangian frame ($\mathcal{K}_{\mathrm{sweep}} = 0$, Section~\ref{sec:sweeping_gauge}) within the inertial range ($s \gg \eta_K$), the 5D Quadratic Casimir conservation law ($C_2 = 0$, Eq.~\eqref{eq:casimir_c2}) balances spatial enstrophy against scale-cascade flux and two-time phase coherence:
\begin{equation}
    \|\Omega_{\mathrm{vort}}(\mathbf{x}, s)\|^2 = \|\mathcal{D}_{\mathrm{scale}}(\mathbf{x}, s)\|^2 + \|\mathcal{J}_{\mathrm{phase}}(\mathbf{x}, s)\|^2.
\end{equation}
On a constant-time slice ($\ell_s = s$, Section~\ref{sec:observer_scales}), spatial vorticity amplitude scales as $\|\Omega_{\mathrm{vort}}(\mathbf{x}, s)\| = \|u(\mathbf{x}, s)\|/s$ (Eq.~\eqref{eq:kolmogorov_time}), whereas the scale-cascade flux density along $e_5$ is governed by the scale derivative $\|\mathcal{D}_{\mathrm{scale}}(\mathbf{x}, s)\| = \|\partial_s u(\mathbf{x}, s)\|$. Introducing the local H\"older regularity exponent $h(\mathbf{x}) \equiv s\|\partial_s u\|/\|u\| = s\partial_s \ln \|u\|$ directly links the two norms via $\|\mathcal{D}_{\mathrm{scale}}(\mathbf{x}, s)\| = h(\mathbf{x})\|u(\mathbf{x}, s)\|/s = h(\mathbf{x})\|\Omega_{\mathrm{vort}}(\mathbf{x}, s)\|$.
Substituting this expression into the Casimir balance gives:
\begin{equation}
    \|\Omega_{\mathrm{vort}}(\mathbf{x}, s)\|^2 = h(\mathbf{x})^2 \|\Omega_{\mathrm{vort}}(\mathbf{x}, s)\|^2 + \|\mathcal{J}_{\mathrm{phase}}(\mathbf{x}, s)\|^2.
\end{equation}
Dividing through by $\|\Omega_{\mathrm{vort}}(\mathbf{x}, s)\|^2 > 0$ and defining the dimensionless local triad phase-locking ratio $\beta(\mathbf{x}) \equiv \|\mathcal{J}_{\mathrm{phase}}(\mathbf{x}, s)\| / \|\Omega_{\mathrm{vort}}(\mathbf{x}, s)\| \in [0, 1]$ yields an exact unit-circle constraint between spatial roughness $h(\mathbf{x})$ and two-time phase coherence $\beta(\mathbf{x})$:
\begin{equation}\label{eq:unit_circle_holder}
    h(\mathbf{x})^2 + \beta(\mathbf{x})^2 = 1 \implies h(\mathbf{x}) = \sqrt{1 - \beta(\mathbf{x})^2}.
\end{equation}
This geometric identity replaces CFT's rigid constant exponent with a spatially fluctuating phase-locking field:
\begin{itemize}
    \item \textbf{Smooth Laminar Shear ($\beta(\mathbf{x}) = 0$):} Uncorrelated phases yield $h(\mathbf{x}) = 1$ ($u \propto s^1$), suppressing inertial cascade transfer.
    \item \textbf{Background Kolmogorov Cascade ($\beta(\mathbf{x}) = 2\sqrt{2}/3 \approx 0.9428$):} Balanced triad coherence yields $h(\mathbf{x}) = \sqrt{1 - 8/9} = 1/3$, recovering classical $k^{-5/3}$ spectral scaling.
    \item \textbf{Intense Vortex Filaments ($\beta(\mathbf{x}) \to 1$):} Maximal phase locking across interacting triads drives $h(\mathbf{x}) \to 0$, producing singular, intermittent velocity bursts.
\end{itemize}
Consequently, spatial intermittency arises directly from the spatial coexistence of phase-locked vortex filaments ($\beta \to 1$) embedded within a weakly coherent Kolmogorov background ($\beta \approx 2\sqrt{2}/3$), governing how 5D conformal symmetry is broken across scales (Fig.~\ref{fig:unit_circle}).

\subsection{Structure Functions and Moment-Dependent Cutoffs ($s_{*,q}$ and $\tau_{*,q}$)}
\label{sec:saddle_cutoffs}
At a spatial point with phase-locking ratio $\beta$, Eq.~\eqref{eq:unit_circle_holder} fixes the local velocity scaling $\|u(\mathbf{x}, s)\| \sim u_0 (s/s_0)^{\sqrt{1-\beta^2}}$. Meanwhile, covering 3D space with boxes of size $s$ shows that regions of fractal dimension $d_{\mathrm{f}}(\beta)$ occupy $(s/s_0)^{-d_{\mathrm{f}}(\beta)}$ out of $(s/s_0)^{-3}$ total boxes, so the probability of encountering phase-locking ratio $\beta$ scales with the fractal codimension $d_{\mathrm{co}}(\beta) \equiv 3 - d_{\mathrm{f}}(\beta)$ as $(s/s_0)^{d_{\mathrm{co}}(\beta)} P(\beta)\,d\beta$ (giving $d_{\mathrm{co}} = 2$ for 1D vortex filaments and $d_{\mathrm{co}} = 0$ for space-filling turbulence). Multiplying the $q$-th power of the local velocity amplitude $\|u(\mathbf{x}, s)\|^q \sim u_0^q (s/s_0)^{q\sqrt{1-\beta^2}}$ by its encounter probability $(s/s_0)^{d_{\mathrm{co}}(\beta)} P(\beta)\,d\beta$ and integrating over $\beta \in [0, 1]$ expresses the $q$-th order structure function as a multifractal superposition:
\begin{equation}\label{eq:structure_integral}
\begin{aligned}
    S_q(s) = \langle \|u(\mathbf{x}, s)\|^q \rangle &\propto \int_0^1 \left(\frac{s}{s_0}\right)^{q\sqrt{1-\beta^2} + d_{\mathrm{co}}(\beta)} P(\beta)\, d\beta \\
    &= \int_0^1 \exp\!\left\{-\left[q\sqrt{1-\beta^2} + d_{\mathrm{co}}(\beta)\right]\ln\!\left(\frac{s_0}{s}\right)\right\} P(\beta)\, d\beta \propto \left(\frac{s}{s_0}\right)^{\zeta_q}.
\end{aligned}
\end{equation}

In the asymptotic inertial limit $\ln(s_0/s) \gg 1$, applying Laplace's method (saddle-point approximation) to Eq.~\eqref{eq:structure_integral} shows that the integral is exponentially dominated by the single phase-locking value $\beta = \beta_q$ that minimizes the bracketed exponent, yielding the Legendre transform \cite{Parisi1985} $\zeta_q = \inf_{\beta \in[0, 1]} [q\sqrt{1 - \beta^2} + d_{\mathrm{co}}(\beta)]$. Because the derivative with respect to $\beta$ vanishes at the minimum $\beta_q$, differentiating $\zeta_q$ with respect to $q$ directly isolates the dominant H\"older exponent $h_q$ for moment order $q$:
\begin{equation}\label{eq:hq_slope}
    h_q = \sqrt{1 - \beta_q^2} = \frac{d\zeta_q}{dq}.
\end{equation}

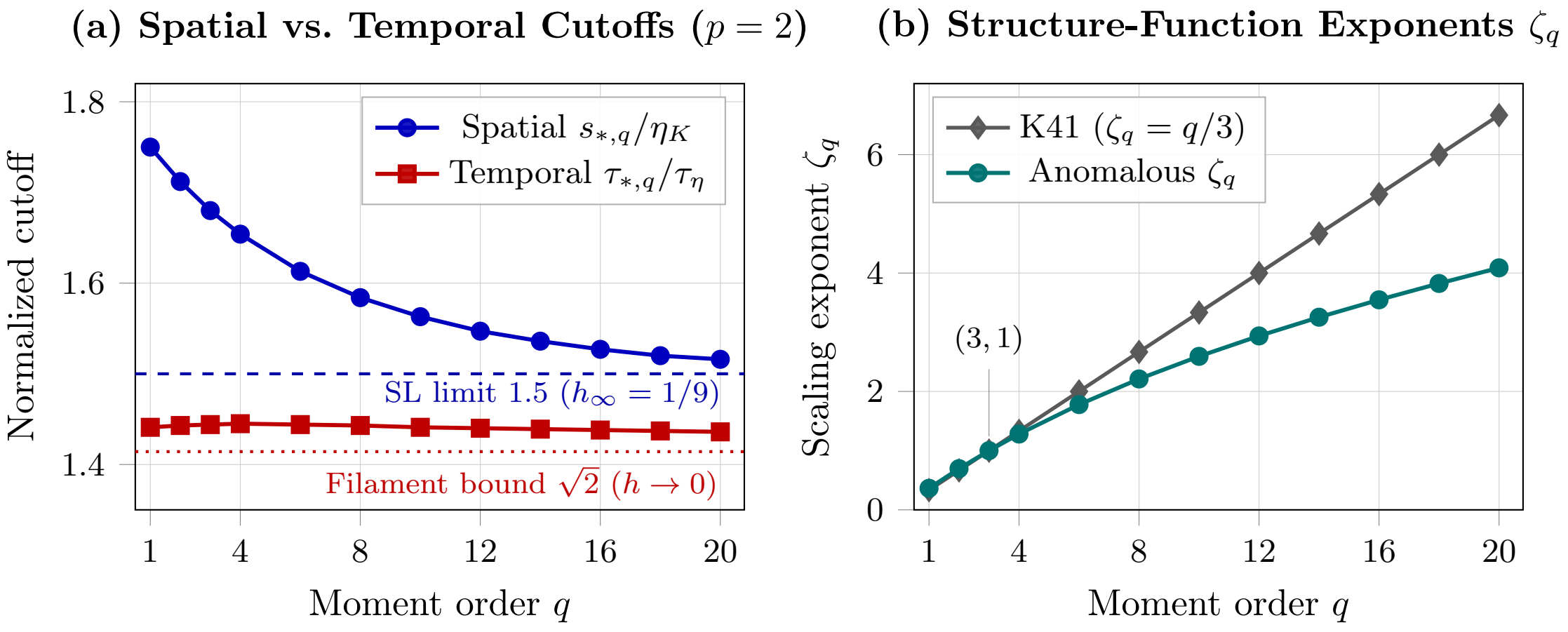
\begin{figure}[h]
\centering
\begin{tikzpicture}
\begin{groupplot}[
    group style={
        group size=2 by 1,
        horizontal sep=1.6cm,
    },
    width=0.46\textwidth,
    height=5.6cm,
    grid=both,
    grid style={line width=.1pt, draw=gray!20},
    major grid style={line width=.2pt, draw=gray!40},
    tick align=outside,
    tick pos=left,
    legend style={
        font=\footnotesize,
        draw=black!30,
        fill=white,
        fill opacity=0.9,
        text opacity=1,
    },
    label style={font=\small},
    tick label style={font=\footnotesize},
    title style={font=\small\bfseries},
]

\nextgroupplot[
    title={(a) Spatial vs.\ Temporal Cutoffs ($p = 2$)},
    xlabel={Moment order $q$},
    ylabel={Normalized cutoff},
    xmin=0.5, xmax=20.8,
    ymin=1.35, ymax=1.82,
    xtick={1,4,8,12,16,20},
    legend pos=north east,
]
\addplot[
    color=blue!75!black,
    mark=*,
    mark size=2pt,
    line width=1.1pt,
] coordinates {
    (1, 1.750)
    (2, 1.712)
    (3, 1.680)
    (4, 1.654)
    (6, 1.613)
    (8, 1.584)
    (10, 1.563)
    (12, 1.547)
    (14, 1.536)
    (16, 1.527)
    (18, 1.520)
    (20, 1.516)
};
\addlegendentry{Spatial $s_{*,q}/\eta_K$}

\addplot[
    color=red!75!black,
    mark=square*,
    mark size=2pt,
    line width=1.1pt,
] coordinates {
    (1, 1.441)
    (2, 1.443)
    (3, 1.444)
    (4, 1.445)
    (6, 1.444)
    (8, 1.443)
    (10, 1.441)
    (12, 1.440)
    (14, 1.439)
    (16, 1.438)
    (18, 1.437)
    (20, 1.436)
};
\addlegendentry{Temporal $\tau_{*,q}/\tau_\eta$}

\addplot[
    dashed,
    color=blue!65!black,
    line width=0.8pt,
    domain=0.5:20.8,
] {1.500};
\node[anchor=south east, font=\scriptsize, text=blue!65!black] at (axis cs:20.5,1.445) {SL limit $1.5$ ($h_\infty = 1/9$)};

\addplot[
    dotted,
    color=red!75!black,
    line width=0.8pt,
    domain=0.5:20.8,
] {1.4142};
\node[anchor=north east, font=\scriptsize, text=red!75!black] at (axis cs:20.4,1.414) {Filament bound $\sqrt{2}$ ($h \to 0$)};

\nextgroupplot[
    title={(b) Structure-Function Exponents $\zeta_q$},
    xlabel={Moment order $q$},
    ylabel={Scaling exponent $\zeta_q$},
    xmin=0.5, xmax=20.8,
    ymin=0, ymax=7.2,
    xtick={1,4,8,12,16,20},
    legend pos=north west,
]
\addplot[
    color=black!65,
    mark=diamond*,
    mark size=2.5pt,
    line width=1.0pt,
] coordinates {
    (1, 0.333)
    (2, 0.667)
    (3, 1.000)
    (4, 1.333)
    (6, 2.000)
    (8, 2.667)
    (10, 3.333)
    (12, 4.000)
    (14, 4.667)
    (16, 5.333)
    (18, 6.000)
    (20, 6.667)
};
\addlegendentry{K41 ($\zeta_q = q/3$)}

\addplot[
    color=teal!90!black,
    mark=*,
    mark size=2pt,
    line width=1.1pt,
] coordinates {
    (1, 0.364)
    (2, 0.696)
    (3, 1.000)
    (4, 1.280)
    (6, 1.778)
    (8, 2.211)
    (10, 2.593)
    (12, 2.938)
    (14, 3.254)
    (16, 3.548)
    (18, 3.824)
    (20, 4.088)
};
\addlegendentry{Anomalous $\zeta_q$}

\node[pin={[pin distance=18pt, font=\scriptsize]90:{$(3, 1)$}}] at (axis cs:3,1.000) {};
\end{groupplot}
\end{tikzpicture}
\caption{Multifractal cutoff predictions for $p \!=\! 2$ across $q$ (Table~\ref{tab:intermittency_cutoffs}). \textbf{(a)} Spatial cutoffs $s_{*,q}/\eta_K$ decrease monotonically toward the She--L\'ev\^eque (SL) asymptote $1.5$ (dashed) above the singular-filament bound $\sqrt{2}$ (dotted), while temporal cutoffs $\tau_{*,q}/\tau_\eta \in [1.436, 1.445]$ remain nearly invariant. \textbf{(b)} Linear K41 scaling ($q/3$) versus the concave SL spectrum $\zeta_q$, intersecting at $q = 3$.}

\label{fig:intermittency_cutoffs}
\end{figure}

Evaluating Eq.~\eqref{eq:hq_slope} for the She--L\'ev\^eque anomalous scaling law \cite{She1994}, which models hierarchical log-Poisson intermittency around 1D vortex filaments ($d_{\mathrm{co}} = 2$) while recovering Kolmogorov's exact four-fifths law at $q = 3$ ($\zeta_3 = 1$), we obtain:
\begin{equation}\label{eq:she_leveque}
    \zeta_q = \frac{q}{9} + 2\left[1 - \left(\frac{2}{3}\right)^{q/3}\right] \implies h_q = \frac{d\zeta_q}{dq} = \frac{1}{9} - \frac{2}{3}\ln\!\left(\frac{2}{3}\right)\left(\frac{2}{3}\right)^{q/3},
\end{equation}
and substituting $h_q$ into the parameter-free dissipation cutoffs $s_{*,q} = \eta_K \sqrt{2/(1 - h_q)}$ and $\tau_{*,q} = \tau_\eta [2/(1 - h_q)]^{(1 - h_q)/2}$ (Theorems~\ref{thm:spatial_crossover} and~\ref{thm:temporal_crossover} for $p = 2$) yields the moment-dependent cutoff horizons ($s_{*,q}/\eta_K$ and $\tau_{*,q}/\tau_K$) reported in Table~\ref{tab:intermittency_cutoffs}. Two structural predictions emerge:
\begin{table}[h]
\centering
{\small}
\renewcommand{\arraystretch}{1}
\begin{tabular}{cccccc}
\toprule
\textbf{Moment $q$} & $\zeta_q^{\mathrm{K41}}$ & \textbf{Anomalous $\zeta_q$} & \textbf{Dominant $h_q$} & \textbf{Spatial $s_{*,q}/\eta_K$} & \textbf{Temporal $\tau_{*,q}/\tau_\eta$} \\
\midrule
1 & 0.333 & 0.364 & 0.347 & 1.750 & 1.441 \\
2 & 0.667 & 0.696 & 0.317 & 1.712 & 1.443 \\
3 & 1.000 & 1.000 & 0.291 & 1.680 & 1.444 \\
4 & 1.333 & 1.280 & 0.269 & 1.654 & 1.445 \\
6 & 2.000 & 1.778 & 0.231 & 1.613 & 1.444 \\
8 & 2.667 & 2.211 & 0.203 & 1.584 & 1.443 \\
10 & 3.333 & 2.593 & 0.181 & 1.563 & 1.441 \\
12 & 4.000 & 2.938 & 0.165 & 1.547 & 1.440 \\
14 & 4.667 & 3.254 & 0.152 & 1.536 & 1.439 \\
16 & 5.333 & 3.548 & 0.142 & 1.527 & 1.438 \\
18 & 6.000 & 3.824 & 0.135 & 1.520 & 1.437 \\
20 & 6.667 & 4.088 & 0.129 & 1.516 & 1.436 \\
\bottomrule
\end{tabular}
\caption{Moment-dependent spatial ($s_{*,q}$) and temporal ($\tau_{*,q}$) dissipation cutoffs for $p = 2$.}
\label{tab:intermittency_cutoffs}
\end{table}
\begin{enumerate}
    \item \textbf{Penetration of High Moments into the Dissipation Range:} Because high-order moments sample intense vortex filaments with smaller $h_q$, the spatial cutoff $s_{*,q}$ shrinks monotonically from $1.750\,\eta_K$ at $q = 1$ down to $1.516\,\eta_K$ at $q = 20$ (approaching the exact She--L\'ev\^eque asymptote $\frac{3}{2}\eta_K = 1.5\,\eta_K$ as $q \to \infty$ where $h_\infty = 1/9$, bounded below by the singular-filament limit $\sqrt{2}\,\eta_K \approx 1.414\,\eta_K$ for $h \to 0$; note that even at $q = 3$, concavity of $\zeta_q$ bends the local slope $h_3 = 0.291$ below $1/3$, shifting $s_{*,3} = 1.680\,\eta_K$ slightly inside the monofractal K41 crossover $\sqrt{3}\,\eta_K \approx 1.732\,\eta_K$), providing an exact geometric prediction for the intermediate dissipation range \cite{Frisch1991} (see Fig.~\ref{fig:intermittency_cutoffs}).
    \item \textbf{Invariance of the Lagrangian Temporal Cutoff ($\tau_{*,q}$):} Differentiating $\tau_*(h)/\tau_\eta = [2/(1-h)]^{(1-h)/2}$ with respect to $h$ locates a flat stationary maximum at $h = 1 - 2/e \approx 0.264$ (where $\tau_*/\tau_\eta = e^{1/e} \approx 1.445$). Consequently, the temporal dissipation horizon remains locked within $\tau_{*,q} \in [1.436, 1.445]\,\tau_\eta$ across every moment order $q \in [1, 20]$, explaining why intermittency strongly shifts spatial dissipation scales while leaving Lagrangian temporal decorrelation horizons nearly invariant.
\end{enumerate}

\section{Spontaneous Stochasticity and Richardson Dispersion}\label{sec:dissipation_anomaly}
In classical fluid mechanics, taking the inviscid limit ($\nu \to 0$) naively removes the viscous damping term $\nu\nabla^2 u$ from the Navier--Stokes equations, suggesting that kinetic energy should be conserved as in smooth Euler flows. Empirically, however, 3D turbulence obeys the {Zeroth Law}: the mean energy dissipation rate $\epsilon = \nu \langle |\nabla u|^2 \rangle$ converges to a strictly positive, viscosity-independent constant ($\lim_{\nu \to 0} \epsilon(\nu) = \epsilon_0 > 0$), a phenomenon known as the \textbf{inviscid dissipation anomaly} (see Section~\ref{sec:NonlinearDepletion} for relevant dynamics). Onsager conjectured that sustaining finite dissipation without viscosity requires the limiting Euler velocity field to lose Lipschitz regularity ($h \le 1/3 < 1$) \cite{Onsager1949}. Because Picard--Lindel\"of uniqueness fails for non-Lipschitz vector fields, Lagrangian particle trajectories $\dot{\mathbf{x}} = \mathbf{u}(\mathbf{x}, t)$ lose deterministic uniqueness in the inviscid limit---a mechanism termed \textbf{spontaneous stochasticity}, wherein fluid particle pairs separated by an infinitesimal initial distance diverge explosively in finite time via \textbf{Richardson $t^3$ super-diffusion} ($\langle r(t)^2 \rangle = g\epsilon t^3$) \cite{Richardson1926}. Explaining how deterministic PDEs generate irreversible energy loss, non-unique Lagrangian trajectories, and super-diffusive pair separation simultaneously as $\nu \to 0$ remains one of the deepest foundational problems in turbulence theory.

\subsection{Conical Apex Degeneracy on $\mathcal{N}_5$}\label{sec:apex_degeneracy}
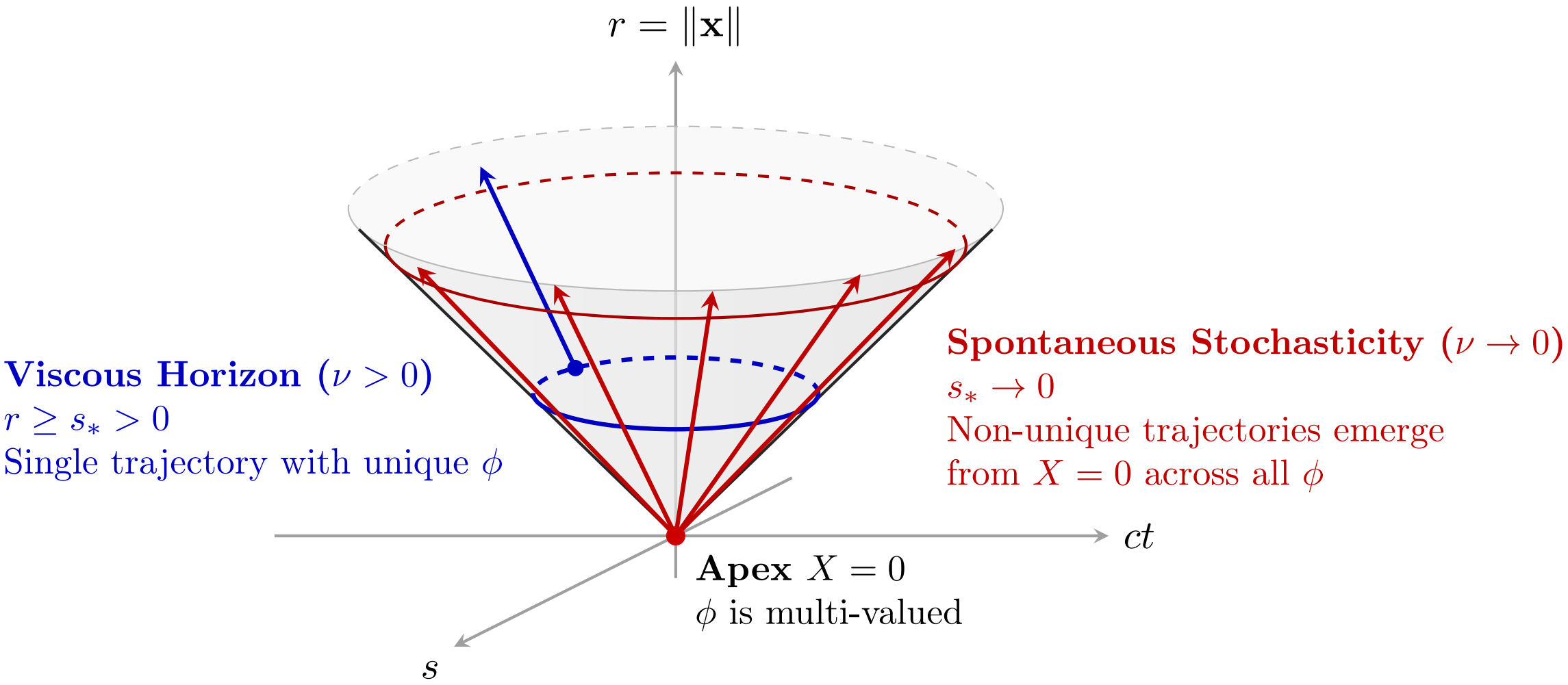
\begin{figure}[htbp]
\centering
\begin{tikzpicture}[scale=1.02, >=stealth]
    \draw[->, thick, gray!75] (-3.8,0) -- (4.1,0) node[right, black] {$ct$};
    \draw[->, thick, gray!75] (0,-0.4) -- (0,4.5) node[above, black] {$r = \|\mathbf{x}\|$};
    \draw[->, thick, gray!75] (1.1,0.55) -- (-2.1,-1.05) node[below left, black] {$s$};

    \shade[left color=gray!14, right color=gray!24, opacity=0.70]
        (0,0) -- (-3.00,2.904) arc (194.6:345.4:3.1 and 0.78) -- cycle;
    \fill[gray!10, opacity=0.45]
        (0,3.1) ellipse (3.1 and 0.78);

    \draw[thin, gray!55, dashed] (3.1,3.1) arc (0:180:3.1 and 0.78);
    \draw[thin, gray!55] (-3.1,3.1) arc (180:360:3.1 and 0.78);

    \draw[thick, black!85] (0,0) -- (-3.00,2.904);
    \draw[thick, black!85] (0,0) -- (3.00,2.904);

    \draw[very thick, blue!75!black, dashed]
        (1.35,1.35) arc (0:180:1.35 and 0.34);
    \draw[very thick, blue!75!black]
        (-1.35,1.35) arc (180:360:1.35 and 0.34);
    \fill[blue!75!black] (-0.95, 1.59) circle (2.2pt);
    \node[blue!75!black, font=\small, align=left] at (-4.0, 1.10)
        {\textbf{Viscous Horizon ($\nu > 0$)}\\$r \ge s_* > 0$ \\ Single trajectory with unique $\phi$};

    \draw[very thick, blue!75!black, ->]
        (-0.95, 1.59) -- (-1.85, 3.5);

    \draw[very thick, red!75!black, ->] (0,0) -- (-2.45, 2.55);
    \draw[very thick, red!75!black, ->] (0,0) -- (-1.15, 2.38);
    \draw[very thick, red!75!black, ->] (0,0) -- (0.35, 2.32);
    \draw[very thick, red!75!black, ->] (0,0) -- (1.75, 2.48);
    \draw[very thick, red!75!black, ->] (0,0) -- (2.65, 2.72);

    \draw[thick, red!65!black, dashed]
        (2.75,2.75) arc (0:180:2.75 and 0.69);
    \draw[thick, red!65!black]
        (-2.75,2.75) arc (180:360:2.75 and 0.69);
    \node[red!75!black, font=\small, align=left] at (5.50, 1.20)
        {\textbf{Spontaneous Stochasticity ($\nu \to 0$)}\\$s_* \to 0$\\ Non-unique trajectories emerge \\ from $X = 0$ across all $\phi$};

    \fill[red!80!black] (0,0) circle (2.6pt);
    \node[below right, font=\small, align=left] at (0.05,-0.05)
        {\textbf{Apex $X = 0$}\\$\phi$ is multi-valued};         
\end{tikzpicture}
\caption{Conical apex degeneracy on $\mathcal{N}_5$. For $\nu > 0$ (blue), the cutoff $s_* > 0$ keeps trajectories on smooth $S^1$ fibers with a unique phase $\phi$ and deterministic path. As $\nu \to 0$ (red), $s_* \to 0$ collapses trajectories onto the apex $X = 0$ ($\nabla_X F(0) = 0$, $\det J = 0$), fanning across all $\phi \in S^1$ into a probability measure $\mu_t$.}
\label{fig:apex_degeneracy}
\end{figure}

Spontaneous stochasticity occurs when the limits of vanishing small-scale noise ($\delta \to 0$) and vanishing viscosity ($\nu \to 0$) fail to commute for Lagrangian particle trajectories $\mathbf{x}^{\nu,\delta}(t)$ \cite{Bernard1998, Eyink2015, Drivas2017}:
\begin{equation}
    \lim_{\delta \to 0} \lim_{\nu \to 0} \mathbb{P}\!\left(\mathbf{x}^{\nu,\delta}(t) \in A\right) = \mu_t(A) \neq \delta_{\mathbf{x}^{\mathrm{det}}(t)}(A),
\end{equation}
where $\mu_t$ is a non-trivial probability measure rather than a single deterministic trajectory $\delta_{\mathbf{x}^{\mathrm{det}}(t)}$. On the 5D null cone $\mathcal{N}_5 = \{ X = \mathbf{x} + (ct)e_4 + s e_5 \in \R^{3,2} \mid F(X) \equiv X^2 = \|\mathbf{x}\|^2 - (ct)^2 - s^2 = 0 \}$, the 5D vector gradient is $\nabla_X F(X) = 2X$. Parameterizing the $(e_4, e_5)$ two-time plane in polar coordinates ($ct = r\cos\phi$, $s = r\sin\phi$, where $r = \|\mathbf{x}\| \ge 0$ satisfies $X^2 = 0$ identically) reveals two distinct geometric regimes:
\begin{enumerate}
    \item \textbf{Finite Viscosity ($\nu > 0 \implies s_* > 0$):} Eddies are bounded below by the dissipation crossover $s_* > 0$ (Theorem~\ref{thm:spatial_crossover}), ensuring $X \neq 0$ and $\nabla_X F(X) = 2X \neq 0$. By the Implicit Function Theorem, $\mathcal{N}_5 \setminus \{0\}$ is a smooth 4D manifold fibered by $S^1$ phase circles with a well-defined phase angle $\phi = \operatorname{atan2}(s, ct)$ and a unique tangent hyperplane $X \cdot \dot{X} = 0$.
    \item \textbf{Inviscid Limit ($\nu \to 0 \implies s_* \to 0$):} As $\nu \to 0$, $s_* \propto \nu^{3/4} \to 0$ collapses initial pair separations onto the conical apex $X = 0$. At the vertex, $\nabla_X F(0) = 0$, the Jacobian determinant of the $(r, \phi) \mapsto (ct, s)$ polar map vanishes ($\det J = r = 0$), and $\phi = \operatorname{atan2}(0, 0)$ becomes multi-valued across all of $S^1$, leaving no unique tangent vector to select a deterministic path (see Fig.~\ref{fig:apex_degeneracy}).
\end{enumerate}

\subsection{The 5D Multivector Evolution Equation and $W_{5\mathrm{D}}^2$ Discriminant}\label{sec:w5d_discriminant}
Consider two fluid parcels separated by a spatial distance $r(\tau)$ along a radial unit direction $\hat{r}$ ($\hat{r}^2 = +1$), tracked at observer time $t(\tau)$ and resolution scale $s(\tau)$ via the 5D separation vector
\begin{equation}
    X(\tau) = r(\tau)\hat{r} + (ct(\tau))e_4 + s(\tau)e_5 \in \mathcal{N}_5.
\end{equation}
Because any trajectory on the null cone must preserve $X(\tau)^2 = r(\tau)^2 - (ct(\tau))^2 - s(\tau)^2 = 0$, its evolution in proper time $\tau$ is generated by a 5D conformal rotor transformation $X(\tau) = R(\tau) X_0 \tilde{R}(\tau)$ with $R(\tau) \in \mathrm{Spin}(3,2)$ and $R\tilde{R} = 1$. Differentiating with respect to $\tau$ and applying $\dot{\tilde{R}} = -\tilde{R}\dot{R}\tilde{R}$ gives the commutator:
\begin{equation}
    \frac{dX}{d\tau} = \dot{R} X_0 \tilde{R} + R X_0 \dot{\tilde{R}} = (\dot{R}\tilde{R}) X - X (\dot{R}\tilde{R}) = \frac{1}{2}\big(W_{5\mathrm{D}} X - X W_{5\mathrm{D}}\big) = W_{5\mathrm{D}} \cdot X,
    \label{eq:5d_evolution}
\end{equation}
where $W_{5\mathrm{D}} \equiv 2\dot{R}\tilde{R}$ is the 5D angular-velocity bivector in the $\mathrm{SO}(1,2)$ subalgebra spanned by three fundamental rates:
\begin{equation}
    W_{5\mathrm{D}} = \gamma\mathcal{E}_{\mathbf{r}} + \omega\mathcal{J} + \sigma\mathcal{K}_{\mathbf{r}},
\end{equation}
representing scale dilation ($\mathcal{E}_{\mathbf{r}} = \hat{r} e_5$, rate $\gamma$), two-time phase rotation ($\mathcal{J} = e_4 e_5$, rate $\omega$), and sweeping boost ($\mathcal{K}_{\mathbf{r}} = \hat{r} e_4$, rate $\sigma$). $W_{5\mathrm{D}}$ acts as the {dynamical evolution generator}, measuring the local rates of change $(\gamma, \omega, \sigma)$ that drive a trajectory along $\mathcal{N}_5$.

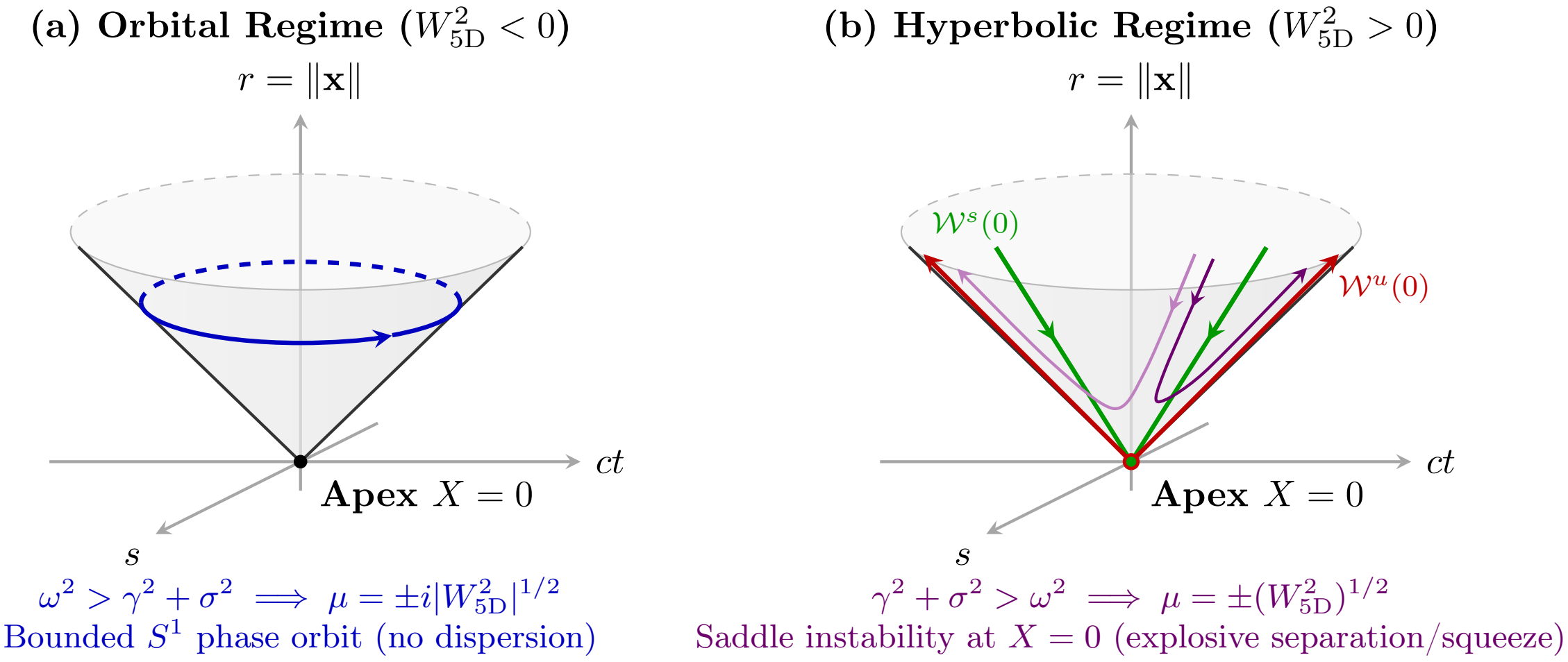
\begin{figure}[htbp]
\centering
\begin{tikzpicture}[scale=0.92, >=stealth]
\begin{scope}[shift={(-4.3,0)}]
    \draw[->, thick, gray!70] (-2.6,0) -- (2.9,0) node[right, black, font=\small] {$ct$};
    \draw[->, thick, gray!70] (0,-0.3) -- (0,3.6) node[above, black, font=\small] {$r = \|\mathbf{x}\|$};
    \draw[->, thick, gray!70] (0.8,0.4) -- (-1.5,-0.75) node[below left, black, font=\small] {$s$};

    \shade[left color=gray!12, right color=gray!22, opacity=0.70]
        (0,0) -- (-2.30,2.226) arc (194.6:345.4:2.38 and 0.60) -- cycle;
    \fill[gray!10, opacity=0.45] (0,2.38) ellipse (2.38 and 0.60);
    \draw[thin, gray!55, dashed] (2.38,2.38) arc (0:180:2.38 and 0.60);
    \draw[thin, gray!55] (-2.38,2.38) arc (180:360:2.38 and 0.60);
    \draw[thick, black!80] (0,0) -- (-2.30,2.226);
    \draw[thick, black!80] (0,0) -- (2.30,2.226);

    \draw[very thick, blue!75!black, dashed]
        (1.65,1.65) arc (0:180:1.65 and 0.42);
    \draw[very thick, blue!75!black, ->]
        (-1.65,1.65) arc (180:305:1.65 and 0.42);
    \draw[very thick, blue!75!black]
        (0.95,1.31) arc (305:360:1.65 and 0.42);

    \fill[black] (0,0) circle (2pt);
    \node[below right, font=\small, align=left] at (0.05,-0.05)
        {\textbf{Apex $X = 0$}};   

    \node[font=\small\bfseries, align=center] at (0, 4.5)
        {(a) Orbital Regime ($W_{5\mathrm{D}}^2 < 0$)};
    \node[blue!75!black, font=\footnotesize, align=center] at (0, -1.6)
        {$\omega^2 > \gamma^2 + \sigma^2 \implies \mu = \pm i|W_{5\mathrm{D}}^2|^{1/2}$\\Bounded $S^1$ phase orbit (no dispersion)};
\end{scope}

\begin{scope}[shift={(4.3,0)}]
    \draw[->, thick, gray!70] (-2.6,0) -- (2.9,0) node[right, black, font=\small] {$ct$};
    \draw[->, thick, gray!70] (0,-0.3) -- (0,3.6) node[above, black, font=\small] {$r = \|\mathbf{x}\|$};
    \draw[->, thick, gray!70] (0.8,0.4) -- (-1.5,-0.75) node[below left, black, font=\small] {$s$};

    \shade[left color=gray!12, right color=gray!22, opacity=0.70]
        (0,0) -- (-2.30,2.226) arc (194.6:345.4:2.38 and 0.60) -- cycle;
    \fill[gray!10, opacity=0.45] (0,2.38) ellipse (2.38 and 0.60);
    \draw[thin, gray!55, dashed] (2.38,2.38) arc (0:180:2.38 and 0.60);
    \draw[thin, gray!55] (-2.38,2.38) arc (180:360:2.38 and 0.60);
    \draw[thick, black!80] (0,0) -- (-2.30,2.226);
    \draw[thick, black!80] (0,0) -- (2.30,2.226);

    \draw[very thick, green!60!black, -] (-1.4, 2.22) -- (0,0);
    \draw[very thick, green!60!black, ->] (-1.4, 2.22) -- (-0.79, 1.25);
    \draw[very thick, green!60!black, -] (1.4, 2.22) -- (0,0);
    \draw[very thick, green!60!black, ->] (1.4, 2.22) -- (0.79, 1.25);
    \node[green!60!black, font=\scriptsize, left] at (-1.0, 2.45){$\mathcal{W}^s(0)$};

    \draw[very thick, red!75!black, ->] (0,0) -- (2.15, 2.15);
    \draw[very thick, red!75!black, ->] (0,0) -- (-2.15, 2.15);
    \node[red!75!black, font=\scriptsize, right] at (2.00, 1.80) {$\mathcal{W}^u(0)$};

\draw[thick, violet!85!black, ->, smooth]
        plot coordinates {(0.85, 2.10) (0.35, 0.95) (0.28, 0.62) (0.75, 0.92) (1.82, 2.01)};
    \draw[thick, violet!85!black, ->] (0.85, 2.10) -- (0.63, 1.60);

    \draw[thick, violet!50!white, ->, smooth]
        plot coordinates {(0.66, 2.15) (0.15, 0.95) (-0.18, 0.55) (-0.85, 1.05) (-1.80, 2.00)};
    \draw[thick, violet!50!white, ->] (0.66, 2.15) -- (0.41, 1.55);

    \fill[red!80!black] (0,0) circle (2.5pt);
    \fill[green!60!black] (0,0) circle (1.5pt);
    \node[below right, font=\small, align=left] at (0.05,-0.05)
        {\textbf{Apex $X = 0$}};   

    \node[font=\small\bfseries, align=center] at (0, 4.5)
        {(b) Hyperbolic Regime ($W_{5\mathrm{D}}^2 > 0$)};
     \node[violet!85!black, font=\footnotesize, align=center] at (0, -1.6)
        {$\gamma^2 + \sigma^2 > \omega^2 \implies \mu = \pm(W_{5\mathrm{D}}^2)^{1/2}$\\Saddle instability at $X=0$ (explosive separation/squeeze)};
\end{scope}
\end{tikzpicture}
\caption{Dynamical phase portraits on the null cone $\mathcal{N}_5$ governed by the scalar discriminant $W_{5\mathrm{D}}^2 = \gamma^2 + \sigma^2 - \omega^2$ (Eq.~\eqref{eq:w5d_discriminant}). \textbf{(a)} When two-time rotation dominates ($W_{5\mathrm{D}}^2 < 0$), purely imaginary eigenvalues confine trajectories to closed $S^1$ phase circles at fixed separation. \textbf{(b)} When scale dilation and sweeping dominate ($W_{5\mathrm{D}}^2 > 0$), real opposite eigenvalues turn the apex $X = 0$ into a hyperbolic saddle point where compressive trajectories along the stable manifold $\mathcal{W}^s(0)$ (solid green) coalesce at the vertex and scatter outward along the unstable manifold $\mathcal{W}^u(0)$ (solid red), flanked by nearby off-apex hyperbolic trajectories (dark and light violet) that diverge along opposite branches.}
\label{fig:w5d_regimes}
\end{figure}

Evaluating the inner contractions $\mathcal{E}_{\mathbf{r}} \cdot X = -r e_5 - s\hat{r}$, $\mathcal{K}_{\mathbf{r}} \cdot X = -r e_4 - (ct)\hat{r}$, and $\mathcal{J} \cdot X = (ct)e_5 - s e_4$ splits Eq.~\eqref{eq:5d_evolution} along $\{\hat{r}, e_4, e_5\}$ into the coupled linear system:
\begin{equation}
    \dot{r} = -\gamma s - \sigma(ct), \qquad c\dot{t} = -\omega s - \sigma r, \qquad \dot{s} = -\gamma r + \omega(ct),
    \label{eq:5d_coupled_ode}
\end{equation}
which preserves the null-cone constraint $r\dot{r} - (ct)(c\dot{t}) - s\dot{s} = 0$ identically. Because $\mathcal{E}_{\mathbf{r}}^2 = +1$, $\mathcal{K}_{\mathbf{r}}^2 = +1$, and $\mathcal{J}^2 = -1$ mutually anticommute, squaring $W_{5\mathrm{D}}$ yields the scalar discriminant $W_{5\mathrm{D}}^2$, which directly governs the characteristic eigenvalues of Eq.~\eqref{eq:5d_coupled_ode}:
\begin{equation}
    \mu \in \left\{ 0, \, +(W_{5\mathrm{D}}^2)^{1/2}, \, -(W_{5\mathrm{D}}^2)^{1/2} \right\}, \qquad W_{5\mathrm{D}}^2 = \gamma^2 + \sigma^2 - \omega^2.
    \label{eq:w5d_discriminant}
\end{equation}
The sign of $W_{5\mathrm{D}}^2$ separates bounded phase oscillations from explosive pair dispersion:
\begin{itemize}
    \item \textbf{Phase-Locked Orbital Regime ($W_{5\mathrm{D}}^2 < 0$, $\omega^2 > \gamma^2 + \sigma^2$):} The non-zero eigenvalues $\mu = \pm i|W_{5\mathrm{D}}^2|^{1/2}$ are purely imaginary, confining particle pairs to stable, bounded orbits along closed $S^1$ phase fibers without exponential separation.
    \item \textbf{Hyperbolic Dispersion Regime ($W_{5\mathrm{D}}^2 > 0$, $\gamma^2 + \sigma^2 > \omega^2$):} The non-zero eigenvalues $\mu = \pm(W_{5\mathrm{D}}^2)^{1/2}$ are real and opposite, turning the inviscid apex $X = 0$ into a hyperbolic saddle point that governs both forward and backward Lagrangian dispersion \cite{Bernard1998, Eyink2015, Eyink2024JFM}. In forward time, trajectories along the stable manifold $\mathcal{W}^s(0)$ ($\mu = -(W_{5\mathrm{D}}^2)^{1/2}$) represent compressive strain events that squeeze separated fluid parcels together onto $X = 0$ in finite time, whereas the unstable manifold $\mathcal{W}^u(0)$ ($\mu = +(W_{5\mathrm{D}}^2)^{1/2}$) spans the entire $S^1$ cone surface and amplifies infinitesimal perturbations exponentially into a random selection of phase angle $\phi$. In time-reversed Lagrangian dynamics, a continuous family of distinct past particle pairs can thus coalesce at the singular apex along $\mathcal{W}^s(0)$ and scatter outward along $\mathcal{W}^u(0)$, directly realizing the non-unique, measure-valued trajectory branching of spontaneous stochasticity (see Fig.~\ref{fig:w5d_regimes}).
\end{itemize}

\subsection{Non-Commuting Limits and Richardson's $t^3$ Dispersion Law}\label{sec:richardson_dispersion}
To see explicitly why the limits $\nu \! \to\!  0$ and $\delta \! \to\!  0$ fail to commute, we divide the inertial range between the integral scale $s_0$ and the viscous dissipation cutoff $s_*(\nu)$ into $N(\nu) = \lfloor \ln(s_0 / s_*(\nu)) / \ln 2 \rfloor$ discrete octave shells, where each step halves the scale:
\begin{equation}
    s_n = 2^{-n} s_0 \quad (n = 1, 2, \dots, N(\nu)), \qquad 2^{N(\nu)} = \frac{s_0}{s_*(\nu)}.
\end{equation}
On shell $n$, a typical eddy carries velocity amplitude $u(s_n) = u_0 (s_n / s_0)^h = u_0 2^{-nh}$. Suppose weak external noise injects an independent, zero-mean two-time phase jitter $\delta\phi_n$ ($\langle \delta\phi_n \rangle = 0$, $\langle \delta\phi_n^2 \rangle = \delta^2$) at shell $n$, generated by the phase rotor $R_{\delta\phi_n} = \exp(\frac{1}{2}\delta\phi_n \mathcal{J}) = 1 + \frac{1}{2}\delta\phi_n \mathcal{J} + \mathcal{O}(\delta^2)$. Lifting this small-scale perturbation up $n$ octave levels via the dilation operator $D_{n\lambda_0} = \exp(-\frac{1}{2}n\lambda_0 \mathcal{E}_{\mathbf{r}})$ ($\lambda_0 = \ln 2$) conjugates the phase generator $\mathcal{J}$ into a sweeping boost:
\begin{equation}
    D_{n\lambda_0} \mathcal{J} \tilde{D}_{n\lambda_0} = \mathcal{J}\cosh(n\ln 2) - \mathcal{K}_{\mathbf{r}}\sinh(n\ln 2).
\end{equation}
Because $\sinh(n\ln 2) = \frac{1}{2}(2^n - 2^{-n}) \sim \frac{1}{2} 2^n$ grows exponentially with depth $n$, the sweeping boost generator $\mathcal{K}_{\mathbf{r}} = \hat{r}e_4$ amplifies the shell velocity $u(s_n) = u_0 2^{-nh}$ by $2^n$, inducing a macroscopic sweeping velocity kick
\begin{equation}
    \Delta U_n = \frac{1}{2} u(s_n)\, \delta\phi_n\, 2^n = \frac{1}{2} u_0\, \delta\phi_n\, 2^{n(1-h)}.
\end{equation}
Whenever the velocity field is rough ($h < 1$), the exponent $1 - h > 0$ is strictly positive, so deeper shells amplify small-scale phase noise exponentially. Summing the variances of these uncorrelated kicks ($\langle \delta\phi_n \delta\phi_m \rangle = \delta^2 \delta_{nm}$, so they are additive) across all $N(\nu)$ active shells via the finite geometric series gives:
\begin{equation}\label{eq:noncommuting_variance}
    \left\langle \big(\Delta U_{\mathrm{sweep}}(\nu, \delta)\big)^2 \right\rangle = \sum_{n=1}^{N(\nu)} \langle \Delta U_n^2 \rangle = \frac{1}{4} u_0^2 \delta^2 \sum_{n=1}^{N(\nu)} 2^{2n(1-h)} = \frac{1}{4} C_h \, u_0^2 \delta^2 \left[ \left(\frac{s_0}{s_*(\nu)}\right)^{2(1-h)} - 1 \right],
\end{equation}
where $C_h \equiv 2^{2(1-h)} / (2^{2(1-h)} - 1)$. For Kolmogorov scaling ($h = 1/3$), $(s_0 / s_*(\nu))^{2(1-h)} = (s_0 / s_*(\nu))^{4/3} \propto \nu^{-1}$, directly separating the two orders of limits:
\begin{itemize}
    \item \textbf{Deterministic Limit ($\delta \! \to\!  0$ before $\nu\!  \to \! 0$):} At any fixed $\nu \! >\!  0$, the cutoff $s_*(\nu) \! >\!  0$ keeps the bracketed hyperbolic gain finite, so sending $\delta \to 0$ yields $\lim\limits_{\nu \to 0} \lim\limits_{\delta \to 0} \langle (\Delta U_{\mathrm{sweep}})^2 \rangle = 0$ and deterministic trajectories.
    \item \textbf{Spontaneous Stochasticity ($\nu\!  \to \! 0$ before $\delta \! \to\!  0$):} Sending $\nu \! \to\!  0$ first collapses $s_*(\nu) \! \to\!  0$ ($N(\nu) \! \to\!  \infty$), causing the hyperbolic gain $\propto \nu^{-1}$ to diverge. Infinitesimal phase jitter is amplified across infinitely many $\mathrm{SO}(1,2) \cong \mathrm{SL}(2,\R)$ cascade steps (Furstenberg's theorem \cite{Furstenberg1963}), leaving a finite macroscopic velocity variance $\sigma_U^2 > 0$ even in the subsequent $\delta \to 0$ limit.
\end{itemize}

Once particle pairs leave the singular apex $X = 0$ and enter the inertial range ($s_* \ll r(t) \ll s_0$), dimensional consistency of the 5D angular-velocity bivector $W_{5\mathrm{D}}$ with the local separation $r$ and constant energy flux $\epsilon$ uniquely fixes the hyperbolic Lyapunov growth rate (units of $\text{time}^{-1}$) to
\begin{equation}
    \mu(r) = (W_{5\mathrm{D}}^2)^{1/2} = c_0 \epsilon^{1/3} r^{-2/3},
\end{equation}
where $c_0 > 0$ is a dimensionless constant. Projecting the unstable hyperbolic eigenmode of Eq.~\eqref{eq:5d_evolution} onto the radial separation $r(t)$ in observer time $t$ yields the nonlinear growth equation:
\begin{equation}
    \frac{dr}{dt} = \mu(r)\, r = c_0 \epsilon^{1/3} r^{1/3}.
\end{equation}
Separating variables ($r^{-1/3}\,dr = c_0 \epsilon^{1/3}\,dt$) and integrating from the conical apex $r(0) = 0$ gives $\frac{3}{2} r(t)^{2/3} = c_0 \epsilon^{1/3} t$. Cubing both sides recovers \textbf{Richardson's $t^3$ dispersion law}:
\begin{equation}\label{eq:richardson_law}
    \langle r(t)^2 \rangle = \left(\frac{2 c_0}{3}\right)^3 \epsilon\, t^3 = g\,\epsilon\, t^3,
\end{equation}
with Richardson constant $g = (2c_0/3)^3$, showing how conical apex degeneracy and hyperbolic $\mathrm{SO}(1,2)$ amplification jointly produce irreversible super-diffusion as $\nu \to 0$, and the explosive separation of a pair of fluid particles \cite{Eyink2024JFM}.

\section{Smoothness and Candidate Finite-Time Singularities}\label{sec:regularity}
A central open question in mathematical fluid dynamics---the Navier--Stokes Millennium Prize problem---is whether initially smooth, finite-energy 3D velocity fields remain smooth for all time, or whether nonlinear self-amplification can drive a \textbf{finite-time singularity} at some blowup instant $T_*$. Taking the curl of the incompressible Navier--Stokes equations yields the 3D vorticity transport equation:
\begin{equation}
    \partial_t \boldsymbol{\omega} + (\mathbf{u} \cdot \nabla)\boldsymbol{\omega} = (\boldsymbol{\omega} \cdot \nabla)\mathbf{u} + \nu \nabla^2 \boldsymbol{\omega}.
\end{equation}
Whenever strain aligns with vortex filaments, the vortex-stretching term $(\boldsymbol{\omega} \cdot \nabla)\mathbf{u}$ creates a positive feedback loop that vanishes identically in 2D flows. By the Beale--Kato--Majda (BKM) theorem \cite{Beale1984}, a smooth 3D solution breaks down at $T_*$ if and only if the peak vorticity diverges non-integrably:
\begin{equation}
    \int_0^{T_*} \|\boldsymbol{\omega}(t)\|_\infty \, dt = \infty.
\end{equation}
This classical criterion reduces regularity to a condition on vorticity amplification---and immediately poses a sharp geometric question in $\Cl_{3,2}(\R)$: \textit{what does vorticity blowup mean on the 5D null cone $\mathcal{N}_5$, and what prevents a trajectory from reaching it?} Because spatial vorticity $\Omega = \nabla \wedge u$ scales inversely with squared eddy size ($\|\Omega_{\mathrm{vort}}\| \propto s^{-2}$), diverging vorticity corresponds to a hyperbolic dilation trajectory driving an eddy's scale coordinate $s(t)$ into the singular conical apex $X = 0$ in finite time. Building from this mapping, we translate Leray's self-similar blowup ansatz \cite{Leray1934, Necas1996} into a 5D dilation trajectory, derive the exact Casimir flux balance required to sustain it, and show how the viscous dissipation crossover ($s_* = \eta_K$) and geometric depletion arrest collapse before reaching the apex.

\subsection{Leray Self-Similar Collapse as a 5D Dilation Trajectory}\label{sec:leray_dilation}
To test whether a vortex can amplify without bound in finite time, consider Leray's self-similar collapse ansatz \cite{Leray1934}, in which a fixed spatial velocity profile $\mathbf{U}(\mathbf{y})$ (with rescaled coordinate $\mathbf{y} = \mathbf{x}/s(t)$) squeezes into a shrinking vortex core radius $s(t)$ while its peak speed grows inversely with $s(t)$:
\begin{equation}\label{eq:leray_ansatz}
    \mathbf{u}(\mathbf{x}, t) = \frac{1}{s(t)}\,\mathbf{U}\!\left(\frac{\mathbf{x}}{s(t)}\right).
\end{equation}
In the Navier--Stokes equations, the unsteady acceleration scales as $\partial_t \mathbf{u} \sim \dot{s}/s^2$ while the convective nonlinearity scales as $(\mathbf{u}\cdot\nabla)\mathbf{u} \sim s^{-3}$. Matching both terms ($\dot{s}/s^2 \propto s^{-3} \implies s\,\dot{s} = -a$) and integrating backward from $s(T_*) = 0$ fixes the square-root collapse law:
\begin{equation}\label{eq:leray_radius}
    s(t) = \big[2a(T_* - t)\big]^{1/2},
\end{equation}
where $a > 0$ sets the contraction rate (with $a = \nu$ in dimensional Navier--Stokes scaling).

Comparing Eq.~\eqref{eq:leray_ansatz} against inertial-range scaling $u(s) \propto s^h$ shows that Leray collapse carries the singular H\"older exponent $h = -1$. Because spatial gradients scale as $\nabla \propto 1/s(t)$ while velocity scales as $u \propto 1/s(t)$, the 3D vorticity vector diverges as
\begin{equation}\label{eq:bkm_divergence}
    \|\boldsymbol{\omega}(t)\| \propto \frac{1}{s(t)} \cdot \frac{1}{s(t)} = \frac{1}{s(t)^2} = \frac{1}{2a(T_* - t)} \xrightarrow{t \to T_*^-} \infty.
\end{equation}
Integrating Eq.~\eqref{eq:bkm_divergence} up to the blowup instant yields a logarithmic divergence required by the Beale--Kato--Majda breakdown criterion \cite{Beale1984},
\begin{equation}
    \int_0^{T_*} \|\boldsymbol{\omega}(t)\|_\infty \, dt \propto \int_0^{T_*} \frac{dt}{T_* - t} = \infty.
\end{equation}

In the conformal spacetime-scale geometry of $\mathcal{N}_5$, shrinking the resolution scale from a reference size $s_0$ down to $s(t)$ is generated by a continuous hyperbolic dilation rotor $D_{\lambda(t)} = \exp(-\frac{1}{2}\lambda(t)\mathcal{E}_{\mathbf{r}})$ ($\mathcal{E}_{\mathbf{r}} = \hat{r}e_5$) with log-scale parameter
\begin{equation}
    \lambda(t) = \ln\!\left(\frac{s(t)}{s_0}\right) = \frac{1}{2}\ln\!\left(\frac{2a(T_* - t)}{s_0^2}\right).
\end{equation}
As laboratory time approaches $t \to T_*^-$, the core radius contracts ($s(t) = s_0 e^{\lambda(t)} \to 0^+$) and $\lambda(t) \to -\infty$, driving the trajectory asymptotically into the singular conical apex $X = 0$. Because vorticity measures circulation per unit vortex-core area ($A \sim s(t)^2 = s_0^2 e^{2\lambda(t)}$), the Grade-2 spatial vorticity bivector carries inverse-area scaling weight $-2$, amplifying an initial reference bivector $\Omega_0$ via the hyperbolic factor $e^{-2\lambda(t)}$:
\begin{equation}\label{eq:bkm_5d_divergence}
    \|\Omega_{\mathrm{vort}}(t)\| = \|\Omega_0\|\, e^{-2\lambda(t)} = \|\Omega_0\|\,\frac{s_0^2}{2a(T_* - t)} \xrightarrow{t \to T_*^-} \infty,
\end{equation}
whose time integral $\int_0^{T_*} \|\Omega_{\mathrm{vort}}(t)\|_\infty \, dt \propto \int_0^{T_*} (T_* \!-\! t)^{-1}\,dt \!=\! \infty$ directly reproduces the exact Beale--Kato--Majda breakdown criterion as an infinite hyperbolic zoom into the null-cone apex.

\subsection{Casimir Enstrophy--Cascade Balance During Collapse}\label{sec:blowup_casimir}
Every physical state lifted onto the null cone $\mathcal{N}_5$ must satisfy the vanishing 5D Quadratic Casimir invariant ($C_2 = 0$, Eq.~\eqref{eq:casimir_c2}), which balances the positive-signature hyperbolic bivector norms ($\mathcal{D}_{\mathrm{scale}}^2, \mathcal{K}_{\mathrm{sweep}}^2 > 0$) against the negative-signature elliptic bivector norms ($\Omega_{\mathrm{vort}}^2, \mathcal{J}_{\mathrm{phase}}^2 < 0$):
\begin{equation}
    C_2 = \|\mathcal{D}_{\mathrm{scale}}(t)\|^2 + \|\mathcal{K}_{\mathrm{sweep}}(t)\|^2 - \|\Omega_{\mathrm{vort}}(t)\|^2 - \|\mathcal{J}_{\mathrm{phase}}(t)\|^2 = 0.
\end{equation}
Rearranging this identity reveals a strict geometric constraint on any candidate singularity: a contracting vortex core cannot amplify spatial enstrophy $\|\Omega_{\mathrm{vort}}(t)\|^2 \sim (T_* - t)^{-2}$ (Eq.~\eqref{eq:bkm_5d_divergence}) in isolation. Instead, enstrophy and two-time phase growth must be matched identically by an equal divergence in the scale-cascade flux and sweeping sectors:
\begin{equation}\label{eq:blowup_casimir_balance}
    \|\mathcal{D}_{\mathrm{scale}}(t)\|^2 + \|\mathcal{K}_{\mathrm{sweep}}(t)\|^2 = \|\Omega_{\mathrm{vort}}(t)\|^2 + \|\mathcal{J}_{\mathrm{phase}}(t)\|^2 \sim \frac{1}{(T_* - t)^2}.
\end{equation}
Passing to the sweep-gauged co-moving frame ($\mathcal{K}_{\mathrm{sweep}} = 0$, Section~\ref{sec:sweeping_gauge}) reduces Eq.~\eqref{eq:blowup_casimir_balance} to
\begin{equation}
    \|\mathcal{D}_{\mathrm{scale}}(t)\|^2 = \|\Omega_{\mathrm{vort}}(t)\|^2 + \|\mathcal{J}_{\mathrm{phase}}(t)\|^2 \sim \frac{1}{(T_* - t)^2},
\end{equation}
proving that sustained self-similar vorticity blowup is impossible unless the squared scale-gradient intensity $\|\mathcal{D}_{\mathrm{scale}}(t)\|^2$ (driving cross-scale energy transfer) diverges at the exact same $(T_* - t)^{-2}$ rate all the way down to $s(t) \to 0$. We next examine whether physical dynamics can sustain such a collapse.

\subsection{Viscous Crossover Barrier ($s_* = \eta_K$) and Geometric Depletion}\label{sec:viscous_arrest}
Within this conformal kinematics, two arrest mechanisms governed by viscosity and geometric alignment prevent a self-similar collapsing trajectory from reaching the singular apex $s = 0$:
\begin{enumerate}
    \item \textbf{Finite-Viscosity Crossover Barrier ($s_* = \eta_K$ for $\nu > 0$):} Evaluating the Spatial Conformal Dissipation-Crossover Law ($s_* = \eta_K [2/(1 - h)]^{1/2}$ for Gaussian cutoff $p = 2$, Theorem~\ref{thm:spatial_crossover}) at the Leray exponent $h = -1$ yields an exact lower bound at the Kolmogorov microscale:
    \begin{equation}\label{eq:leray_cutoff}
        s_*(-1) = \eta_K \left[\frac{2}{1 - (-1)}\right]^{1/2} = \eta_K \left(\frac{2}{2}\right)^{1/2} = \eta_K.
    \end{equation}
    For any strictly positive viscosity $\nu > 0$ ($\eta_K > 0$), a contracting vortex core intersects this dissipation horizon at the strictly positive pre-blowup time
    \begin{equation}
        T_* - t_* = \frac{\eta_K^2}{2a} > 0 \qquad \left(T_* - t_* = \frac{1}{2}\tau_\eta \;\text{ for }\; a = \nu\right).
    \end{equation}
While an idealized infinite-energy Leray profile rescales its local Kolmogorov scale with the shrinking core ($\eta_K^{\mathrm{loc}}(t) = (\nu^3/\epsilon_{\mathrm{loc}}(t))^{1/4} \propto (T_* - t)^{1/2} \propto s(t)$), global energy integrability rules out smooth self-similar Leray blowup in $\R^3$ \cite{Necas1996}. Relative to the fixed macroscopic dissipation horizon $\eta_{K,0} = (\nu^3/\epsilon_0)^{1/4} > 0$, entering $s(t) < \eta_{K,0}$ causes viscous scale-damping to overwhelm convective stretching, collapsing two-time phase coherence ($\|\mathcal{J}_{\mathrm{phase}}\|^2 \to 0$) and capping $\|\mathcal{D}_{\mathrm{scale}}\|^2$ in Eq.~\eqref{eq:blowup_casimir_balance} before $s = 0$ is reached.
    \item \textbf{Inviscid Geometric Depletion ($\nu \to 0$, $\eta_K \to 0$):} In the inviscid limit where the viscous microscale vanishes ($\eta_K \to 0$), regularity relies on geometric depletion of the convective nonlinearity $-u \cdot \Omega$, whose magnitude is governed by the multivector depletion factor $\mathcal{D}_{\mathrm{dep}} = \sin\theta_{\mathbf{u},\boldsymbol{\omega}}\,|\cos(\Delta\phi)|$ derived in Section~\ref{sec:geometric_depletion}. During intense filament stretching, two independent geometric mechanisms throttle $-u \cdot \Omega$ even without a viscous wall: (i) \textit{spatial Beltramization} ($\theta_{\mathbf{u},\boldsymbol{\omega}} \to 0$), in which helical alignment of velocity and vorticity maximizes the Grade-3 helicity trivector ($|u \wedge \Omega| \to |u|\|\Omega_{\mathrm{vort}}\|$) while driving the Grade-1 Lamb contraction $|-u \cdot \Omega| \propto \sin\theta_{\mathbf{u},\boldsymbol{\omega}} \to 0$; and (ii) \textit{two-time phase quadrature} ($\Delta\phi \to \pm\pi/2$), in which rapid $(e_4, e_5)$ phase rotation shifts velocity and vorticity out of phase ($|\cos(\Delta\phi)| \to 0$, transitioning toward the bounded orbital regime $W_{5\mathrm{D}}^2 < 0$ of Subsection~\ref{sec:w5d_discriminant}). Together, both effects drive $\mathcal{D}_{\mathrm{dep}} \to 0$, dynamically quenching self-amplification during extreme stretching events.
\end{enumerate}

Overall, the Navier--Stokes regularity problem is reframed as a geometric competition on the null cone $\mathcal{N}_5$. While a self-similar Leray collapse attempts to drive a hyperbolic dilation trajectory ($\lambda(t) \to -\infty$) into the conical apex $X = 0$ with matching $(T_* - t)^{-2}$ growth in spatial enstrophy and scale-gradient intensity (Eq.~\eqref{eq:blowup_casimir_balance}), the viscous dissipation horizon ($s_* = \eta_K > 0$) intercepts the contracting core before it can reach $s = 0$---providing a direct geometric counterpart to both the non-existence of smooth stable Leray blowup in $\R^3$ \cite{Necas1996} and the viscous truncation of unstable self-similar profiles at finite Reynolds number \cite{Wang2025PINN}. In the inviscid limit ($\eta_K \to 0$), geometric depletion ($\mathcal{D}_{\mathrm{dep}} \to 0$) via spatial Beltramization and two-time phase quadrature serves as the remaining barrier suppressing the active convective nonlinearity $-u \cdot \Omega$.

In light of recent computer-assisted constructions of finite-time blowup for smoothly forced 3D Navier--Stokes flows via inward-spiraling, axially stretched vortex filaments \cite{OpenAI2026NS}, these geometric criteria also clarify the precise structural conditions required for a singular trajectory to reach the apex $X = 0$. Specifically, a blowup solution must break unforced isotropic self-similarity ($h \neq -1$) by sustaining external scale-gradient injection ($\|\mathcal{D}_{\mathrm{scale}}\|^2 \to \infty$ in Eq.~\eqref{eq:blowup_casimir_balance}) down to arbitrarily small scales, while preserving a radial inflow component perpendicular to the axial vorticity ($\sin\theta_{\mathbf{u},\boldsymbol{\omega}} \neq 0$) to evade Beltrami depletion.

\section{Topological Vortex Reconnection}\label{sec:vortex_reconnection}
While Kelvin's circulation theorem forbids changes in vortex-line topology in an ideal inviscid fluid, colliding antiparallel vortex tubes in real viscous flows undergo localized core flattening, pinch-off, and cross-linking into closed vortex rings \cite{Kida1994, Hussain2011}. This topological surgery governs the breakdown of aircraft trailing wake vortices (Crow instability), drives energy transfer across inertial scales, and generates intense bursts of aeroacoustic sound. A central theoretical challenge in classical 3D vortex dynamics is explaining \textbf{fast reconnection}: why self-induced Biot--Savart curvature drives vortex pinch-off on a circulation-controlled inertial timescale $\tau_{\mathrm{rec}} \sim d_0^2 / \Gamma$ that remains finite and viscosity-independent as $\nu \to 0$ \cite{Hussain2011, Yao2022}, rather than the slow diffusive timescale $\tau_{\mathrm{slow}} \sim d_0^2 / \nu \propto \mathrm{Re} \to \infty$.

Within $\Cl_{3,2}(\R)$, vortex topology and reconnection timescale are unified directly on the 5D null cone $\mathcal{N}_5$. One-dimensional vortex filaments are represented algebraically as Grade-3 trivectors $C \in \bigwedge^3 \Cl_{3,2}(\R)$ \cite{Doran2003}, where infinite straight vortex lines satisfy $C \wedge e_\infty = 0$ while closed finite-radius vortex rings satisfy $C_{\mathrm{ring}} \wedge e_\infty \neq 0$ with $C_{\mathrm{ring}}^2 = R_{\mathrm{ring}}^2 > 0$. Mutual Biot--Savart induction generates a localized special conformal rotor $K_b$ that arches straight filaments into tangent arcs, while the 5D angular-velocity discriminant $W_{5\mathrm{D}}^2 = \gamma^2 + \sigma^2 - \omega^2$ (Eq.~\eqref{eq:w5d_discriminant}) and two-time phase lag $\Delta\phi$ separate slow viscous diffusion from fast hyperbolic pinch-off.

\subsection{Grade-3 Trivector Surgery and Slow vs.\ Fast Reconnection}\label{sec:trivector_surgery}
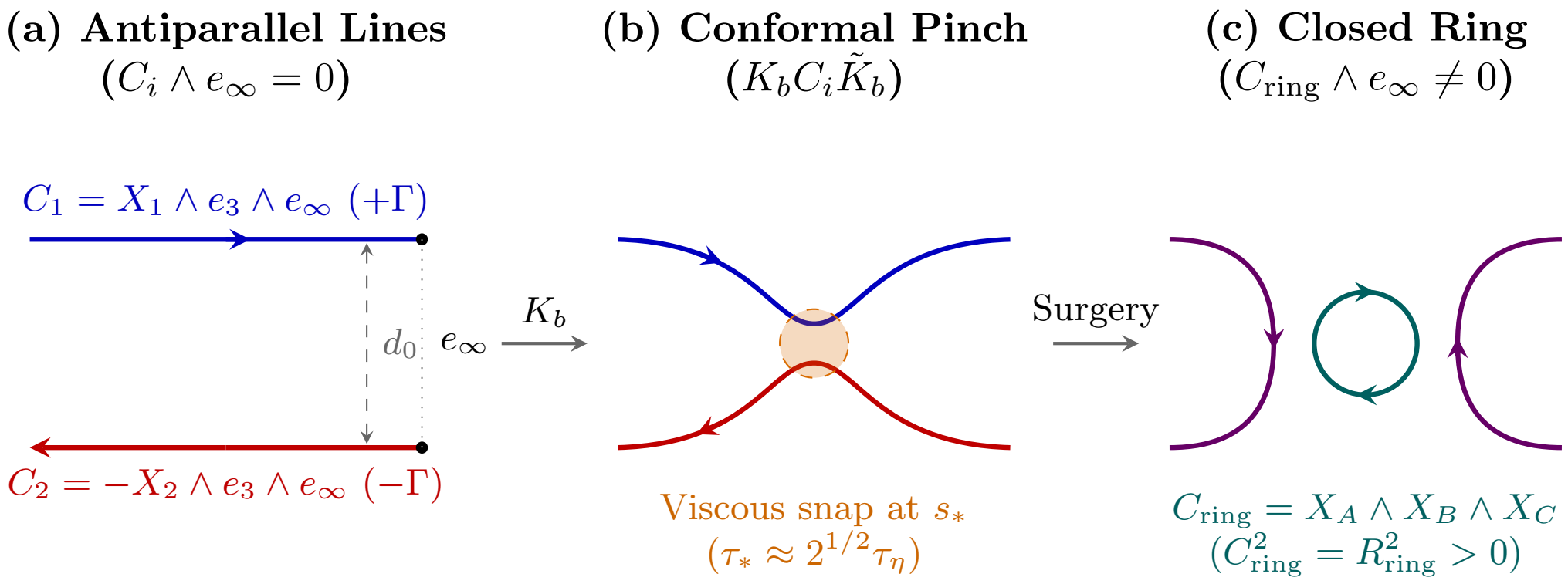
\begin{figure}[b!]
\centering
\begin{tikzpicture}[scale=1.05, >=stealth]
%
    \begin{scope}[shift={(0,0)}]
        \node[font=\small\bfseries, align=center] at (0, 2.35) {(a) Antiparallel Lines\\($C_i \wedge e_\infty = 0$)};
        \draw[very thick, blue!75!black, ->] (-1.6, 0.85) -- (0.2, 0.85);
        \draw[very thick, blue!75!black] (0, 0.85) -- (1.6, 0.85);
        \node[above, font=\footnotesize, blue!75!black] at (0, 0.88) {$C_1 = X_1 \wedge e_3 \wedge e_\infty$ ($+\Gamma$)};
        \draw[very thick, red!75!black, <-] (-1.6, -0.85) -- (0, -0.85);
        \draw[very thick, red!75!black] (0, -0.85) -- (1.6, -0.85);
        \node[below, font=\footnotesize, red!75!black] at (0, -0.88) {$C_2 = -X_2 \wedge e_3 \wedge e_\infty$ ($-\Gamma$)};
        \draw[<->, dashed, gray!80!black] (1.15, -0.82) -- (1.15, 0.82) node[midway, right, font=\footnotesize] {$d_0$};
        \fill[black] (1.6, 0.85) circle (1.4pt);
        \fill[black] (1.6, -0.85) circle (1.4pt);
        \node[right, font=\footnotesize] at (1.62, 0) {$e_\infty$};
        \draw[dotted, gray] (1.6, -0.85) -- (1.6, 0.85);
    \end{scope}

    \draw[->, thick, gray!80!black] (2.25, 0) -- (2.95, 0) node[midway, above, font=\footnotesize, black] {$K_b$};

    \begin{scope}[shift={(4.8,0)}]
        \node[font=\small\bfseries, align=center] at (0, 2.35) {(b) Conformal Pinch\\($K_b C_i \tilde{K}_b$)};
        \draw[very thick, blue!75!black] (-1.6, 0.85) .. controls (-0.5, 0.82) and (-0.35, 0.16) .. (0, 0.16)
                                           .. controls (0.35, 0.16) and (0.5, 0.82) .. (1.6, 0.85);
        \draw[very thick, blue!75!black, ->] (-0.96, 0.74) -- (-0.75, 0.66);
        \draw[very thick, red!75!black] (-1.6, -0.85) .. controls (-0.5, -0.82) and (-0.35, -0.16) .. (0, -0.16)
                                          .. controls (0.35, -0.16) and (0.5, -0.82) .. (1.6, -0.85);
        \draw[very thick, red!75!black, <-] (-0.96, -0.74) -- (-0.75, -0.645);
        \fill[orange!85!black, opacity=0.25] (0,0) circle (0.28);
        \draw[dashed, orange!85!black] (0,0) circle (0.28);
        \node[below, font=\footnotesize, orange!80!black, align=center] at (0, -1.1) {Viscous snap at $s_*$\\($\tau_* \approx 2^{1/2}\tau_\eta$)};
    \end{scope}

    \draw[->, thick, gray!80!black] (6.75, 0) -- (7.45, 0) node[midway, above, font=\footnotesize, black] {Surgery};

    \begin{scope}[shift={(9.3,0)}]
        \node[font=\small\bfseries, align=center] at (0, 2.35) {(c) Closed Ring\\($C_{\mathrm{ring}} \wedge e_\infty \neq 0$)};
        \draw[very thick, violet!80!black] (-1.6, 0.85) .. controls (-0.85, 0.85) and (-0.75, 0.35) .. (-0.75, 0)
                                             .. controls (-0.75, -0.35) and (-0.85, -0.85) .. (-1.6, -0.85);
        \draw[very thick, violet!80!black, ->] (-0.75, 0.1) -- (-0.75, -0.05);
        \draw[very thick, violet!80!black] (1.6, 0.85) .. controls (0.85, 0.85) and (0.75, 0.35) .. (0.75, 0)
                                             .. controls (0.75, -0.35) and (0.85, -0.85) .. (1.6, -0.85);
        \draw[very thick, violet!80!black, ->] (0.75, -0.1) -- (0.75, 0.05);
        \draw[very thick, teal!75!black] (0,0) circle (0.42);
        \draw[very thick, teal!75!black, ->] (0, 0.42) -- (0.08, 0.42);
        \draw[very thick, teal!75!black, ->] (0, -0.42) -- (-0.08, -0.42);
        \node[below, font=\footnotesize, teal!75!black, align=center] at (0, -1.1) {$C_{\mathrm{ring}} = X_A \wedge X_B \wedge X_C$\\($C_{\mathrm{ring}}^2 = R_{\mathrm{ring}}^2 > 0$)};
    \end{scope}
\end{tikzpicture}
\caption{Topological vortex reconnection as Grade-3 conformal trivector surgery on $\mathcal{N}_5$ (Eqs.~\eqref{eq:vortex_lines}--\eqref{eq:vortex_ring}). \textbf{(a)} Infinite antiparallel vortex lines $C_1, C_2$ anchored at the point at infinity ($C_i \wedge e_\infty = 0$). \textbf{(b)} Mutual Biot--Savart induction generates a special conformal rotor $K_b$ that bends the filaments inward along a hyperbolic collapse trajectory ($W_{5\mathrm{D}}^2 > 0$) until reaching the dissipation-crossover horizon $s_*$. \textbf{(c)} Viscous cross-diffusion completes conformal surgery into a detached closed vortex ring trivector ($C_{\mathrm{ring}} \wedge e_\infty \neq 0$, $C_{\mathrm{ring}}^2 = R_{\mathrm{ring}}^2 > 0$) over the viscosity-independent fast timescale $\tau_{\mathrm{total}} \to d_0^2/(c_1\Gamma)$.}
\label{fig:vortex_reconnection}
\end{figure}

Consider two approaching antiparallel vortex filaments of circulation $\pm\Gamma$ aligned along $e_3$ with initial separation $d_0$. In $\Cl_{3,2}(\R)$, these infinite lines are represented as null trivectors anchored at the conformal point at infinity $e_\infty$ \cite{Doran2003}:
\begin{equation}\label{eq:vortex_lines}
    C_1 = X_1 \wedge e_3 \wedge e_\infty, \qquad C_2 = -X_2 \wedge e_3 \wedge e_\infty, \qquad C_i \wedge e_\infty = 0.
\end{equation}
Mutual Biot--Savart strain induces a localized special conformal rotor $K_b = 1 + b \wedge e_o$ (with pinch vector $b = R_{\mathrm{pinch}}^{-1} e_1$), shifting the point at infinity via $e_\infty \mapsto e_\infty - b - \frac{1}{2}b^2 e_o$. Because $C'_i \wedge e_\infty \neq 0$ for the transformed trivectors $C'_i = K_b C_i \tilde{K}_b$, the initially straight lines bend inward into tangent arcs. At the point of closest approach, viscous cross-diffusion severs the antiparallel bridge and fuses the outer arcs via conformal surgery into a detached closed vortex ring trivector (Fig.~\ref{fig:vortex_reconnection}):
\begin{equation}\label{eq:vortex_ring}
    C_{\mathrm{ring}} = X_A \wedge X_B \wedge X_C, \qquad C_{\mathrm{ring}}^2 = R_{\mathrm{ring}}^2 > 0, \qquad C_{\mathrm{ring}} \wedge e_\infty \neq 0.
\end{equation}
During pinch-off, the 5D Quadratic Casimir balance $C_2 = \|\mathcal{D}_{\mathrm{scale}}\|^2 + \|\mathcal{K}_{\mathrm{sweep}}\|^2 - \|\Omega_{\mathrm{vort}}\|^2 - \|\mathcal{J}_{\mathrm{phase}}\|^2 = 0$ (Eq.~\eqref{eq:casimir_c2}) channels released enstrophy and rotated spatial helicity ($D_\lambda(e_1 e_2 e_3)\tilde{D}_\lambda = \cosh\lambda\, e_1 e_2 e_3 - \sinh\lambda\, e_1 e_2 e_5$) into daughter cascade rings ($\mathcal{D}_{\mathrm{scale}}$) and Kelvin-wave or acoustic radiation ($\mathcal{J}_{\mathrm{phase}}$).

Whether two colliding vortex tubes undergo slow diffusive merger or fast viscosity-independent pinch-off is governed directly by the sign of $W_{5\mathrm{D}}^2 = \gamma^2 + \sigma^2 - \omega^2$ and the two-time phase lag $\Delta\phi$ between the cores:
\begin{itemize}
    \item \textbf{Slow Viscous Reconnection ($W_{5\mathrm{D}}^2 \le 0$ or $\Delta\phi = \pm\pi/2$).}
    When vortex filaments lock into phase quadrature ($\cos\Delta\phi = 0$, forming braided helical pairs with maximal Grade-3 helicity $H = u \wedge \Omega$) or lack self-stretching curvature ($\gamma^2 + \sigma^2 \le \omega^2$), trajectories remain trapped on elliptic $S^1$ phase fibers (Fig.~\ref{fig:w5d_regimes}a). Core separation decays solely through molecular diffusion, $d(t) \sim [\nu(T_* - t)]^{1/2}$, yielding a slow reconnection timescale $\tau_{\mathrm{slow}} \propto d_0^2 / \nu \propto \mathrm{Re} \to \infty$ that diverges in the inviscid limit.
    \item \textbf{Fast Hyperbolic Reconnection ($W_{5\mathrm{D}}^2 > 0$ and $|\cos\Delta\phi| \approx 1$).}
    Antiparallel core alignment maximizes the active Lamb contraction $|{-}u \cdot \Omega|\,|\cos(\Delta\phi)|$, driving the hyperbolic stretching rate $\gamma \sim \Gamma / d(t)^2$ above $\omega$. Core separation collapses along an inviscid hyperbolic trajectory $d(t) = (d_0^2 - c_1 \Gamma t)^{1/2}$ until reaching the spatial dissipation-crossover horizon $s_* = \eta_K [2/(1 - h)]^{1/2}$ ($s_* = 2^{1/2}\eta_K$ in the singular core limit $h \to 0$; Theorem~\ref{thm:spatial_crossover}), where two-time phase coherence collapses ($\|\mathcal{J}_{\mathrm{phase}}\|^2 \to 0$) and viscous bridging completes over the temporal crossover duration $\tau_* \approx 2^{1/2}\tau_\eta$:
    \begin{equation}\label{eq:fast_reconnection}
        \tau_{\mathrm{total}} = \underbrace{\frac{d_0^2 - s_*^2}{c_1 \Gamma}}_{\text{Inviscid hyperbolic approach}} + \underbrace{2^{1/2}\tau_\eta}_{\text{Viscous snap } (\propto \nu^{1/2})} \xrightarrow{\nu \to 0} \frac{d_0^2}{c_1 \Gamma} = \mathrm{Constant} > 0,
    \end{equation}
    recovering fast, viscosity-independent vortex reconnection in the high-Reynolds-number limit \cite{Hussain2011, Yao2022}. Moreover, when colliding vortices are embedded in a rough turbulent background ($h \!=\! 1/3$), fast reconnection connects directly to the spontaneous stochasticity mechanism of Subsections~\ref{sec:w5d_discriminant}--\ref{sec:richardson_dispersion}: as established for hydrodynamic circulation \cite{Eyink2024JFM, Eyink2006} and its magnetohydrodynamic flux-freezing counterpart \cite{Eyink2013Nature}, Lagrangian trajectory branching at the singular apex $X \!=\! 0$ enables anomalous line slippage without molecular dissipation, generalizing the dissipation-crossover duration in Eq.~\eqref{eq:fast_reconnection} to $\tau_*\!=\! 3^{1/2}\tau_\eta \!\propto\! \nu^{1/2}$ ($s_* \!=\! 3^{1/2}\eta_K$\!) while preserving a strictly finite, viscosity-independent reconnection time as $\nu \!\to\! 0$.
\end{itemize}

We see that this formulation turns topological vortex reconnection from a singular breakdown of Kelvin's theorem into an algebraic conformal transition between null and non-null Grade-3 trivectors on $\mathcal{N}_5$. By separating the inviscid hyperbolic collapse ($W_{5\mathrm{D}}^2 > 0$) from the localized viscous snap at $s_* = 2^{1/2}\eta_K$, the $\Cl_{3,2}(\R)$ framework provides a compact analytical basis for modeling wake-vortex decay, cascade ring generation, and reconnection in engineering flows.

\section{Subcritical Laminar-to-Turbulent Transition}\label{sec:subcritical_transition}
A classic paradox in hydrodynamic stability is that canonical wall-bounded shear flows---most notably cylindrical Hagen--Poiseuille pipe flow---remain linearly stable to infinitesimal perturbations at all Reynolds numbers ($\mathrm{Re} \to \infty$) under classical Orr--Sommerfeld eigenvalue analysis, yet undergo an abrupt subcritical (bypass) transition around $\mathrm{Re} \approx 2000$. Above this threshold, finite-amplitude disturbances organize into localized, metastable turbulent puffs that proliferate via splitting into sustained turbulence above $\mathrm{Re} \approx 2040$ \cite{Avila2011} and space-filling slugs above $\mathrm{Re} \approx 2700$, triggered by a critical perturbation amplitude scaling empirically as $\delta_c \propto \mathrm{Re}^{-1}$ \cite{Hof2003}. 

In classical 3D vector calculus, explaining bypass transition requires invoking non-orthogonal eigenmodes and transient algebraic growth outside standard linear stability theory. Within $\Cl_{3,2}(\R)$, however, this subcritical threshold emerges directly as a geometric phase boundary on the 5D null cone $\mathcal{N}_5$: shear advection introduces a non-commuting sweeping boost ($\mathcal{K}_{\mathbf{r}}$) that competes against viscous two-time phase restoration ($\mathcal{J}$), driving the 5D angular-velocity bivector $W_{5\mathrm{D}}$ across the null-bivector surface $W_{5\mathrm{D}}^2 = 0$ without requiring unstable linear eigenvalues.

\subsection{Null-Bivector Bifurcation ($W_{5\mathrm{D}}^2 = 0$) and the $\delta_c \propto \mathrm{Re}^{-1}$ Threshold}\label{sec:null_bivector_threshold}
In the 5D rotor evolution equation $\dot{X} = W_{5\mathrm{D}} \cdot X$ on $\mathcal{N}_5$ (Subsection~\ref{sec:w5d_discriminant}, Eqs.~\eqref{eq:5d_evolution}--\eqref{eq:w5d_discriminant}), local perturbation stability is governed directly by the scalar square of the $\mathrm{SO}(1,2)$ angular-velocity bivector $W_{5\mathrm{D}} = \gamma\mathcal{E}_{\mathbf{r}} + \omega\mathcal{J} + \sigma\mathcal{K}_{\mathbf{r}}$:
\begin{equation}\label{eq:transition_discriminant}
    W_{5\mathrm{D}}^2 = \gamma^2 + \sigma^2 - \omega^2,
\end{equation}
where $\omega \sim \nu/L^2$ measures the viscous phase-rotation rate in the two-time plane ($\mathcal{J} = e_4 e_5$, $\sigma$ measures non-normal shear-advection boost ($\mathcal{K}_{\mathbf{r}} = \hat{r} e_4$), and $\gamma$ measures cross-scale energy cascade dilation ($\mathcal{E}_{\mathbf{r}} = \hat{r} e_5$). The null-bivector surface $W_{5\mathrm{D}}^2 = 0$ partitions the 5D phase space into three distinct dynamical regimes:
\begin{enumerate}
    \item \textbf{Laminar Orbital Regime ($W_{5\mathrm{D}}^2 < 0 \iff \omega^2 > \gamma^2 + \sigma^2$):} Viscous phase restoration dominates shear boosting, yielding purely imaginary eigenvalues $\mu = \pm i(\omega^2 - \gamma^2 - \sigma^2)^{1/2}$. Any finite disturbance remains trapped in bounded phase oscillations along a compact $S^1$ phase circle on $\mathcal{N}_5$ without hyperbolic amplification, allowing molecular viscosity to damp the perturbation back into smooth laminar shear.
    \item \textbf{Null-Bivector Bifurcation Threshold ($W_{5\mathrm{D}}^2 = 0 \iff \gamma^2 + \sigma^2 = \omega^2$):} Exactly on the boundary, all eigenvalues vanish ($\mu = 0$) and $W_{5\mathrm{D}}$ becomes a nilpotent null bivector ($W_{5\mathrm{D}}^2 = 0$). Expanding the conformal rotor $R(\tau) = \exp(\frac{\tau}{2}W_{5\mathrm{D}})$ in Taylor series terminates identically at first order:
    \begin{equation}\label{eq:nilpotent_growth}
        R(\tau) = \exp\!\left(\frac{\tau}{2}W_{5\mathrm{D}}\right) = 1 + \frac{\tau}{2}W_{5\mathrm{D}} + \frac{\tau^2}{8}\underbrace{W_{5\mathrm{D}}^2}_{=\,0} + \dots = 1 + \frac{\tau}{2}W_{5\mathrm{D}}.
    \end{equation}
    Because $X(\tau) = R(\tau)X_0\tilde{R}(\tau)$ grows algebraically in $\tau$ despite having zero eigenvalues, Eq.~\eqref{eq:nilpotent_growth} captures the exact geometric mechanism of non-normal transient amplification (the lift-up of streamwise velocity streaks from cross-stream vortices) that bypasses linear Orr--Sommerfeld stability.
    \item \textbf{Turbulent Puff and Slug Regime ($W_{5\mathrm{D}}^2 > 0 \iff \gamma^2 + \sigma^2 > \omega^2$):} Once shear boosting overcomes viscous restoration, the eigenvalues $\mu = \pm(\gamma^2 + \sigma^2 - \omega^2)^{1/2}$ become real and opposite (hyperbolic saddle, Fig.~\ref{fig:w5d_regimes}b), igniting a downward scale cascade ($\gamma > 0$) toward the dissipation horizon $s_*$. Localized hyperbolic cores with $W_{5\mathrm{D}}^2 \gtrsim 0$ embedded within an elliptic laminar background ($W_{5\mathrm{D}}^2 < 0$) persist as self-sustaining turbulent puffs ($\mathrm{Re} \approx 2000$), whereas strongly hyperbolic cores ($W_{5\mathrm{D}}^2 \gg 0$) outrun viscous decay and expand ballistically as space-filling turbulent slugs ($\mathrm{Re} \gtrsim 2700$).
\end{enumerate}

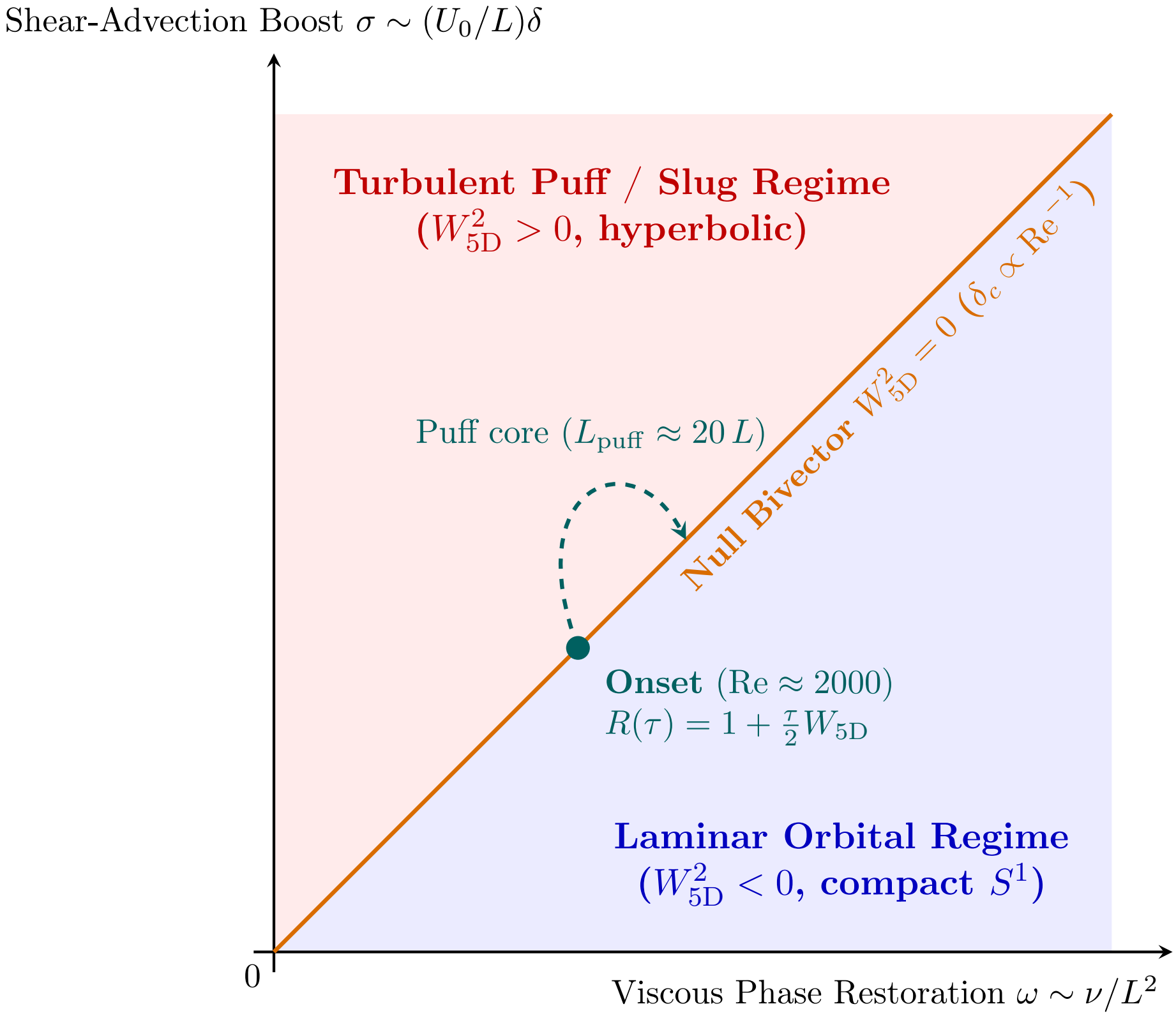
\begin{figure}[b!]
\centering
\begin{tikzpicture}[scale=1.4, >=stealth]

    \fill[blue!8] (0,0) -- (6.2,0) -- (6.2,6.2) -- cycle;
    \fill[red!8] (0,0) -- (0,6.2) -- (6.2,6.2) -- cycle;

    \draw[->, thick] (-0.15, 0) -- (6.65, 0) node[below left, yshift=-3pt, font=\small] {Viscous Phase Restoration $\omega \sim \nu / L^2$};
    \draw[->, thick] (0, -0.15) -- (0, 6.65) node[above, font=\small] {Shear-Advection Boost $\sigma \sim (U_0/L)\delta$};

    \draw[very thick, orange!85!black] (0,0) -- (6.2,6.2);
    \node[orange!85!black, font=\small\bfseries, rotate=45] at (4.55, 4.20) {Null Bivector $W_{5\mathrm{D}}^2 = 0$ ($\delta_c \propto \mathrm{Re}^{-1}$)};

    \node[blue!75!black, font=\normalsize\bfseries, align=center] at (4.2, 0.65) {Laminar Orbital Regime\\($W_{5\mathrm{D}}^2 < 0$, compact $S^1$)};
    \node[red!75!black, font=\normalsize\bfseries, align=center] at (2.5, 5.5) {Turbulent Puff / Slug Regime\\($W_{5\mathrm{D}}^2 > 0$, hyperbolic)};

    \fill[teal!75!black] (2.25, 2.25) circle (2.5pt);
    \node[below right, font=\small, teal!75!black, align=left] at (2.35, 2.20) {\textbf{Onset} ($\mathrm{Re} \approx 2000$)\\$R(\tau) = 1 + \frac{\tau}{2}W_{5\mathrm{D}}$};

    \draw[->, very thick, teal!75!black, dashed] (2.25, 2.25) .. controls (1.80, 3.45) and (2.65, 3.80) .. (3.05, 3.05);
    \node[above, font=\small, teal!75!black, align=center] at (2.35, 3.60) {Puff core ($L_{\mathrm{puff}} \approx 20\,L$)};

    \node[below left, font=\small] at (0,0) {$0$};

\end{tikzpicture}
\caption{Phase-space bifurcation diagram for subcritical pipe transition on $\mathcal{N}_5$ (Eqs.~\eqref{eq:transition_discriminant}--\eqref{eq:puff_length}). The null-bivector surface $W_{5\mathrm{D}}^2 = \gamma^2 + \sigma^2 - \omega^2 = 0$ separates elliptic laminar orbits ($W_{5\mathrm{D}}^2 < 0$) from hyperbolic turbulent dynamics ($W_{5\mathrm{D}}^2 > 0$). At onset ($\gamma \ll \sigma \sim \omega$), nilpotent growth $R(\tau) = 1 + \frac{\tau}{2}W_{5\mathrm{D}}$ triggers bypass transition at $\delta_c \propto \mathrm{Re}^{-1}$, while localized turbulent puffs relaminarize at their trailing edge after a compact $S^1$ phase shift $\Delta\phi = \omega(L_{\mathrm{puff}}/U_0) \sim \pi/2$ ($L_{\mathrm{puff}} \approx 19\text{--}30\,L$ at $\mathrm{Re} \approx 2000$).}
\label{fig:subcritical_phase}
\end{figure}

To determine the critical perturbation amplitude $\delta_c$ required to cross this threshold in a pipe or channel of diameter $L$ and bulk speed $U_0$, consider a finite-amplitude disturbance of dimensionless intensity $\delta = u'/U_0$. Whereas classical 3D Orr--Sommerfeld eigenvalues fail to detect any instability at finite $\mathrm{Re}$, in $\Cl_{3,2}(\R)$ the non-commuting Lie bracket $[\mathcal{K}_{\mathbf{r}}, \mathcal{J}] = -2\mathcal{E}_{\mathbf{r}}$ couples the hyperbolic shear boost ($\sigma \sim (U_0/L)\delta$) directly against elliptic viscous phase restoration ($\omega \sim \nu/L^2$) inside $W_{5\mathrm{D}}^2 = \gamma^2 + \sigma^2 - \omega^2$. Evaluating the nilpotent null-bivector threshold $W_{5\mathrm{D}}^2 = 0$ at onset ($\gamma \ll \sigma \sim \omega$) yields an exact algebraic bifurcation where transient lift-up ignites:
\begin{equation}\label{eq:subcritical_scaling}
    \sigma \sim \omega \implies \frac{U_0}{L}\,\delta_c \sim \frac{\nu}{L^2} \implies \delta_c \sim \frac{\nu}{U_0 L} = \mathrm{Re}^{-1},
\end{equation}
recovering the empirical subcritical transition threshold $\delta_c \propto \mathrm{Re}^{-1}$ \cite{Hof2003} directly from the null-bivector geometry of $\Cl_{3,2}(\R)$ (Fig.~\ref{fig:subcritical_phase}).

The compact $S^1$ phase geometry of $\mathcal{J} = e_4 e_5$ also fixes the equilibrium streamwise width $L_{\mathrm{puff}}$ of an isolated turbulent puff in a pipe of diameter $L$ (radius $R = L/2$). Rather than decaying smoothly with an infinite exponential tail, a localized hyperbolic pocket ($W_{5\mathrm{D}}^2 > 0$) advected at bulk speed $U_0$ inside an elliptic laminar background ($W_{5\mathrm{D}}^2 < 0$) relaminarizes sharply at its trailing edge once the phase rotor $\exp(\frac{1}{2}\omega\Delta t_{\mathrm{puff}}\mathcal{J})$ rotates triad phase coherence into quadrature ($\Delta\phi = \omega\,\Delta t_{\mathrm{puff}} \sim \pi/2$, driving $\mathcal{D}_{\mathrm{dep}} \propto |\cos\Delta\phi| \to 0$ over transit time $\Delta t_{\mathrm{puff}} = L_{\mathrm{puff}}/U_0$). For the least-damped cross-stream azimuthal roll mode ($m = 1$) in a circular pipe, the no-slip Stokes eigenvalue is fixed by the first zero of the Bessel function $J_2(k_\perp R) = 0$ at $k_\perp R = \alpha_{2,1} \approx 5.136$ \cite{Meseguer2003}, giving $k_\perp L = 2\alpha_{2,1} \approx 10.27$ and $\omega = \nu k_\perp^2 \approx 105.5\,\nu/L^2$. Substituting this phase-rotation rate into $\omega(L_{\mathrm{puff}}/U_0) \sim \pi/2$ yields:
\begin{equation}\label{eq:puff_length}
    \frac{L_{\mathrm{puff}}}{L} \sim \frac{\pi}{2}\frac{U_0}{\omega L} = \frac{\pi}{2}\frac{\mathrm{Re}}{(k_\perp L)^2} \approx \frac{\mathrm{Re}}{67.2}.
\end{equation}
Evaluating Eq.~\eqref{eq:puff_length} at the equilibrium puff onset $\mathrm{Re} \approx 2000$ predicts $L_{\mathrm{puff}} \approx 30\,L$ (and $L_{\mathrm{puff}} \approx 19\,L$ for unit phase shift $\Delta\phi \sim 1$, closely matching the classic experimental puff length $L_{\mathrm{puff}} \approx 20\,L$ \cite{Hof2003, Wygnanski1973}), while explaining why puffs elongate linearly with $\mathrm{Re}$ until merging into space-filling slugs above $\mathrm{Re} \approx 2700$.

\section{Wall-Bounded Turbulence}\label{sec:wall_bounded}
Near a solid boundary ($y = 0$), impermeability and no-slip conditions break spatial translation and rotation invariance, organizing turbulence into a multi-scale hierarchy of wall-attached eddies \cite{Townsend1976} and hairpin vortices. In the intermediate overlap layer ($30 \ll y^+ \ll \mathrm{Re}_\tau$), the mean streamwise velocity obeys Prandtl and von K\'arm\'an's universal logarithmic law of the wall ($U^+ = \kappa^{-1}\ln y^+ + B$) \cite{Prandtl1925, vonKarman1930}. However, capturing the self-similar scaling of the logarithmic layer, the lift-up of spanwise shear into three-dimensional hairpin structures, and the viscous sublayer cutoff ($y_*^+ \approx 3.5\text{--}5$) from first principles---particularly at high friction Reynolds numbers ($\mathrm{Re}_\tau \gtrsim 10^5$) beyond the reach of direct numerical simulation \cite{Marusic2010}---remains a central challenge in classical 3D turbulence theory.

Within the 5D spacetime-scale geometry of $\Cl_{3,2}(\R)$, wall-bounded turbulence emerges directly from \textbf{conformal symmetry breaking on the null cone $\mathcal{N}_5$}. Whereas homogeneous isotropic turbulence allows arbitrary scale-dilation trajectories across $s$, a solid wall at $y = 0$ acts as an impermeable geometric boundary that locks the resolution coordinate $s$ linearly to the wall-normal height $y$, turning hyperbolic dilations $D_\lambda$ into logarithmic velocity profiles and special conformal rotors $K_b$ into 3D hairpin vortices.

\subsection{Wall-Locked Dilation Gauge and Boundary-Layer Sublayers}\label{sec:wall_dilation}
Impermeability at $y = 0$ forbids eddies from penetrating the wall, truncating their characteristic size $s$ at the wall-normal distance. Following Townsend's attached-eddy hypothesis \cite{Townsend1976}, this geometric confinement imposes a linear conformal gauge condition on $\mathcal{N}_5$:
\begin{equation}\label{eq:wall_gauge}
    s(y) = \kappa\, y,
\end{equation}
where $\kappa \approx 0.40$ is the von K\'arm\'an constant. Moving vertically across self-similar attached-eddy hierarchies from a reference height $y_0$ to $y$ is therefore generated by a hyperbolic dilation rotor $D_\lambda = \exp(-\frac{1}{2}\lambda\mathcal{E}_2)$ ($\mathcal{E}_2 = e_2 e_5$) in the $(y, s)$ plane with log-scale depth
\begin{equation}\label{eq:wall_lambda}
    \lambda(y) = \ln\!\left(\frac{s(y)}{s(y_0)}\right) = \ln\!\left(\frac{y}{y_0}\right) = \ln y^+ - \ln y_0^+,
\end{equation}
where $y^+ = y u_\tau / \nu$ is the viscous wall unit and $u_\tau = (\tau_w / \rho)^{1/2}$ is the friction velocity set by wall shear stress $\tau_w$.

In the constant-stress overlap layer ($30 \ll y^+ \ll \mathrm{Re}_\tau$), the 5D dilation invariance of $D_\lambda$ requires velocity increments across successive attached-eddy octaves to remain scale-invariant ($\Delta U \sim u_\tau / \kappa$). Projecting the 5D scale-covariant derivative $s\partial_s$ onto the wall-locked gauge $s(y) = \kappa y$ ($s\partial_s = y\partial_y$) gives:
\begin{equation}
    s\partial_s U(y) = y\frac{dU}{dy} = \frac{u_\tau}{\kappa} \implies \frac{dU^+}{d(\ln y^+)} = \frac{1}{\kappa},
\end{equation}
where $U^+ = U / u_\tau$. Integrating along the hyperbolic dilation trajectory $\lambda(y)$ directly recovers the universal \textbf{Logarithmic Law of the Wall} \cite{Prandtl1925, vonKarman1930}:
\begin{equation}\label{eq:log_law}
    U^+(y^+) = \frac{1}{\kappa}\ln y^+ + B.
\end{equation}

Beyond the mean profile, the 5D conformal group $\mathrm{SO}(3,2)$ accounts for both coherent wall structures and the inner viscous sublayer cutoff:
\begin{itemize}
    \item \textbf{Hairpin Vortex Lift-Up via Special Conformal Rotors ($K_b$).}
In practical boundary layers, turbulent momentum transport and Reynolds shear stress ($-\overline{u'v'}$) are dominated by coherent $\Omega$-shaped hairpin vortices lifted away from the wall. In $\Cl_{3,2}(\R)$, mean wall shear initially generates flat spanwise vortex tubes represented as Grade-3 null trivectors $C_0 = X_0 \wedge e_3 \wedge e_\infty$ ($C_0 \wedge e_\infty = 0$) \cite{Doran2003}. Wall-normal ejections induce a localized special conformal rotor $K_b = 1 + b \wedge e_o$ (with upward pinch vector $b \propto e_2$), shifting the point at infinity via $e_\infty \mapsto e_\infty - b - \frac{1}{2}b^2 e_o$. Because $C' \wedge e_\infty \neq 0$ for the transformed trivector $C' = K_b C_0 \tilde{K}_b$, conformal inversion arches the flat spanwise tube upward into a curved hairpin loop inclined at roughly $45^\circ$ to the wall, capturing the primary sweep-and-ejection engine of boundary-layer turbulence algebraically.

    \item \textbf{Viscous Sublayer Horizon ($y_*^+ \approx 3.5\text{--}5$) and Wall-Function Matching.}
Closer to the wall, molecular viscosity damps out turbulent fluctuations and enforces the no-slip linear velocity profile $U^+ = y^+$. Evaluating the Spatial Conformal Dissipation-Crossover Law ($s_* = \eta_K [2/(1 - h)]^{1/2}$ for Gaussian cutoff $p = 2$, with inner Kolmogorov scale $\eta_K \sim \nu / u_\tau$; Theorem~\ref{thm:spatial_crossover}) along the wall-locked gauge $s(y) = \kappa y$ in the smooth-shear limit ($h \to 0$, $s_* = 2^{1/2}\eta_K$) directly fixes the inner viscous sublayer boundary at
\begin{equation}\label{eq:viscous_sublayer}
    \kappa y_*^+ \approx 2^{1/2} \implies y_*^+ \approx \frac{2^{1/2}}{\kappa} \approx 3.5\text{--}5.
\end{equation}
Below $y_*^+$, viscous scale-damping quenches two-time phase coherence ($\|\mathcal{J}_{\mathrm{phase}}\|^2 \to 0$) and shuts down turbulent mixing, while above $y_*^+$ fluctuations transition smoothly across the buffer zone into the logarithmic overlap layer near $y^+ \approx 30$ \cite{Marusic2010}---providing a natural geometric foundation for near-wall RANS and LES wall-function closures.
\end{itemize}

Taken together, this analysis demonstrates that the 5D conformal framework in $\Cl_{3,2}(\R)$ extends naturally beyond idealized homogeneous isotropic turbulence to genuinely anisotropic, inhomogeneous flows. By encoding solid boundaries directly as geometric gauge constraints on the null cone $\mathcal{N}_5$ (such as $s(y) = \kappa y$) and representing coherent structures via special conformal rotors $K_b$, the formalism can be coupled with complex wall geometries and curvilinear coordinate maps to model practical engineering boundary layers, aerodynamic drag, and wall-heat transfer at arbitrarily high Reynolds numbers.

\section{Conclusion}\label{sec:conclusion}
In this work, we have created a new geometric formalism for turbulence by elevating eddy resolution scale $s$ to an explicit, second timelike coordinate alongside 3D space and clock time inside the real Clifford algebra $\Cl_{3,2}(\R)$. Rather than burying scale interactions inside tangled spatial derivatives, our framework constrains fluid states to a five-dimensional null cone $\mathcal{N}_5$ (${\bf x}^2 - (ct)^2 - s^2 = 0$), whose circular, parabolic, and hyperbolic conic sections unify scale dilations, sweeping advection, triad phase rotations, and vortex curvature into linear $\mathrm{Spin}(3,2)$ rotors. At the heart of this geometry lies a single unbroken Quadratic Casimir conservation law, which enforces an exact balance between rotational enstrophy, triad phase coherence, cross-scale energy flux, and large-scale sweeping across every scale of motion.

By lifting incompressible turbulence onto this five-dimensional null cone, we recovered and explained a wide range of established turbulence results without adjustable parameters---not only validating our approach, but shedding new light on the physical causes where classical 3D theory remained empirical or opaque. Specifically: $\bullet$ for \textbf{large-scale random sweeping}, we showed that passive Eulerian decorrelation arises naturally from non-commuting scale and phase rotations and can be stripped away cleanly via a quasi-Lagrangian gauge. $\bullet$ For \textbf{nonlinear energy-transfer depletion}, we explained how spatial vortex alignment and two-time phase quadrature suppress convective stretching and fixed the Smagorinsky constant analytically ($\alpha_{\mathrm{fwd}} = 3^{-2/3}$). $\bullet$ For \textbf{inertial-range energy transfer}, we mapped Kolmogorov's constant cascade flux onto uniform scale-dilation translations across resolution shells. $\bullet$ For \textbf{viscous dissipation cutoffs and the spectral bottleneck}, we found exact, parameter-free spatial ($s_* = 3^{1/2}\,\eta_K$) and temporal ($\tau_* = 3^{1/3}\tau_\eta$) horizons triggered by the collapse of triad phase coherence. $\bullet$ For \textbf{multifractal intermittency}, we derived anomalous velocity scaling exponents ($h_q$) and showed how intense vortex filaments penetrate deeper into the dissipation range ($s_{*,q} \to \frac{3}{2}\eta_K$). $\bullet$ For \textbf{non-unique particle trajectories and explosive pair dispersion}, we traced non-commuting inviscid limits and Richardson's super-diffusion ($\langle r(t)^2 \rangle = g\epsilon t^3$) to geometric degeneracy at the conical apex ($X = 0$). $\bullet$ For \textbf{finite-time singularity formation and blowup arrest}, we showed that viscosity halts self-similar Leray collapse at the Kolmogorov microscale ($s_* = \eta_K$), while identifying the radial inflow and external scale-flux injection needed for forced filaments to reach $X = 0$. $\bullet$ For \textbf{topological vortex reconnection}, we explained fast, viscosity-independent pinch-off ($\tau_{\mathrm{total}} \to d_0^2/(c_1\Gamma)$) as conformal trivector surgery driven by hyperbolic core collapse. $\bullet$ For the \textbf{subcritical transition to turbulence in pipe flows}, we derived both the critical perturbation threshold ($\delta_c \propto \mathrm{Re}^{-1}$) and equilibrium turbulent puff length ($L_{\mathrm{puff}}$) from nilpotent growth on the null-bivector surface ($W_{5\mathrm{D}}^2 = 0$). $\bullet$ Finally, for \textbf{wall-bounded boundary layers}, we recovered Prandtl--von K\'arm\'an's logarithmic law of the wall, hairpin vortex lift-up, and the inner viscous sublayer cutoff ($y_*^+ \approx 3.5\text{--}5$) from conformal symmetry breaking on the null cone.

Beyond reproducing and expanding on classical results, our new geometric algebra framework uncovers three genuinely new theoretical results with broad physical significance: $\bullet$ \textbf{1st}, it reveals that local multifractal roughness ($h$) and two-time triad phase coherence ($\beta$) obey an exact unit-circle locking law ($h^2 + \beta^2 = 1$), showing that spatial intermittency is fundamentally a phase-synchronization effect governing how 5D conformal symmetry is broken across scales. $\bullet$ \textbf{2nd}, it exposes a striking asymmetry between spatial and temporal dissipation horizons: while the spatial cutoff ($s_{*,q}$) shrinks for intense intermittent events, the Lagrangian temporal cutoff ($\tau_{*,q}$) sits at a flat stationary maximum ($e^{1/e}\tau_\eta \approx 1.445\,\tau_\eta$) and remains virtually universal across all statistical moments. $\bullet$ \textbf{3rd}, it establishes an exact Casimir enstrophy--cascade coupling that strictly locks rotational enstrophy, phase coherence, and cross-scale gradient intensity together during both inertial cascades and extreme vortex-stretching events.

From a practical and computational perspective, these insights translate directly into concrete tools for engineering modeling and numerical simulation. Rather than requiring costly 5D simulations, the formalism yields a drop-in 3D Large Eddy Simulation subgrid force ($\mathbf{F}_{\mathrm{SGS}}^{\mathrm{3D}}$) that replaces nine-component Reynolds stress closures with a single Casimir-balanced vector featuring local phase-locked backscatter. Alongside this, a 5D spacetime-scale filter provides a natural foundation for low-dimensional dynamical systems on $\mathcal{N}_5$ and reduced-order modeling of transitional, wall-bounded, and wake-vortex flows. It also establishes a direct, parameter-free diagnostic test for Direct Numerical Simulations via the scale-filtered enstrophy-to-palinstrophy crossing ($\mathcal{R}_q(s_{*,q}) = 1$). Extending this framework to $\Cl_{4,2}(\R)$ to recover full relativistic covariance, or applying it directly to magnetohydrodynamic and plasma systems, represent natural next steps. Ultimately, the results presented here---and the clarity behind them---demonstrate the strength of the geometry of turbulence.

\section*{Acknowledgments}
An artificial intelligence language model assisted in preparing this manuscript, including tracking changes across sections, deriving numerical estimates, generating diagrams, and managing citations. All ideas, formulations, and claims were conceived and approved by the author.

\appendix
\section{Mathematical Reference for $\Cl_{3,2}(\R)$} \label{app:cl32}

\subsection{Generating Algebra, Metric Signature, and Graded Structure}
Following standard Clifford and geometric algebra conventions \cite{Hestenes1984, Lounesto2001} (see also \cite{Doran2003}), the real Clifford algebra $\Cl_{3,2}(\R) \cong \mathrm{Mat}(4,\R)$ is the associative unital algebra over $\R$ generated by five orthonormal basis vectors $\{e_1, e_2, e_3, e_4, e_5\}$ subject to the fundamental Clifford relation:
\begin{equation}
    e_i e_j + e_j e_i = 2 \eta_{ij}, \qquad \eta_{ij} = \mathrm{diag}(+1, +1, +1, -1, -1)_{ij}.
\end{equation}
For any two Grade-1 vectors $a = \sum_{i=1}^5 a^i e_i$ and $b = \sum_{j=1}^5 b^j e_j$, the associative geometric product decomposes into a symmetric scalar inner product and an antisymmetric Grade-2 wedge product:
\begin{equation}
    ab = a \cdot b + a \wedge b, \qquad a \cdot b = \frac{1}{2}(ab + ba) = \eta_{ij} a^i b^j, \qquad a \wedge b = \frac{1}{2}(ab - ba).
\end{equation}
By repeated exterior multiplication, $\Cl_{3,2}(\R)$ decomposes into a direct sum of six graded subspaces of total dimension $\sum_{k=0}^5 \binom{5}{k} = 2^5 = 32$:
\begin{equation}
    \Cl_{3,2}(\R) = \bigoplus_{k=0}^5 \bigwedge^k \R^{3,2}.
\end{equation}
The Grade-5 pseudoscalar $I = e_1 e_2 e_3 e_4 e_5$ commutes with all even-grade elements, anticommutes with all odd-grade elements ($I e_i = e_i I$ for $n=5$ odd), and satisfies $I^2 = (-1)^{5(5-1)/2} \det(\eta_{ij}) = (+1)(+1) = +1$, inducing Hodge duality $M^* = M I^{-1} = M I$ between grades $k$ and $5-k$.

\subsection{Reversion, Scalar Product, and Bivector Signature Table}
For any $k$-blade $A_k = a_1 \wedge a_2 \wedge \dots \wedge a_k$, the anti-automorphism of \textbf{reversion} ($\widetilde{AB} = \tilde{B}\tilde{A}$) reverses vector order:
\begin{equation}
    \tilde{A}_k = a_k \wedge \dots \wedge a_2 \wedge a_1 = (-1)^{k(k-1)/2} A_k.
\end{equation}
The invariant scalar inner product between two multivectors $A, B \in \Cl_{3,2}(\R)$ is defined via the Grade-0 projection $\langle \cdot \rangle_0$ as $\langle A \tilde{B} \rangle_0$, with squared norm $\|A\|^2 \equiv |\langle A \tilde{A} \rangle_0|$. For the 10 basis bivectors $e_{ij} \equiv e_i \wedge e_j$ ($i < j$), reversion gives $\tilde{e}_{ij} = -e_{ij}$, and their squares partition according to metric signature:

\begin{table}[htbp]
\centering
\renewcommand{\arraystretch}{1.15}
\begin{tabular}{llccc}
\toprule
\textbf{Subspace Sector} & \textbf{Basis Bivectors} & \textbf{Count} & \textbf{Square $(e_{ij})^2$} & \textbf{Casimir Sign in $C_2$} \\
\midrule
Spatial rotation ($\Omega_{\mathrm{vort}}$) & $e_{12}, e_{23}, e_{31}$ & 3 & $-1$ & $+$ \\
Two-time phase ($\mathcal{J}_{\mathrm{phase}}$) & $e_{45}$ & 1 & $-1$ & $+$ \\
Sweeping boost ($\mathcal{K}_{\mathrm{sweep}}$) & $e_{14}, e_{24}, e_{34}$ & 3 & $+1$ & $-$ \\
Scale dilation ($\mathcal{D}_{\mathrm{scale}}$) & $e_{15}, e_{25}, e_{35}$ & 3 & $+1$ & $-$ \\
\bottomrule
\end{tabular}
\caption{Algebraic signatures of the 10 bivector generators spanning $\mathfrak{so}(3,2) \cong \bigwedge^2 \R^{3,2}$.}
\end{table}

\subsection{Vector-Blade Contractions and Derivative Identities}
For a Grade-1 vector $a$ and a Grade-$k$ blade $B_k$, the geometric product splits into left contraction (grade $k-1$) and outer wedge (grade $k+1$):
\begin{equation}
    a B_k = a \cdot B_k + a \wedge B_k, \qquad a \cdot B_k = \frac{1}{2}\big(a B_k - (-1)^k B_k a\big), \qquad a \wedge B_k = \frac{1}{2}\big(a B_k + (-1)^k B_k a\big).
\end{equation}
For three spatial vectors $u, v, w \in \Cl_{3,0}$, the 3D cross product and scalar triple product map onto dualized wedge products via the spatial pseudoscalar $I_3 = e_1 e_2 e_3$ ($I_3^2 = -1$):
\begin{equation}
    u \times v = -I_3 (u \wedge v), \qquad u \cdot (v \times w) = -I_3 (u \wedge v \wedge w), \qquad u \cdot (\nabla \wedge u) = \frac{1}{2}\nabla(u^2) - (u \cdot \nabla)u.
\end{equation}
With the reciprocal basis $\{e^i\}$ satisfying $e^i \cdot e_j = \delta^i_j$ ($e^1=e_1, e^2=e_2, e^3=e_3, e^4=-e_4, e^5=-e_5$), the 5D vector derivative $D = e^i \partial_i = \nabla - \frac{1}{c}e_4\partial_t - e_5\partial_s$ squares to the 5D ultrahyperbolic wave operator:
\begin{equation}
    D^2 = D \cdot D = \nabla^2 - \frac{1}{c^2}\partial_t^2 - \partial_s^2.
\end{equation}

\subsection{Lie Group $\mathrm{Spin}(3,2)$, Rotor Conjugation, and Casimir Invariants}
The 10-dimensional bivector space $\bigwedge^2 \R^{3,2}$ endowed with the commutator $[A, B] \equiv AB - BA$ is isomorphic to the conformal Lie algebra $\mathfrak{so}(3,2) \cong \mathfrak{sp}(4, \R)$:
\begin{equation}
    [e_{ij}, e_{kl}] = 2\big(\eta_{jk} e_{il} - \eta_{ik} e_{jl} - \eta_{jl} e_{ik} + \eta_{il} e_{jk}\big).
\end{equation}
The double-cover spin group is $\mathrm{Spin}(3,2) = \{ R \in \Cl^+_{3,2}(\R) \mid R\tilde{R} = \pm 1 \}$, acting orthogonally on any $k$-vector $M_k$ via the grade-preserving sandwich map $M_k \mapsto R M_k \tilde{R}$ (with $R\tilde{R} = +1$ for proper orthochronous rotors). Using the Baker--Campbell--Hausdorff expansion $e^{-\frac{\theta}{2}A} B e^{\frac{\theta}{2}A} = B - \frac{\theta}{2}[A, B] + \frac{\theta^2}{8}[A, [A, B]] - \dots$, conjugation by the radial dilation rotor $D_\lambda = e^{-\frac{\lambda}{2}\mathcal{E}_{\mathbf{r}}}$ ($\mathcal{E}_{\mathbf{r}} = \hat{\mathbf{r}} e_5$) acts on the basis blades as:
\begin{equation}
    D_\lambda \hat{\mathbf{r}} \tilde{D}_\lambda = \hat{\mathbf{r}}\cosh\lambda + e_5\sinh\lambda, \quad D_\lambda e_5 \tilde{D}_\lambda = e_5\cosh\lambda + \hat{\mathbf{r}}\sinh\lambda, \quad D_\lambda \mathcal{J} \tilde{D}_\lambda = \mathcal{J}\cosh\lambda - \mathcal{K}_{\mathbf{r}}\sinh\lambda,
\end{equation}
while leaving transverse spatial vectors ($\mathbf{x}_\perp \cdot \hat{\mathbf{r}} = 0$) and clock time $e_4$ invariant. Finally, for any bivector $L = \Omega_{\mathrm{vort}} + \mathcal{K}_{\mathrm{sweep}} + \mathcal{D}_{\mathrm{scale}} + \mathcal{J}_{\mathrm{phase}} \in \bigwedge^2 \R^{3,2}$, the square decomposes into Grade-0 and Grade-4 parts, $L^2 = \langle L^2 \rangle_0 + L \wedge L$, yielding the two independent $\mathrm{SO}(3,2)$ Casimir invariants:
\begin{equation}
    C_2 \equiv -\langle L^2 \rangle_0 = \|\Omega_{\mathrm{vort}}\|^2 + \|\mathcal{J}_{\mathrm{phase}}\|^2 - \|\mathcal{D}_{\mathrm{scale}}\|^2 - \|\mathcal{K}_{\mathrm{sweep}}\|^2, \qquad C_4 \equiv \langle (L \wedge L)^2 \rangle_0.
\end{equation}

At any fixed event-scale point $X \in \mathcal{N}_5$, a local multi-mode superposition $L(X) = \omega_0 (X \wedge P_{\mathrm{tot}}(X))$ with $X^2 = 0$ and $X \cdot P_{\mathrm{tot}} = 0$ remains a simple null bivector, so both $L(X)^2 = \omega_0^2[(X \cdot P_{\mathrm{tot}})^2 - X^2 P_{\mathrm{tot}}^2] = 0$ and $L(X) \wedge L(X) = 0$ vanish identically, enforcing $C_2(X) = C_4(X) = 0$ pointwise (even when $P_{\mathrm{tot}}^2 \neq 0$), whereas integrating $L_{\mathrm{vol}} = \sum_a \omega_a (X_a \wedge P_a)$ across distinct points $X_a \neq X_b$ yields $X_a \cdot X_b \neq 0$ and leaves $C_2$ and $C_4$ as non-zero $\mathrm{Spin}(3,2)$ invariants.




\begin{thebibliography}{99}

\bibitem{Kraichnan1964}
R.~H.~Kraichnan,
``Kolmogorov's hypotheses and Eulerian turbulence theory,''
\textit{Physics of Fluids} \textbf{7}(11), 1723--1734 (1964).

\bibitem{Chen1989}
S.~Chen and R.~H.~Kraichnan,
``Sweeping decorrelation in isotropic turbulence,''
\textit{Physics of Fluids A} \textbf{1}(12), 2019--2024 (1989).

\bibitem{Hestenes1966}
D.~Hestenes,
\textit{Space-Time Algebra} (Gordon and Breach, New York, 1966).

\bibitem{Doran2003}
C.~Doran and A.~Lasenby,
\textit{Geometric Algebra for Physicists} (Cambridge University Press, Cambridge, 2003).

\bibitem{Castro2020}
C.~Castro,
``A geometric algebraic approach to fluid dynamics,''
\textit{Physics of Fluids} \textbf{32}(8), 087111 (2020).

\bibitem{Polyakov1993}
A.~M.~Polyakov,
``The theory of turbulence in two dimensions,''
\textit{Nuclear Physics B} \textbf{396}(2--3), 367--385 (1993).

\bibitem{Falkovich1993}
G.~Falkovich and A.~Hanany,
``Is 2D turbulence a conformal turbulence?''
\textit{Physical Review Letters} \textbf{71}(21), 3454--3457 (1993).

\bibitem{Bars2001}
I.~Bars,
``Survey of two-time physics,''
\textit{Classical and Quantum Gravity} \textbf{18}(16), 3113--3130 (2001).

\bibitem{Moffatt1969}
H.~K.~Moffatt,
``The degree of knottedness of tangled vortex lines,''
\textit{Journal of Fluid Mechanics} \textbf{35}(1), 117--129 (1969).

\bibitem{Donzis2010}
D.~A.~Donzis and K.~R.~Sreenivasan,
``The bottleneck effect and the Kolmogorov constant in isotropic turbulence,''
\textit{Journal of Fluid Mechanics} \textbf{657}, 171--188 (2010).

\bibitem{Frisch1991}
U.~Frisch and M.~Vergassola,
``A prediction of the multifractal model: the intermediate dissipation range,''
\textit{Europhysics Letters} \textbf{14}(5), 439--444 (1991).

\bibitem{Pao1965}
Y.-H.~Pao,
``Structure of turbulent velocity and scalar fields at large wavenumbers,''
\textit{Physics of Fluids} \textbf{8}(6), 1063--1075 (1965).

\bibitem{Kraichnan1959}
R.~H.~Kraichnan,
``The structure of isotropic turbulence at very high Reynolds numbers,''
\textit{Journal of Fluid Mechanics} \textbf{5}(4), 497--543 (1959).

\bibitem{Belinicher1987}
V.~I.~Belinicher and V.~S.~L'vov,
``A scale-invariant theory of fully developed hydrodynamic turbulence,''
\textit{Soviet Physics JETP} \textbf{66}(2), 303--313 (1987).

\bibitem{Smagorinsky1963}
J.~Smagorinsky,
``General circulation experiments with the primitive equations: I. The basic experiment,''
\textit{Monthly Weather Review} \textbf{91}(3), 99--164 (1963).

\bibitem{Germano1991}
M.~Germano, U.~Piomelli, P.~Moin, and W.~H.~Cabot,
``A dynamic subgrid-scale eddy viscosity model,''
\textit{Physics of Fluids A} \textbf{3}(7), 1760--1765 (1991).

\bibitem{Buaria2020}
D.~Buaria, A.~Pumir, and E.~Bodenschatz,
``Self-attenuation of extreme events in Navier--Stokes turbulence,''
\textit{Nature Communications} \textbf{11}, 5852 (2020).

\bibitem{Kolmogorov1941a}
A.~N.~Kolmogorov,
``The local structure of turbulence in incompressible viscous fluid for very large Reynolds numbers,''
\textit{Doklady Akademii Nauk SSSR} \textbf{30}, 301--305 (1941).

\bibitem{Kolmogorov1941b}
A.~N.~Kolmogorov,
``Dissipation of energy in locally isotropic turbulence,''
\textit{Doklady Akademii Nauk SSSR} \textbf{32}, 16--18 (1941).

\bibitem{She1994}
Z.-S.~She and E.~L\'ev\^eque,
``Universal scaling laws in fully developed turbulence,''
\textit{Physical Review Letters} \textbf{72}(3), 336--339 (1994).

\bibitem{Parisi1985}
G.~Parisi and U.~Frisch,
``On the singularity structure of fully developed turbulence,''
in \textit{Turbulence and Predictability in Geophysical Fluid Dynamics and Climate Dynamics}, edited by M.~Ghil, R.~Benzi, and G.~Parisi (North-Holland, Amsterdam, 1985), pp.~84--87.

\bibitem{Onsager1949}
L.~Onsager,
``Statistical hydrodynamics,''
\textit{Il Nuovo Cimento} \textbf{6}(Suppl.~2), 279--287 (1949).

\bibitem{Richardson1926}
L.~F.~Richardson,
``Atmospheric diffusion shown on a distance-neighbour graph,''
\textit{Proceedings of the Royal Society of London A} \textbf{110}(756), 709--737 (1926).

\bibitem{Bernard1998}
D.~Bernard, K.~Gaw\c{e}dzki, and A.~Kupiainen,
``Slow modes in passive advection,''
\textit{Journal of Statistical Physics} \textbf{90}(3--4), 519--569 (1998).

\bibitem{Eyink2015}
G.~L.~Eyink and T.~D.~Drivas,
``Spontaneous stochasticity and anomalous dissipation for Burgers equation,''
\textit{Journal of Statistical Physics} \textbf{158}(2), 386--432 (2015).

\bibitem{Drivas2017}
T.~D.~Drivas and G.~L.~Eyink,
``A Lagrangian fluctuation--dissipation relation for scalar turbulence. Part I. Flows with no bounding walls,''
\textit{Journal of Fluid Mechanics} \textbf{829}, 153--189 (2017).

\bibitem{Eyink2024JFM}
G.~L.~Eyink,
``Onsager's `ideal turbulence' theory,''
\textit{Journal of Fluid Mechanics} \textbf{988}, P1 (2024).

\bibitem{Furstenberg1963}
H.~Furstenberg,
``Noncommuting random products,''
\textit{Transactions of the American Mathematical Society} \textbf{108}(3), 377--428 (1963).

\bibitem{Beale1984}
J.~T.~Beale, T.~Kato, and A.~Majda,
``Remarks on the breakdown of smooth solutions for the 3-D Euler equations,''
\textit{Communications in Mathematical Physics} \textbf{94}(1), 61--66 (1984).

\bibitem{Leray1934}
J.~Leray,
``Sur le mouvement d'un liquide visqueux emplissant l'espace,''
\textit{Acta Mathematica} \textbf{63}(1), 193--248 (1934).

\bibitem{Necas1996}
J.~Ne\v{c}as, M.~R\r{u}\v{z}i\v{c}ka, and V.~\v{S}ver\'ak,
``On Leray's self-similar solutions of the Navier--Stokes equations,''
\textit{Acta Mathematica} \textbf{176}(2), 283--294 (1996).

\bibitem{Wang2025PINN}
Y.~Wang, T.~Buckmaster, J.~G\'omez-Serrano, et al.,
``Discovery of unstable singularities,''
arXiv:2509.14185 (2025).

\bibitem{OpenAI2026NS}
OpenAI,
``On the Navier--Stokes Millennium Prize Problem,''
Research Publication, September 8, 2026,
\url{https://openai.com/index/navier-stokes-solution/}.

\bibitem{Kida1994}
S.~Kida and M.~Takaoka,
``Vortex reconnection,''
\textit{Annual Review of Fluid Mechanics} \textbf{26}, 169--189 (1994).

\bibitem{Hussain2011}
F.~Hussain and K.~Duraisamy,
``Mechanics of viscous vortex reconnection,''
\textit{Physics of Fluids} \textbf{23}(2), 021701 (2011).

\bibitem{Yao2022}
J.~Yao and F.~Hussain,
``Vortex reconnection and turbulence cascade,''
\textit{Annual Review of Fluid Mechanics} \textbf{54}, 317--347 (2022).

\bibitem{Eyink2006}
G.~L.~Eyink,
``Breakdown of circulations invariance in turbulent fluids,''
\textit{Physica D: Nonlinear Phenomena} \textbf{214}(1), 33--53 (2006).

\bibitem{Eyink2013Nature}
G.~Eyink, E.~Vishniac, C.~Lalescu, H.~Aluie, K.~Kanov, K.~B\"urger, R.~Burns, C.~Meneveau, and A.~Szalay,
``Flux-freezing breakdown in high-conductivity magnetohydrodynamic turbulence,''
\textit{Nature} \textbf{497}(7450), 466--469 (2013).

\bibitem{Avila2011}
K.~Avila, D.~Moxey, A.~de Lozar, M.~Avila, D.~Barkley, and B.~Hof,
``The onset of turbulence in pipe flow,''
\textit{Science} \textbf{333}(6039), 192--196 (2011).

\bibitem{Hof2003}
B.~Hof, A.~Juel, and T.~Mullin,
``Scaling of the turbulence transition threshold in a pipe,''
\textit{Physical Review Letters} \textbf{91}(24), 244502 (2003).

\bibitem{Meseguer2003}
\'A.~Meseguer and L.~N.~Trefethen,
``Linearized pipe flow to Reynolds number $10^7$,''
\textit{Journal of Computational Physics} \textbf{186}(1), 178--197 (2003).

\bibitem{Wygnanski1973}
I.~J.~Wygnanski and F.~H.~Champagne,
``On transition in a pipe. Part 1. The origin of puffs and slugs and the flow in a turbulent slug,''
\textit{Journal of Fluid Mechanics} \textbf{59}(2), 281--335 (1973).

\bibitem{Townsend1976}
A.~A.~Townsend,
\textit{The Structure of Turbulent Shear Flow}, 2nd ed. (Cambridge University Press, Cambridge, 1976).

\bibitem{Prandtl1925}
L.~Prandtl,
``Bericht \"uber Untersuchungen zur ausgebildeten Turbulenz,''
\textit{Zeitschrift f\"ur Angewandte Mathematik und Mechanik} \textbf{5}(2), 136--139 (1925).

\bibitem{vonKarman1930}
T.~von K\'arm\'an,
``Mechanische \"Ahnlichkeit und Turbulenz,''
\textit{Nachrichten von der Gesellschaft der Wissenschaften zu G\"ottingen, Mathematisch-Physikalische Klasse}, 58--76 (1930).

\bibitem{Marusic2010}
I.~Marusic, B.~J.~McKeon, P.~A.~Monkewitz, H.~M.~Nagib, A.~J.~Smits, and K.~R.~Sreenivasan,
``Wall-bounded turbulent flows at high Reynolds numbers: Recent advances and key issues,''
\textit{Physics of Fluids} \textbf{22}(6), 065103 (2010).

\bibitem{Hestenes1984}
D.~Hestenes and G.~Sobczyk,
\textit{Clifford Algebra to Geometric Calculus: A Unified Language for Mathematics and Physics} (D.~Reidel, Dordrecht, 1984).

\bibitem{Lounesto2001}
P.~Lounesto,
\textit{Clifford Algebras and Spinors}, 2nd ed. (Cambridge University Press, Cambridge, 2001).

\end{thebibliography}
\end{document}